\documentclass[11pt]{article}
\usepackage[a4paper,margin=2.5cm]{geometry}
\usepackage[T1]{fontenc}
\usepackage{lmodern}
\usepackage{amsmath,amssymb,amsthm}
\usepackage{booktabs}
\usepackage{microtype}
\usepackage{bm}
\usepackage{graphicx}
\usepackage{multirow}
\usepackage[authoryear,round]{natbib}
\setcitestyle{aysep={},yysep={,}}
\newcommand{\D}{\mathbb{D}}
\newcommand{\C}{\mathbb{C}}
\newcommand{\R}{\mathbb{R}}
\newcommand{\dD}{d_{\mathbb{D}}}
\newcommand{\T}{{\mathrm{\scriptscriptstyle T}}}
\newcommand{\Exp}{\mathrm{Exp}_0}
\newcommand{\Log}{\mathrm{Log}_0}
\newcommand{\pr}{\mathrm{pr}}
\newcommand{\var}{\mathrm{var}}
\newcommand{\cov}{\mathrm{cov}}
\newcommand{\artanh}{\operatorname{artanh}}
\newcommand{\sech}{\operatorname{sech}}
\newcommand{\gyr}{\operatorname{gyr}}
\newcommand{\ind}{\mathbb{1}}
\newcommand{\cj}[1]{\overline{#1}}
\newcommand{\vt}{\vartheta}
\newcommand{\hvt}{\hat\vartheta}
\newcommand{\heta}{\hat\eta}
\newcommand{\teta}{\tilde\eta}
\newcommand{\Kraw}{A^{\mathrm{raw}}}
\newcommand{\cE}{c_\varepsilon}
\newcommand{\abs}[1]{\lvert #1\rvert}
\newcommand{\norm}[1]{\lVert #1\rVert}

\newcommand{\dpt}{.}

\usepackage{xcolor}
\definecolor{linkblue}{rgb}{0.1,0.2,0.5}
\usepackage[colorlinks=true,linkcolor=linkblue,citecolor=linkblue,urlcolor=linkblue,hypertexnames=false]{hyperref}
\newcommand{\githubURL}{https://github.com/USERNAME/REPOSITORY}

\theoremstyle{plain}
\newtheorem{theorem}{Theorem}
\newtheorem{proposition}{Proposition}
\newtheorem{lemma}{Lemma}
\newtheorem{corollary}{Corollary}
\newtheorem{assumption}{Assumption}
\theoremstyle{remark}
\newtheorem{remark}{Remark}
\newenvironment{keywords}{\par\medskip\noindent\textit{Keywords:}\ }{\par}

\title{Distribution-free disk regression (DFDR) with the Poincar\'e metric:\\ applications to astigmatism data}
\author{Buddhananda Banerjee\thanks{ E-mail: \texttt{bbanerjee@maths.iitkgp.ac.in}}
\and Daitari Prusty\thanks{E-mail: \texttt{25MA91F0225@kgpian.iitkgp.ac.in}}}
\date{Department of Mathematics\\ Indian Institute of Technology Kharagpur\\ Kharagpur India-721302}

\begin{document}
\maketitle

\begin{abstract}
We study regression in which the predictor and the response each combine a non-negative magnitude with a circular or axial orientation, as in astigmatism, where the orientation is undefined at zero magnitude and matters more as the magnitude grows. Both variables are embedded in the Poincar\'e disk so that hyperbolic distance from the origin equals the magnitude, and the conditional Fr\'echet median of the response is modelled by a real-linear transformation of the clinical vector of the predictor followed by a M\"obius translation. The real-linear part separates an isotropic transfer from a reflecting, orientation-dependent one, and the translation plays the role of an intercept. Estimation minimizes the unsquared hyperbolic distance and needs no error density: the model is centred whenever the mean error direction vanishes, whatever the radial law, so errors may be skewed, multimodal or heteroscedastic. We give conditions for identification and existence, show equivariance under the isometries of the disk, and prove consistency, asymptotic normality with a geometric sandwich covariance, consistency of the pairs bootstrap and the limit law of restricted loss contrasts. These results yield tests of clinical submodels, an equivalence test for stability and conformal prediction regions. An extension covers an atom of the response at the zero predictor, as for eyes without astigmatism, which makes the fitted intercept exactly zero. Simulations with bounded predictors and exactly centred errors agree with the asymptotic covariance and show well-calibrated bootstrap intervals and tests. Analyses of corneal and refractive astigmatism, of astigmatism after cataract surgery and of fellow eyes in schoolchildren illustrate the method; in the last, the fitted conditional-median map reverses orientation, its reflecting component exceeding its direct component.
\end{abstract}


\section{Introduction}\label{sec:intro}

\subsection{Three motivating questions}\label{sub:motivation}

Astigmatism is recorded as a cylinder power $K\geq0$, in dioptres, and an axis $\Kraw\in[0,\pi)$; the axes $\Kraw$ and $\Kraw+\pi$ coincide, and an eye with $K=0$ has no axis. Three questions about such data motivate this paper.

\emph{Fellow eyes.} If a child's right eye has $1$\,D of cylinder at axis $10^\circ$, is a left eye with $1$\,D at $170^\circ$ similar to it? As angles the axes differ by $20^\circ$; as clinical states they are mirror images in the vertical meridian, as expected if the eyes develop symmetrically about the face. Whether fellow eyes are \emph{directly} alike, $\theta_L\approx\theta_R$, or \emph{mirror} alike, $\theta_L\approx180^\circ-\theta_R$, decides whether left eyes should be mirrored before eyes are pooled, a choice that bilateral studies make routinely and rarely test. In the 513 children of \S~\ref{sub:fellow}, more than a third of the eyes have no cylinder, cylinder is recorded in $0{\dpt}25$\,D steps, and the spread of the left eye grows with the power of the right.

\emph{Javal's rule.} The rule predicts refractive from corneal astigmatism as $1{\dpt}25$ times the corneal astigmatism plus a fixed internal astigmatism of $0{\dpt}5$\,D against the rule, and \citet{grosvenor88} replace $1{\dpt}25$ by 1. For 53 eyes of 33 subjects (\S~\ref{sub:javal}) we ask whether the internal astigmatism acts as a fixed state composed with the corneal one and whether the transfer is a pure scaling, without rotation or reflection of the axis; the two eyes of a subject are dependent.

\emph{Stability after cataract surgery.} Is keratometric astigmatism at 1 month already that at 3 months \citep{charlesworth20}, and does the answer differ between manual small-incision surgery and phacoemulsification, with 40 eyes each (\S~\ref{sub:cataract})? Stability is a null hypothesis at the identity map, so it calls for both a test and an equivalence statement.

Each question restricts a regression of one astigmatic state on another: mirror against direct symmetry compares a reflecting with an isotropic transfer, the simplified Javal rule fixes the transfer at the identity and leaves the intercept free, and stability fixes the whole map at the identity. The regression must therefore represent rotation, reflection and translation by a fixed state, weight an axis error by the cylinder, not depend on how the axis is referenced or which eye is recorded mirrored, and tolerate an atom at zero, rounding and heteroscedastic, non-Gaussian errors.

\subsection{From the questions to a model}\label{sub:motivation-model}

Clinical vector analysis represents astigmatism by the planar vector $Ke^{2i\Kraw}$ \citep{alpins93,thibos97}, which removes the axial ambiguity and maps the zero state to the origin. We place the states in the Poincar\'e disk, with the zero state at the centre and magnitude equal to hyperbolic distance from it, for three reasons. First, the disk metric weights an axis discrepancy by the magnitudes of both states, more strongly than Euclidean distance away from the origin and in agreement with it to first order near the origin (\S~\ref{sub:geometry}). Second, the isometries of the disk have clinical meaning: rotations change the reference meridian, conjugation mirrors an eye, and M\"obius translations compose a state with a fixed astigmatism, such as the internal astigmatism of Javal's rule; a model closed under them does not depend on recording conventions. Third, real-linear maps of the clinical vector, $u\mapsto\alpha u+\beta\cj u$ with $\alpha,\beta\in\C$ \citep{picinbono95}, contain both rotations ($\beta=0$) and reflections ($\alpha=0$); a holomorphic map, with $\beta=0$, cannot represent mirror symmetry at all. The fellow-eye question asks whether $\abs\beta>\abs\alpha$.

The target is the conditional Fr\'echet median under the unsquared hyperbolic distance. As in median regression \citep{koenker78}, a median needs no density, can be fixed exactly by an atom such as eyes without cylinder (\S~\ref{sub:atom}), and is centred by a condition on the error direction alone, so skewed, multimodal or heteroscedastic radial laws are permitted.

\subsection{Related work and contributions}\label{sub:related}

Regression models for angular responses \citep{fisher92,presnell98,rivest97,kato08} do not specify a joint target for magnitudes and orientations that vary together; for paired astigmatism angles see \citet{biswas16} and \citet{banerjee26}. Fr\'echet regression \citep{petersen19} and intrinsic regression on manifolds \citep{shi09,fletcher13} use squared distances; the unsquared distance gives the Riemannian median \citep{fletcher09,yang10} and, in Euclidean space, median and spatial-median regression \citep{koenker78,chaudhuri96,bai90}. M-type losses have been used in geodesic regression with real predictors, including hyperbolic responses \citep{shin22}; the M\"obius operations are standard \citep{ungar08}. None of this work treats a disk-valued predictor, a reflecting component or inference for structural hypotheses.

Our contributions are a regression model for disk-valued predictor and response whose parameters separate an intercept, an isotropic transfer and a reflecting transfer (\S~\ref{sec:model}); identification, existence and equivariance results; large-sample theory for the estimator, the pairs bootstrap and restricted loss contrasts, with an explicit geometric sandwich covariance and an extension to an atom at the conditional median of the intercept (\S~\ref{sub:atom}); simulations with bounded predictors and exactly centred errors (\S~\ref{sec:simulation}); and three analyses of astigmatism data (\S~\ref{sec:applications}). All proofs are in Appendix~\ref{app:sec:proofs}.

\section{Model}\label{sec:model}

\subsection{Embedding and geometry}\label{sub:geometry}

Let $A=2\Kraw\pmod{2\pi}$ for axial data, and let $A$ be the angle itself for circular data. The state space is the quotient of $[0,\infty)\times[0,2\pi)$ in which all points with $K=0$ are identified. We embed it in the open unit disk $\D=\{z\in\C:\abs{z}<1\}$ by
\begin{equation}\label{eq:embed}
\mathcal{E}(K,A)=\tanh(K/2)\,e^{iA}.
\end{equation}
We equip $\D$ with the metric $ds^2=4\abs{dz}^2/(1-\abs{z}^2)^2$ of curvature $-1$, whose distance and M\"obius translation are
\begin{equation}\label{eq:dist}
\dD(z,w)=2\artanh\left\lvert\frac{w-z}{1-\cj{z}w}\right\rvert,\qquad T_b(w)=b\oplus w=\frac{b+w}{1+\cj{b}w}.
\end{equation}
Then $\dD\{0,\mathcal{E}(K,A)\}=K$, so the embedding is bijective on the quotient and maps the zero state to the origin, and no radial scale is estimated. For $z_j=\mathcal{E}(K_j,A_j)$,
\begin{equation}\label{eq:cosine}
\cosh\dD(z_1,z_2)=\cosh(K_1-K_2)+\sinh K_1\sinh K_2\{1-\cos(A_1-A_2)\},
\end{equation}
so angular disagreement is weighted by both magnitudes and vanishes when either state is at the origin.

The map $T_b$ is an isometry with inverse $T_{-b}$, so $\dD(z,w)=\dD\{0,T_{-z}(w)\}$; every isometry of $\D$ is a composition of a translation, a rotation $z\mapsto e^{i\phi}z$ and possibly the conjugation $z\mapsto\cj z$. M\"obius addition is neither commutative nor associative:
\begin{equation}\label{eq:gyr}
T_a\circ T_b=T_{a\oplus b}\circ R_{a,b},\qquad R_{a,b}(z)=\gyr[a,b]\,z,\qquad \gyr[a,b]=\frac{1+a\cj{b}}{1+\cj{a}b},
\end{equation}
with $\abs{\gyr[a,b]}=1$ \citep{ungar08}. Identifying the tangent plane at the origin with $\C$ through an orthonormal frame, the exponential and logarithmic maps at the origin are
\begin{equation}\label{eq:explog}
\Exp(v)=\tanh\!\left(\frac{\abs{v}}{2}\right)\frac{v}{\abs{v}},\qquad \Log(z)=2\artanh(\abs{z})\frac{z}{\abs{z}},
\end{equation}
with value zero at the origin. Both are real-analytic, commute with rotations and conjugation, and $\Log\mathcal{E}(K,A)=Ke^{iA}$ is the clinical double-angle vector. Since the curvature is negative, $\dD\{\Exp(v),\Exp(w)\}\geq\abs{v-w}$, and on a ball of radius $\varepsilon$ about the origin $\dD(z_1,z_2)=\abs{\Log z_1-\Log z_2}\{1+O(\varepsilon^2)\}$. At a point $p$ we use the frame transported from the origin by $T_p$, in which a complex displacement $dp$ has coordinates $2\,dp/(1-\abs{p}^2)$. Derivations are in Appendix~\ref{app:sec:geom}.

\subsection{Regression map}\label{sub:map}

Let $(X_i,Y_i)$ $(i=1,\ldots,n)$ be independent copies of $(X,Y)\in\D^2$. For $\vt=(b,\alpha,\beta)\in\D\times\C^2$ define
\begin{equation}\label{eq:model}
m_\vt(x)=T_b\bigl[\Exp\{L_{\alpha,\beta}\Log(x)\}\bigr],\qquad L_{\alpha,\beta}u=\alpha u+\beta\cj{u}.
\end{equation}
The intercept $b=m_\vt(0)$ is the conditional median response for a zero-magnitude predictor, and $(\alpha,\beta)$ define a general real-linear map of the tangent plane, so the model has six real parameters. If $\Log x=Ke^{iA}$,
\begin{equation}\label{eq:radial}
\dD\{b,m_\vt(x)\}=K\abs{\alpha+\beta e^{-2iA}}.
\end{equation}
The singular values of $L_{\alpha,\beta}$ are $\abs{\alpha}+\abs{\beta}$ and $\bigl\lvert\abs{\alpha}-\abs{\beta}\bigr\rvert$ and its determinant is $\abs{\alpha}^2-\abs{\beta}^2$, so the conjugate term permits direction-dependent amplification and, when the determinant is negative, a reversal of orientation. When $\beta=0$ the map scales the magnitude by $\abs{\alpha}$ and rotates the axis by $\tfrac12\arg\alpha$; a pure conjugate effect $(\alpha=0)$ is an isotropic reflection followed by scaling and rotation. Because $\Exp(e^{i\phi}\Log x)=e^{i\phi}x$, the restriction $\beta=0$, $\abs{\alpha}=1$ gives exactly the orientation-preserving isometries $x\mapsto T_b(e^{i\phi}x)$. Table~\ref{tab:restrictions} lists the restrictions used for testing.

\begin{table}
\caption{Structural restrictions, with the codimension of the smooth null component in the chart \eqref{eq:chart}; the distance-preserving null is the union of the two isometry branches. For axial data a negative real $\alpha$ rotates the physical axis by $90^\circ$, hence the sign condition in the third row}\label{tab:restrictions}
\centering\footnotesize
\begin{tabular}{llc}
\toprule
Interpretation & Restriction & Codimension\\
\midrule
Direct scale and rotation (holomorphic) & $\beta=0$ & 2\\
Pure conjugate effect & $\alpha=0$ & 2\\
Scale without rotation & $\beta=0$, $\mathrm{Im}\,\alpha=0$, $\mathrm{Re}\,\alpha>0$ & 3\\
Orientation-preserving isometry & $\beta=0$, $\abs{\alpha}=1$ & 3\\
Orientation-reversing isometry & $\alpha=0$, $\abs{\beta}=1$ & 3\\
Translation of the predictor & $\alpha=1$, $\beta=0$ & 4\\
Zero intercept & $b=0$ & 2\\
Identity regression & $b=0$, $\alpha=1$, $\beta=0$ & 6\\
Fixed clinical rule & $\vt=\vt^\dagger$ & 6\\
Single real coordinate & $\eta_j=c$ & 1\\
\bottomrule
\end{tabular}

\end{table}

\subsection{Centring and the regression target}\label{sub:centring}

The regression assumption is that $m_{\vt_0}(X)$ is the unique conditional Fr\'echet median of $Y$ given $X$. Equivalently, define the intrinsic error
\begin{equation}\label{eq:error}
\varepsilon=T_{-m_{\vt_0}(X)}(Y),\qquad Y=T_{m_{\vt_0}(X)}(\varepsilon),
\end{equation}
and assume that, almost surely,
\begin{equation}\label{eq:centring}
\{0\}=\arg\min_{e\in\D}E\{\dD(\varepsilon,e)\mid X\}.
\end{equation}
Condition \eqref{eq:centring} requires neither independence of $\varepsilon$ and $X$, nor rotational symmetry, nor independence of the radial and angular parts of $\varepsilon$. Its content is the optimality condition for a geometric median, known in Banach spaces \citep{kemperman87} and on Riemannian manifolds \citep{yang10}; the minimizers of $e\mapsto E\{\dD(W,e)\}$ are the intrinsic medians of $W$.

\begin{proposition}[Centring; proof in \S~\ref{app:sub:pf-model}]\label{prop:centring}
Let $\varepsilon$ be a random point of $\D$ with $E\{\dD(0,\varepsilon)\}<\infty$, let $p=\pr(\varepsilon=0)$ and let $U=\varepsilon/\abs{\varepsilon}$ on $\{\varepsilon\neq0\}$. (a) The origin is an intrinsic median of $\varepsilon$ if and only if $\abs{E\{U\ind(\varepsilon\neq0)\}}\leq p$; in particular, if $p=0$, it is a median if and only if $E(U)=0$. (b) If the law of $\varepsilon$ is not supported on a single complete geodesic, the intrinsic median is unique.
\end{proposition}

The condition involves only the direction of the error: the law of $\dD(0,\varepsilon)$ and its dependence on the direction and on $X$ are unrestricted, and the directional law may be skewed or multimodal. For axial data it states that the residual astigmatism has no preferred axis on average. When it fails, the estimator targets a pseudo-true parameter $\vt^\star\in\arg\min_\vt E[\dD\{Y,m_\vt(X)\}]$. This need not be a translate of $\vt_0$: even if $\varepsilon$ has a fixed non-zero median $e_0$, the conditional median $T_{m_{\vt_0}(X)}(e_0)$ is in general not of the form $m_\vt(X)$, because M\"obius translations do not commute (Lemma~\ref{app:lem:centdesign}).

\begin{corollary}[Proof in \S~\ref{app:sub:pf-model}]\label{cor:target}
If \eqref{eq:centring} holds and the conditional risks are finite, then $\arg\min_{q\in\D}E\{\dD(Y,q)\mid X\}=\{m_{\vt_0}(X)\}$ almost surely.
\end{corollary}

\subsection{Identification, equivariance and existence}\label{sub:ident}

Let $Q(\vt)=E[\dD\{Y,m_\vt(X)\}]$ be the population risk.

\begin{proposition}[Identification; proof in \S~\ref{app:sub:pf-model}]\label{prop:ident}
Suppose that \eqref{eq:centring} holds and $E\{\dD(0,Y)\}+E\{\dD(0,X)\}<\infty$. (a) If the support of $X$ contains a non-empty open subset of $\D$, then $\vt_0$ is the unique minimizer of $Q$ over any parameter set containing $\vt_0$. (b) If $X$ is supported on a diameter $\{se^{i\omega}:-1<s<1\}$ and its support contains an open interval of it, then $Q(\vt)=Q(\vt_0)$ if and only if $b=b_0$ and $\alpha+\beta e^{-2i\omega}=\alpha_0+\beta_0e^{-2i\omega}$; only these functionals are identified.
\end{proposition}

\begin{proposition}[Equivariance; proof in \S~\ref{app:sub:pf-model}]\label{prop:equiv}
Let $\vt=(b,\alpha,\beta)$, $c\in\D$ and $\phi,\psi\in\R$. For every $x\in\D$: (a) $e^{i\psi}m_\vt(x)=m_{\vt'}(e^{i\phi}x)$ with $\vt'=(e^{i\psi}b,e^{i(\psi-\phi)}\alpha,e^{i(\psi+\phi)}\beta)$; (b) $T_c\{m_\vt(x)\}=m_{\vt'}(x)$ with $\vt'=(c\oplus b,g\alpha,g\beta)$ and $g=\gyr[c,b]$; (c) $\cj{m_\vt(x)}=m_{\vt'}(x)$ with $\vt'=(\cj{b},\cj{\beta},\cj{\alpha})$, and $\cj{m_\vt(\cj{x})}=m_{\vt''}(x)$ with $\vt''=(\cj{b},\cj{\alpha},\cj{\beta})$.
\end{proposition}

The family is therefore closed under every isometry of the response space and under rotations and reflections of the predictor. Let $\Gamma$ act on the data, $Z\mapsto\Gamma Z$, with induced parameter bijection $\pi$ from Proposition~\ref{prop:equiv}. Then $Q_n\{\pi(\vt);\Gamma Z\}=Q_n(\vt;Z)$, so the set of minimizers is mapped by $\pi$, fitted values are equivariant and residual radii are invariant; if the minimizer is not unique or a numerical selection rule is used, the reported estimate is equivariant only when the rule is. For a restricted loss contrast \eqref{eq:contrast} with null set $\Theta_0$,
\[
T_n(Z;\Theta_0)=T_n\{\Gamma Z;\pi(\Theta_0)\},
\]
so the transformed data test the same null only when $\pi(\Theta_0)=\Theta_0$. Table~\ref{app:tab:equivnulls} lists which nulls of Table~\ref{tab:restrictions} are preserved by a change of axis reference, mirror-imaging of the response and a response translation; mirror-imaging, for example, exchanges $\beta=0$ with $\alpha=0$ and direct with mirror symmetry. The family is deliberately not closed under translations of the predictor, which enters through its tangent coordinate at the physically meaningful zero state.

\section{Estimation and inference}\label{sec:inference}

\subsection{Estimator}\label{sub:estimation}

With $\ell(Z;\vt)=\dD\{Y,m_\vt(X)\}$ for $Z=(X,Y)$, the distribution-free disk regression estimator is
\begin{equation}\label{eq:criterion}
\hvt\in\arg\min_{\vt}Q_n(\vt),\qquad Q_n(\vt)=\frac1n\sum_{i=1}^n\ell(Z_i;\vt).
\end{equation}
No density, likelihood or dispersion parameter enters. With an intercept only, $\hat b$ is the sample intrinsic median, and \eqref{eq:criterion} is the hyperbolic counterpart of median regression \citep{koenker78}. For computation write $b=\Exp(\tau_b)$ and use the chart
\begin{equation}\label{eq:chart}
\eta=(\mathrm{Re}\,\tau_b,\mathrm{Im}\,\tau_b,\mathrm{Re}\,\alpha,\mathrm{Im}\,\alpha,\mathrm{Re}\,\beta,\mathrm{Im}\,\beta)^\T\in\R^6 ;
\end{equation}
we write $m_\eta$, $\ell(Z;\eta)$ and $Q_n(\eta)$ accordingly. The criterion is not convex but it is coercive.

\begin{proposition}[Existence; proof in \S~\ref{app:sub:pf-model}]\label{prop:exist}
If $u_i=\Log X_i$ $(i=1,\ldots,n)$ do not lie on one straight line in $\C$, then $Q_n$ has compact sublevel sets in $\D\times\C^2$ and attains its minimum.
\end{proposition}

The minimizer need not be unique and, as in median regression, it often interpolates a few observations. Let $J_\eta(x)$ be the $2\times6$ differential of $\eta\mapsto m_\eta(x)$ in the orthonormal frame at $m_\eta(x)$, and $U_p(y)$ the unit tangent vector at $p$ pointing towards $y\neq p$. The score of the unsquared distance is
\begin{equation}\label{eq:score}
\psi(Z;\eta)=-J_\eta(X)^\T U_{m_\eta(X)}(Y),
\end{equation}
which is not defined at a coincidence $Y=m_\eta(X)$, so the theory expands the criterion itself. We minimize $Q_n$ by a quasi-Newton method with the analytic gradient (\S~\ref{app:sub:geom-diff}) from several truth-independent starts, the tangent least-squares fit of $\Log Y_i$ on $(1,u_i,\cj{u}_i)$, the identity map and perturbations of the first, and keep the smallest $Q_n$. The fitted state and intrinsic residual are
\begin{equation}\label{eq:resid}
\hat Y_i=m_{\hvt}(X_i),\qquad \hat \varepsilon_i=T_{-\hat Y_i}(Y_i),\qquad R_i=\dD(0,\hat \varepsilon_i)=\dD(Y_i,\hat Y_i);
\end{equation}
$\hat \varepsilon_i$ is the astigmatism that remains when the prediction is taken as the reference.

\subsection{Large-sample theory}\label{sub:asymp}

Let $H\subset\R^6$ be compact with $\eta_0\in H$; the results also apply to an unrestricted estimator localized to such a set with probability tending to one. Write $K_X=\dD(0,X)$.

\begin{assumption}\label{ass:regularity}
The point $\eta_0$ is interior to $H$ and $\pr\{Y=m_{\eta_0}(X)\}=0$. On a convex neighbourhood $N$ of $\eta_0$ there is a measurable $\Lambda(X)$ with $E\{\Lambda(X)^2\}<\infty$ such that $\dD\{m_\eta(X),m_{\eta'}(X)\}\leq \Lambda(X)\norm{\eta-\eta'}$ for $\eta,\eta'\in N$, and $Q(\eta_0+h)-Q(\eta_0)=\tfrac12h^\T Ah+o(\norm{h}^2)$ for a symmetric positive-definite matrix $A$.
\end{assumption}

\begin{theorem}[Consistency; proof in \S~\ref{app:sub:pf-consistency}]\label{thm:consistency}
Under the conditions of Proposition~\ref{prop:ident}(a), if $\heta\in H$ and $Q_n(\heta)\leq\inf_{H}Q_n+o_p(1)$, then $\heta\to\eta_0$ in probability.
\end{theorem}

Put
\begin{equation}\label{eq:sandwich}
B=E\{\psi(Z;\eta_0)\psi(Z;\eta_0)^\T\},\qquad \Sigma=A^{-1}BA^{-1}.
\end{equation}
By \eqref{eq:centring}, $E\{\psi(Z;\eta_0)\}=0$.

\begin{theorem}[Asymptotic normality; proof in \S~\ref{app:sub:pf-normality}]\label{thm:normality}
Under the conditions of Theorem~\ref{thm:consistency} and Assumption~\ref{ass:regularity}, if $Q_n(\heta)\leq\inf_HQ_n+o_p(n^{-1})$, then
\[
n^{1/2}(\heta-\eta_0)=-A^{-1}n^{-1/2}\sum_{i=1}^n\psi(Z_i;\eta_0)+o_p(1)\to N_6(0,\Sigma)
\]
in distribution.
\end{theorem}

The argument is the standard one for criteria that are Lipschitz in the parameter with a quadratic risk expansion \citep[Theorem~5.23]{vandervaart98}; the geometric content lies in the explicit matrices. Let $J_0=J_{\eta_0}(X)$, $R=\dD(0,\varepsilon)$ and $U=\varepsilon/\abs{\varepsilon}$.

\begin{proposition}[Geometric sandwich; proof in \S~\ref{app:sub:pf-sandwich}]\label{prop:sandwich}
Suppose that $\eta_0$ is interior to $H$ and \eqref{eq:centring} holds; that the support of $X$ is a compact subset of $\D$ containing a non-empty open set, as in Proposition~\ref{prop:ident}(a); and that, given $X$, $\varepsilon$ has a density with respect to hyperbolic area that is bounded on a fixed neighbourhood of the origin uniformly in $X$, and its direction is, for almost every $X$, not supported on a single line through the origin. Then Assumption~\ref{ass:regularity} holds, and
\[
A=E\{J_0^\T\coth(R)(I_2-UU^\T)J_0\},\qquad B=E(J_0^\T UU^\T J_0).
\]
\end{proposition}

\begin{corollary}[Isotropic errors; proof in \S~\ref{app:sub:pf-sandwich}]\label{cor:isotropic}
If, in addition, $\varepsilon$ is independent of $X$ and its direction is uniform and independent of $R$, then
\[
\Sigma=\frac{2}{\cE^2}M^{-1},\qquad \cE=E(\coth R)=E\left(\frac{1+\abs{\varepsilon}^2}{2\abs{\varepsilon}}\right),\qquad M=E(J_0^\T J_0).
\]
\end{corollary}

First, $\coth R\approx1/R$ plays the role of the error density at the median in median regression. Because $\mathrm{tr}(I_2-UU^\T)=1$ and $\coth R\sim1/R$ as $R\downarrow0$, the conditional curvature $E\{\coth R(I_2-UU^\T)\mid X\}$ is finite if and only if $E(1/R\mid X)<\infty$, and $A$ is finite if $E\{\norm{J_0}^2E(\coth R\mid X)\}<\infty$, for example if $J_0$ and $E(1/R\mid X)$ are bounded. Second, $\norm{J_\eta(x)}$ grows like $\sinh K_x$, so Assumption~\ref{ass:regularity} needs more than a first radial moment of $X$; bounded predictor support, natural for astigmatism, suffices. Third, $Q_n$ is not a log-likelihood, so the variance is not the inverse curvature. A functional $h$ continuously differentiable at $\eta_0$ with Jacobian $D_h$ has asymptotic covariance $D_h\Sigma D_h^\T$. The determinant $\abs\alpha^2-\abs\beta^2$ and the entries of $\mathcal M$ in \eqref{eq:Mmatrix} are smooth everywhere; moduli and phases need the parameter to be non-zero, and $\abs\alpha-\abs\beta$ of \S~\ref{sub:fellow} needs $\alpha\neq0$ and $\beta\neq0$.

\begin{remark}\label{rem:leverage}
The second point depends on the design and the parameter. With $c(\theta)=\abs{\alpha_0+\beta_0e^{-2i\theta}}$ and $K_X\sim\mathrm{Gamma}(2,\text{rate }\lambda)$ independent of the predictor angle, $E\norm{J_0}_F^2=\infty$ for any error law if $c(\theta)\geq\lambda/2$ on a set of angles of positive probability, and the moments are finite if $2\max_\theta c(\theta)<\lambda$ (Lemma~\ref{app:lem:leverage}). For the parameter of \S~\ref{sec:simulation} and an unbounded Gamma radius with $\lambda=2$, Theorems~\ref{thm:normality} and \ref{thm:bootstrap} therefore do not apply.
\end{remark}

Under misspecification, Theorems~\ref{thm:consistency}--\ref{thm:normality} and \ref{thm:bootstrap} hold at a unique interior pseudo-true minimizer $\eta^\star$ satisfying Assumption~\ref{ass:regularity}; its Hessian has an extra term in the second covariant derivative of $\eta\mapsto m_\eta(x)$, which vanishes under conditional median centring but not in general, so Proposition~\ref{prop:sandwich} and Corollary~\ref{cor:isotropic} concern centred models only (\S~\ref{app:sub:pf-normality}).

\subsection{Pairs bootstrap}\label{sub:bootstrap}

Resample $n$ pairs from the empirical law of $(X_i,Y_i)$, refit \eqref{eq:criterion} including the intercept, and repeat; no error homogeneity is needed, and with clustered data, such as two eyes per person, whole clusters are resampled.

\begin{theorem}[Pairs bootstrap; proof in \S~\ref{app:sub:pf-bootstrap}]\label{thm:bootstrap}
Under the conditions of Theorem~\ref{thm:normality}, with bootstrap optimization error $o_{p^*}(n^{-1})$ in probability, the conditional law of $n^{1/2}(\heta^*-\heta)$ converges weakly in probability to $N_6(0,\Sigma)$.
\end{theorem}

Percentile and basic intervals for smooth functionals at points where they are differentiable (\S~\ref{sub:asymp}) are therefore asymptotically justified, though not exact.

\subsection{Tests}\label{sub:tests}

For $H_0:g(\eta)=0$, with $g:\R^6\to\R^q$ continuously differentiable and $G=\nabla g(\eta_0)$ of rank $q$, let $\teta$ minimize $Q_n$ under $H_0$ and define the loss contrast
\begin{equation}\label{eq:contrast}
T_n=n\{Q_n(\teta)-Q_n(\heta)\}.
\end{equation}
For a union of disjoint smooth null components, such as the full distance-preserving null, the restricted minimum is the smallest component minimum.

\begin{theorem}[Restricted loss contrast; proof in \S~\ref{app:sub:pf-contrast}]\label{thm:contrast}
Under $H_0$ and the conditions of Theorem~\ref{thm:normality}, suppose that $\teta$ is computed with error $o_p(n^{-1})$. Let $C=GA^{-1}G^\T$ and $V=G\Sigma G^\T$. Then $2T_n\to\sum_{j=1}^q\lambda_j\chi^2_{1,j}$ in distribution, where the $\chi^2_{1,j}$ are independent and $\lambda_1,\ldots,\lambda_q$ are the eigenvalues of $C^{-1/2}VC^{-1/2}$. Under the conditions of Corollary~\ref{cor:isotropic}, $\lambda_j=1/\cE$ for all $j$, so $2\cE T_n\to\chi^2_q$. Under a fixed alternative with positive population risk gap, $T_n/n$ converges to that gap and tests based on $T_n$ are consistent.
\end{theorem}

The contrast is not a likelihood ratio, so an unscaled $\chi^2$ calibration is incorrect in general (\S~\ref{app:sub:pf-contrast}). We consider three calibrations. (i) Centred pairs bootstrap: in each pairs resample compute $T_n^*=n\{\min_{g(\eta)=g(\heta)}Q_n^*(\eta)-\min_\eta Q_n^*(\eta)\}$, recentring the restriction at the estimate \citep{hall91}.

\begin{corollary}[Proof in \S~\ref{app:sub:pf-contrast}]\label{cor:centredboot}
Suppose that the conditions of Theorem~\ref{thm:bootstrap} hold at the population parameter $\eta_0$, whether or not $g(\eta_0)=0$, that $g$ is continuously differentiable near $\eta_0$ and that $G=\nabla g(\eta_0)$ has rank $q$. With optimization errors $o_{p^*}(n^{-1})$, the conditional law of $2T_n^*$ converges in probability to the weighted $\chi^2$ law of Theorem~\ref{thm:contrast}, with $A$, $\Sigma$ and $G$ evaluated at $\eta_0$. Under a fixed alternative the bootstrap critical values therefore remain bounded in probability while $T_n\to\infty$, and the test is consistent.
\end{corollary}

(ii) Null-imposed residual bootstrap: for errors independent of $X$, recentre the restricted residuals $e_i=T_{-m_{\teta}(X_i)}(Y_i)$ at their sample Fr\'echet median $\hat c$, $\tilde e_i=T_{-\hat c}(e_i)$, and generate
\begin{equation}\label{eq:residboot}
X_i^*\sim P_{X,n},\qquad \varepsilon_i^*\sim n^{-1}\textstyle\sum_{k}\delta_{\tilde e_k},\qquad Y_i^*=T_{m_{\teta}(X_i^*)}(\varepsilon_i^*),
\end{equation}
independently, refit both models and use the Monte Carlo $p$-value $\{1+\sum_r\ind(T_n^{*(r)}\geq T_n)\}/(N+1)$ from $N$ resamples, within known groups if the error law differs between them; its justification needs conditions beyond homogeneity (\S~\ref{app:sub:pf-residboot}). (iii) Plug-in calibration of the weighted $\chi^2$ limit, or of the Wald statistic, with $\hat\Sigma=\hat A^{-1}\hat B\hat A^{-1}$, $\hat B$ the sample score covariance and $\hat A$ a central-difference Hessian with bandwidth $a_n\to0$, $n^{1/2}a_n\to\infty$; both are consistent, and the Wald statistic has a $\chi^2_q$ limit when $G\Sigma G^\T$ is positive definite (\S~\ref{app:sub:pf-contrast}). Calibration (iii) is liberal in finite samples (\S~\ref{sec:simulation}), so we recommend (i) or (ii).

A test of the identity is not a test of clinical equivalence. For stability define the mean predicted change
\begin{equation}\label{eq:delta}
\Delta(\eta)=E[\dD\{m_\eta(X),X\}],\qquad \hat\Delta=n^{-1}\textstyle\sum_{i}\dD\{m_{\heta}(X_i),X_i\},
\end{equation}
in the units of $K$, and for a margin $\delta>0$ reject $H_0:\Delta\geq\delta$ at level $\gamma$ when the upper $(1-\gamma)$ pairs-bootstrap percentile of $\hat\Delta$ is below $\delta$ \citep{schuirmann87}. When $m_{\eta_0}$ is not the identity, $\hat\Delta$ is asymptotically linear with an influence function that contains $\dD\{m_{\eta_0}(X),X\}-\Delta(\eta_0)$ and a term from $\heta$ (\S~\ref{app:sub:pf-bootstrap}), so each bootstrap replicate must recompute the predictor average, $\hat\Delta^*=n^{-1}\sum_i\dD\{m_{\heta^*}(X_i^*),X_i^*\}$. The test then has asymptotic level $\gamma$ at each fixed law with $\Delta(\eta_0)=\delta$, pointwise rather than uniformly over the null set. At the identity the delta method fails, so a fitted identity is reported descriptively.

\subsection{An atom at the conditional median of the intercept}\label{sub:atom}

Assumption~\ref{ass:regularity} excludes an atom at the conditional median, but when many eyes have no cylinder the fitted intercept can be exactly zero (\S~\ref{sub:fellow}). Let $\pi_0=\pr(X=0)$, $p_0=\pr(Y=0\mid X=0)$ and $\mu=E\{U(Y)\ind(Y\neq0)\mid X=0\}$ with $U(y)=y/\abs y$; by Proposition~\ref{prop:centring}(a) the origin is a conditional median at $X=0$ if $\abs\mu\leq p_0$. Write $\zeta=(\mathrm{Re}\,\alpha,\mathrm{Im}\,\alpha,\mathrm{Re}\,\beta,\mathrm{Im}\,\beta)^\T$ for the slopes. We fit by a selection rule: a descent with $b=0$ held fixed, started at the unrestricted fit $\heta_u$, gives $(0,\tilde\zeta)$, which is returned if $Q_n(0,\tilde\zeta)\leq Q_n(\heta_u)$. Theorem~\ref{app:thm:atom}, proved in \S~\ref{app:sub:pf-atom}, shows that if $\pi_0>0$, $p_0>\abs\mu$ and the regularity and optimization conditions stated there hold, then $\pr(\hat b=0)\to1$, $n^{1/2}(\hat\zeta-\zeta_0)\to N_4(0,\Sigma_\zeta)$ in distribution with $\Sigma_\zeta=A_c^{-1}B_cA_c^{-1}/(1-\pi_0)$, where $A_c$ and $B_c$ are the curvature and score covariance of the criterion with $b=0$ conditional on $X\neq0$, and the pairs bootstrap with the same rule is consistent for this limit. The mechanism is a kink of $Q_n$ at $b=0$ whose coefficient tends to $\pi_0(p_0-\abs\mu)$.

\subsection{Prediction and diagnostics}\label{sub:prediction}

For a new predictor $x$, the prediction $\hat y(x)=m_{\heta}(x)$ has magnitude $2\artanh\abs{\hat y(x)}$ and axis $\tfrac12\arg\hat y(x)\pmod\pi$; these are the coordinates of the fitted joint median, not separate medians of magnitude and axis. Consistency and a tangent-space delta method at fixed $x$ follow from Theorems~\ref{thm:consistency} and \ref{thm:normality} (\S~\ref{app:sub:pf-prediction}). A prediction region is a hyperbolic ball
\begin{equation}\label{eq:predball}
\hat P_{1-\gamma}(x)=\{y\in\D:\dD(y,\hat y(x))\leq\hat q_{1-\gamma}\}.
\end{equation}
With $\hat q_{1-\gamma}$ the pooled empirical quantile of the $R_i$, \eqref{eq:predball} has asymptotic conditional coverage where the residual radius has the same law for all $x$. Under predictor-dependent dispersion we use groupwise split-conformal prediction \citep{lei18,vovk05}: with $\hat y$ fitted on a training sample and a group $g$ of predictor values fixed in advance, let $s_i=\dD\{Y_i,\hat y(X_i)\}$ be the scores of the $m_g$ calibration observations with $X_i$ in $g$, $k_g=\lceil(m_g+1)(1-\gamma)\rceil$ and $\hat q_g=s_{(k_g)}$, with $\hat q_g=+\infty$ if $k_g>m_g$. If, conditionally on the training sample, the calibration and future observations of group $g$ are exchangeable, then $\pr[\dD\{Y,\hat y(X)\}\leq\hat q_g\mid X\in g]\geq1-\gamma$, conservatively under ties (\S~\ref{app:sub:pf-prediction}); this is coverage within the group, not at every $x$, and needs no correct median model. \S~\ref{app:sub:pf-prediction} translates a ball into ranges of magnitude and axis. Cross-conformal thresholds carry no such guarantee, and their coverage is reported as empirical.

Diagnostics plot the residual radius $R_i$ against predictor magnitude, compare stratified means of the residual direction with zero, and correlate residual and predictor directions \citep[Ch.~8]{jammalamadaka01}.

\section{Simulation}\label{sec:simulation}

\subsection{Design and error laws}\label{sub:simdesign}

All studies use the map \eqref{eq:model} with $\tau_{b0}=-0{\dpt}18+0{\dpt}22i$, $\alpha_0=0{\dpt}85+0{\dpt}08i$ and $\beta_0=0{\dpt}12-0{\dpt}10i$, which contracts in most predictor directions and expands slightly in a narrow band. The primary design, which satisfies every condition of Proposition~\ref{prop:sandwich}, has bounded predictors: $X=\Exp(Ke^{iA})$ with $K\sim\mathrm{Gamma}(2,\text{rate }2)$ conditioned on $K\leq1{\dpt}5$ and $A$ von Mises with concentration 2 (TB). Responses are $Y=T_{m_{\vt_0}(X)}(\varepsilon)$ with exactly centred errors: the isotropic E3-U, the three-fold mixture H1, the balanced mixture H2 without any symmetry, and the hyperbolic Laplace law B4-L, under which the estimator is the maximum likelihood estimator (Lemma~\ref{app:lem:laplace}). Table~\ref{tab:simdesign} lists these and the laws of six further studies, which use an unbounded Gamma predictor radius with infinite leverage (Remark~\ref{rem:leverage}). These are reported in the Appendix as stress tests outside the theory, with E4, which violates the error conditions of Proposition~\ref{prop:sandwich}, and the E0 laws, recentred at approximate medians and so targeting a pseudo-true parameter (\S~\ref{sub:asymp}). Every error law is defined in \S~\ref{app:sub:sim-errors}; the new studies, run with an independent implementation and recorded seeds, are in Appendix~\ref{app:sec:aligned}.

\begin{table}
\caption{Error laws, $\varepsilon=\abs\varepsilon e^{i\Phi}$. vM, von Mises; WC, wrapped Cauchy; $\mu_R(\Phi)=\mathrm{expit}\{\mathrm{logit}(1/6)+0{\dpt}8\cos3\Phi\}$. Prop.~\ref{prop:sandwich}: whether its error conditions hold. Design: TB, bounded predictors (primary studies); G, unbounded Gamma radius (stress tests, Appendix)}\label{tab:simdesign}
\centering\footnotesize
\setlength\tabcolsep{3pt}
\resizebox{\textwidth}{!}{\begin{tabular}{lllllc}
\toprule
Law & Radius $\abs\varepsilon$ & Angle $\Phi$ & Centring & Prop.~\ref{prop:sandwich} & Design\\
\midrule
E3-U & $\mathrm{Beta}(2,q)$, $q=10$; 18, 5 in G & uniform & exact, isotropic & yes & TB, G\\
H1, H2 & $\mathrm{Beta}(2,10)$ & vM mixture, modes $0{\dpt}3+j\pi/3$ & exact, balanced & yes & TB, G\\
B4-L & density $\propto e^{-\lambda\dD(0,\varepsilon)}$ & uniform & exact, isotropic & yes & TB, G\\
E2-HEX & $\mathrm{Beta}(2,10)$ or angle dependent & vM mixtures A0, A1, H0, H3 & exact, balanced & 4 of 6 & G\\
E0-VM, E0-WC & $\mathrm{Beta}(2,3)$ & vM or WC & recentred, approximate & yes & G\\
E4 & $\mathrm{Beta}\{12\mu_R(\Phi),12-12\mu_R(\Phi)\}$ & uniform & exact, three-fold & no & G\\
\bottomrule
\end{tabular}}

\end{table}

\subsection{Accuracy, standard errors and coverage under the regular design}\label{sub:simresults}

Table~\ref{tab:regular} reports results for the four regular laws with $n\in\{100,400,1600\}$ and 500 replicates each, with $\Sigma$ of Proposition~\ref{prop:sandwich}. The bias is at most $0{\dpt}008$, and at most $0{\dpt}0014$ at $n=1600$. At $n=100$ the sampling variances exceed their limits by 8--38\%; at $n\geq400$ the ratios lie between $0{\dpt}91$ and $1{\dpt}18$, and at $n=1600$ the Frobenius distances, $0{\dpt}08$--$0{\dpt}15$, are of the size that Monte Carlo error alone produces for exactly normal estimates from 500 replicates (mean $0{\dpt}10$, 95\% quantile $0{\dpt}15$). Standardized estimates are close to normal (Fig.~\ref{app:fig:s1qq}). The bootstrap intervals have mean coverage $0{\dpt}940$--$0{\dpt}966$. Plug-in Wald intervals with bandwidth $a_n=n^{-1/3}$ undercover, with plug-in standard errors 72--78\% of the sampling standard deviations at $n=100$ and 89--95\% at $n=1600$. Oracle intervals cover $0{\dpt}91$--$0{\dpt}96$, so the shortfall comes from the finite-difference Hessian (\S~\ref{app:sub:stud-wald}). In every fit $Q_n(\heta)\leq Q_n(\eta_0)$.

\begin{table}
\caption{Regular design TB: largest absolute bias ($\times10^3$); range over the six coordinates of $n\widehat{\var}(\heta_j)/\Sigma_{jj}$; relative Frobenius distance of $n\widehat{\cov}(\heta)$ from $\Sigma$; mean (smallest) coverage of 95\% plug-in Wald intervals and of pairs-bootstrap percentile intervals ($B=200$, 150 replicates, $n\leq400$). 500 replicates per cell; Monte Carlo standard errors of coverage about $0{\dpt}010$ (Wald) and $0{\dpt}018$ (bootstrap)}\label{tab:regular}
\centering\footnotesize
\begin{tabular}{lrccccc}
\toprule
Law & $n$ & Bias & Variance ratio & Frobenius & Wald coverage & Bootstrap coverage\\
\midrule
E3-U & 100 & 1{\dpt}8 & 1{\dpt}14--1{\dpt}34 & 0{\dpt}276 & 0{\dpt}855 (0{\dpt}790) & 0{\dpt}960 (0{\dpt}947)\\
 & 400 & 1{\dpt}6 & 0{\dpt}99--1{\dpt}08 & 0{\dpt}094 & 0{\dpt}905 (0{\dpt}844) & 0{\dpt}959 (0{\dpt}953)\\
 & 1600 & 0{\dpt}7 & 0{\dpt}91--1{\dpt}08 & 0{\dpt}082 & 0{\dpt}932 (0{\dpt}900) & --\\
H1 & 100 & 4{\dpt}7 & 1{\dpt}10--1{\dpt}38 & 0{\dpt}275 & 0{\dpt}833 (0{\dpt}738) & 0{\dpt}948 (0{\dpt}940)\\
 & 400 & 1{\dpt}4 & 0{\dpt}96--1{\dpt}11 & 0{\dpt}092 & 0{\dpt}902 (0{\dpt}856) & 0{\dpt}951 (0{\dpt}933)\\
 & 1600 & 1{\dpt}0 & 1{\dpt}01--1{\dpt}16 & 0{\dpt}154 & 0{\dpt}914 (0{\dpt}892) & --\\
H2 & 100 & 2{\dpt}5 & 1{\dpt}08--1{\dpt}27 & 0{\dpt}199 & 0{\dpt}852 (0{\dpt}780) & 0{\dpt}956 (0{\dpt}940)\\
 & 400 & 1{\dpt}3 & 1{\dpt}00--1{\dpt}18 & 0{\dpt}120 & 0{\dpt}896 (0{\dpt}850) & 0{\dpt}940 (0{\dpt}920)\\
 & 1600 & 1{\dpt}4 & 0{\dpt}93--1{\dpt}01 & 0{\dpt}087 & 0{\dpt}931 (0{\dpt}902) & --\\
B4-L & 100 & 7{\dpt}6 & 1{\dpt}18--1{\dpt}26 & 0{\dpt}230 & 0{\dpt}857 (0{\dpt}788) & 0{\dpt}966 (0{\dpt}940)\\
 & 400 & 2{\dpt}3 & 0{\dpt}92--1{\dpt}18 & 0{\dpt}181 & 0{\dpt}915 (0{\dpt}906) & 0{\dpt}950 (0{\dpt}893)\\
 & 1600 & 1{\dpt}1 & 0{\dpt}91--1{\dpt}03 & 0{\dpt}085 & 0{\dpt}937 (0{\dpt}930) & --\\
\bottomrule
\end{tabular}

\end{table}

\subsection{Tests}\label{sub:simtests}

Under predictor-dependent dispersion the residual bootstrap (ii) is not justified. With exactly centred errors whose radius increases with $K_X$, the loss-contrast test of $\beta=0$ calibrated by the centred pairs bootstrap (i) had rejection rate $0{\dpt}032$ at $n=200$ and $0{\dpt}049$ at $n=400$ under the null (Monte Carlo standard errors about $0{\dpt}007$; 1000 replicates, warp-speed calibration of \citet{giacomini13}), and power rising to $0{\dpt}84$ and $0{\dpt}99$ at $\abs{\beta_0}=0{\dpt}12$, whereas the residual bootstrap rejected $0{\dpt}087$ and $0{\dpt}091$ of null samples (Table~\ref{app:tab:stud-tests}). Calibrating each of 250 null data sets at $n=200$ by its own 499 resamples gave rejection rate $0{\dpt}024$ ($0{\dpt}010$), with the warp-speed decision in $99\%$ of them (Table~\ref{app:tab:studx-ordinary}).

\begin{figure}
\centering
\includegraphics[width=0.74\textwidth]{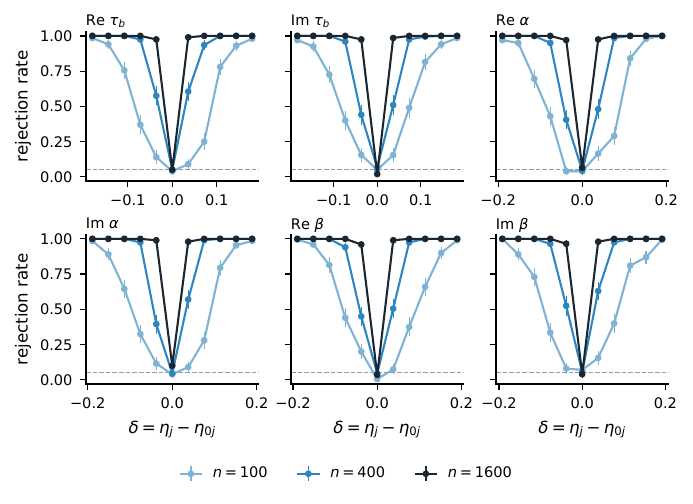}
\caption{Two-sided power functions of the single-coordinate loss-contrast tests of $\eta_j=\eta_{0j}$ at level $0{\dpt}05$ under the regular design (E3-U errors), centred pairs bootstrap with warp-speed calibration, 200 replicates per point, with $\pm1{\dpt}96$ Monte Carlo standard error bars; dashed line: level $0{\dpt}05$.}\label{fig:power}
\end{figure}

Figure~\ref{fig:power} gives two-sided power functions of the single-coordinate contrast tests of $\eta_j=\eta_{0j}$ under the regular design with E3-U errors, calibrated as in (i), for alternatives $\eta_0+\delta e_j$. The rejection rate at $\delta=0$ averages $0{\dpt}048$ over the 18 coordinate--size cells (range $0{\dpt}005$--$0{\dpt}100$, Monte Carlo standard error about $0{\dpt}015$ per cell), and power $0{\dpt}8$ is reached at deviations of $0{\dpt}12$--$0{\dpt}14$, $0{\dpt}057$--$0{\dpt}066$ and $0{\dpt}029$--$0{\dpt}032$ for $n=100$, 400 and 1600. Under the unbounded design the same tests had size $0{\dpt}042$--$0{\dpt}070$, whereas plug-in Wald tests had size $0{\dpt}065$--$0{\dpt}186$ (Table~\ref{app:tab:single}).

\subsection{Atoms, rounding, prediction regions and equivalence}\label{sub:simatoms}

With an atom at the intercept and continuous errors elsewhere, the selection rule returned $\hat b=0$ in all 500 replicates at $n=200$ and at $n=800$ and the slope variances agreed with $\Sigma_\zeta$; near the boundary $p_0=\abs\mu$ of the strict condition, $\hat b=0$ was selected less often, in line with the kink mechanism (\S\S~\ref{app:sub:stud-atom} and \ref{app:sub:studx-atom}). Rounding predictor and response to $0{\dpt}25$\,D and $5^\circ$ moves the target by up to $0{\dpt}026$; at $n=400$ percentile intervals covered the rounded-data pseudo-true parameter in $0{\dpt}932$ of replicates on average (Table~\ref{app:tab:stud-round}). Under predictor-dependent dispersion, groupwise split-conformal balls covered $0{\dpt}902$--$0{\dpt}905$ in each of three groups of predictor magnitude, and the pooled ball $0{\dpt}980$ and $0{\dpt}771$ in the lowest and highest groups (Table~\ref{app:tab:stud-conformal}). The equivalence test at a positive boundary rejected in $0{\dpt}030$ of samples at $n=400$, with Monte Carlo standard error $0{\dpt}010$ (\S~\ref{app:sub:stud-equiv}).

\subsection{Misspecification and competing methods}\label{sub:simbench}

With data from two maps outside the model, the proposed estimator and intrinsic least squares with the same map \citep{fletcher13} had the smallest excess held-out loss over the true conditional median, ahead of regression of power vectors \citep{thibos97,bai90} by $0{\dpt}001$--$0{\dpt}005$\,D (Table~\ref{app:tab:stud-misspec}). Table~\ref{tab:benchsim} compares the proposed estimator with seven benchmarks under the unbounded design at $n=250$ (Appendix~\ref{app:sec:bench}). Under the seven laws generated from the model, its excess held-out loss was the smallest except under E2-A0, where intrinsic least squares was within Monte Carlo error; its loss was smaller than that of least-distance regression of power vectors in 98--100\% of replicates and than that of intrinsic least squares in 45--91\% (Table~\ref{app:tab:bench-sim}). Across these laws the excess loss of regression of power vectors was 3 to 14 times, that of global Fr\'echet regression 7 to 24 times and that of the nonparametric methods 12 to 45 times that of the proposed estimator. Under a law affine in power vectors, for which regression of power vectors is correctly specified, that regression was best.

\begin{table}
\caption{Excess held-out intrinsic loss over the oracle ($\times10^{2}$), unbounded design, $n=250$, mean of 100 replicates, each method scored on a common test sample of 1000 observations. P, proposed estimator; B1, $\hat Y=X$; B2 and B3, least-squares and least-distance regression of power vectors; B4, intrinsic least squares with the same map; B5, global Fr\'echet regression; B6, local intrinsic median; B7, Fr\'echet random forest. The smallest value in each row is in bold; the largest Monte Carlo standard error in any row is $0{\dpt}13$. The last law is affine in power vectors, so that B2 and B3 are correctly specified and P is not}\label{tab:benchsim}
\centering\footnotesize
\setlength\tabcolsep{3pt}
\begin{tabular}{lccccccccc}
\toprule
Error law & Oracle & P & B2 & B3 & B4 & B5 & B6 & B7 & B1\\
\midrule
E0-VM, $\kappa=2$ & 72{\dpt}1 & \textbf{0{\dpt}69} & 4{\dpt}15 & 2{\dpt}92 & 1{\dpt}03 & 4{\dpt}81 & 8{\dpt}42 & 8{\dpt}17 & 18{\dpt}70\\
E0-WC, $\rho=0{\dpt}698$ & 67{\dpt}4 & \textbf{0{\dpt}41} & 2{\dpt}10 & 1{\dpt}40 & 0{\dpt}61 & 4{\dpt}41 & 9{\dpt}17 & 8{\dpt}80 & 19{\dpt}85\\
E2-A0, antipodal & 33{\dpt}8 & 0{\dpt}34 & 2{\dpt}21 & 2{\dpt}17 & \textbf{0{\dpt}33} & 7{\dpt}16 & 10{\dpt}58 & 10{\dpt}28 & 29{\dpt}29\\
E2-H2, balanced & 33{\dpt}4 & \textbf{0{\dpt}29} & 2{\dpt}09 & 1{\dpt}85 & 0{\dpt}32 & 6{\dpt}89 & 10{\dpt}04 & 9{\dpt}60 & 28{\dpt}52\\
E3-U, $q=10$ & 34{\dpt}3 & \textbf{0{\dpt}47} & 2{\dpt}98 & 2{\dpt}75 & 0{\dpt}51 & 8{\dpt}34 & 11{\dpt}08 & 11{\dpt}31 & 29{\dpt}48\\
E4, three-fold & 37{\dpt}0 & \textbf{0{\dpt}27} & 3{\dpt}68 & 3{\dpt}41 & 0{\dpt}51 & 6{\dpt}30 & 12{\dpt}08 & 12{\dpt}14 & 29{\dpt}52\\
B4-L, $\lambda=3{\dpt}105$ & 72{\dpt}1 & \textbf{0{\dpt}58} & 2{\dpt}64 & 1{\dpt}83 & 0{\dpt}78 & 5{\dpt}14 & 9{\dpt}41 & 8{\dpt}60 & 20{\dpt}60\\
Affine in power vectors & 38{\dpt}8 & 0{\dpt}54 & 0{\dpt}27 & \textbf{0{\dpt}24} & 0{\dpt}79 & 3{\dpt}43 & 7{\dpt}34 & 6{\dpt}25 & 15{\dpt}45\\
\bottomrule
\end{tabular}

\end{table}

\section{Applications to astigmatism}\label{sec:applications}

\subsection{Link with power vectors}\label{sub:powervec}

The following lemma connects the model with clinical optics.

\begin{lemma}[Proof in \S~\ref{app:sub:pf-powervec}]\label{lem:powervec}
Let $J=J_0+iJ_{45}=(K/2)e^{2i\Kraw}$ be the power vector of \citet{thibos97} written as a complex number. Then $\Log z=2J$, and $v\mapsto\alpha v+\beta\cj{v}$ acts on $(J_0,J_{45})$ through
\begin{equation}\label{eq:Mmatrix}
\mathcal{M}=\begin{pmatrix}\mathrm{Re}\,\alpha+\mathrm{Re}\,\beta & \mathrm{Im}\,\beta-\mathrm{Im}\,\alpha\\ \mathrm{Im}\,\alpha+\mathrm{Im}\,\beta & \mathrm{Re}\,\alpha-\mathrm{Re}\,\beta\end{pmatrix},\qquad \det\mathcal{M}=\abs{\alpha}^2-\abs{\beta}^2.
\end{equation}
If $b=0$, the regression is exactly linear in power vectors: $\Log m_\vt(X)/2=\mathcal{M}J_X$.
\end{lemma}

$\mathcal{M}_{11}$ and $\mathcal{M}_{22}$ transfer the with-/against-the-rule component $J_0$ and the oblique component $J_{45}$. All three data sets have bounded predictor support, but cylinder is recorded in $0{\dpt}25$\,D steps and eyes without astigmatism form an atom at the origin. Ties and atoms violate the continuity conditions of \S~\ref{sub:asymp}, and Theorem~\ref{app:thm:atom} covers only an atom at the intercept, so the bootstrap intervals and $p$-values below are exploratory; each analysis reports sensitivity analyses for atoms and ties (Appendix~\ref{app:sec:data}).

\subsection{Fellow-eye symmetry in schoolchildren}\label{sub:fellow}

\begin{figure}
\centering
\includegraphics{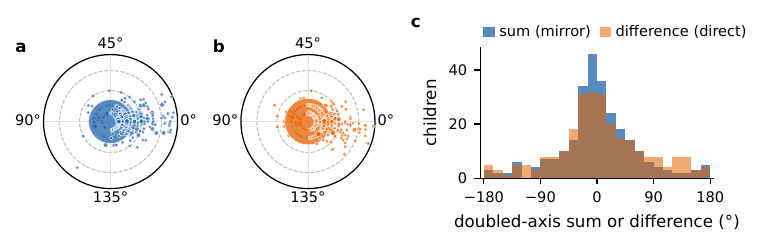}
\caption{Fellow-eye data, 2014 visit, in the Poincar\'e disk. (a) Right eyes $X$; (b) left eyes $Y$; marker area proportional to the number of eyes at a point (178 and 199 eyes at the origin), and dashed circles at $K=0{\dpt}5$, 1 and 2\,D. (c) Doubled-axis sums (mirror agreement at 0) and differences (direct agreement at 0), 262 children with cylinder in both eyes.}\label{fig:fellowdata}
\end{figure}

We regress the left eye $Y$ on the right eye $X$ using the 2014 visit of a cohort of 513 primary-school children aged 6--8 years in Shanghai \citep{li19}, with non-cycloplegic autorefraction and minus-cylinder axes; 178 right and 199 left eyes have no cylinder. Direct symmetry ($\theta_L=\theta_R$) is $\mathcal{M}=I$, and mirror symmetry ($\theta_L=180^\circ-\theta_R$) is $\mathcal{M}=\mathrm{diag}(1,-1)$, that is, $b=0$, $\alpha=0$, $\beta=1$, which gives $m_\vt(X)=\cj{X}$. The map reverses orientation if $\abs{\beta}>\abs{\alpha}$ (Lemma~\ref{app:lem:orientation}), whether or not the left eye is recorded mirrored (Proposition~\ref{prop:equiv}(c)). In the data (Fig.~\ref{fig:fellowdata}) the $J_0$ components of the two eyes are positively correlated and the $J_{45}$ components negatively, an unadjusted hint of mirror symmetry.

The fit, with 12 starts that all reached the same minimum, has $\hat b=0$: 126 of the 178 children with no right-eye cylinder have no left-eye cylinder. This is the kink mechanism of \S~\ref{sub:atom}, with a positive sample margin (\S~\ref{app:sub:pf-atom}). The responses at $X\neq0$ are rounded, however, so the conditions of the theorem fail there; it explains the zero intercept but does not validate the slope intervals or tests, which remain exploratory (\S~\ref{app:sub:pf-atom}). No interval for $b$ is reported. Table~\ref{tab:fellow} gives the other estimates with exploratory centred pairs-bootstrap inference. The one-sided 95\% lower bound of $\abs{\beta}-\abs{\alpha}$ is 0{\dpt}031 $(p=0{\dpt}006)$: the fitted conditional-median map of the left eye given the right reverses orientation. The phase $\tfrac12\arg\hat\beta$, the axis sum $\theta_L+\theta_R$ under pure reflection, is $177{\dpt}3^\circ$, with an interval containing $180^\circ$. The relation is far from exact symmetry, however: $J_0$ is transferred with factor $0{\dpt}60$ and the oblique component only with factor $-0{\dpt}10$. The reflection therefore shows only in the weak oblique component. The point nulls of direct and mirror symmetry, and the absence of either the direct or the reflection component, are all rejected by exploratory bootstrap tests (Table~\ref{tab:fellow}).

\begin{table}
\caption{Fellow-eye regression, 2014 visit ($n=513$), exploratory inference. Upper part: estimates with pairs-bootstrap standard errors and 95\% percentile intervals ($B=1999$). Lower part: loss-contrast tests, centred pairs bootstrap ($B=999$), critical values at level $0{\dpt}05$ and Holm-adjusted $p$-values over six tests (smallest attainable $0{\dpt}006$); tests of symmetry with a free intercept give the same values}\label{tab:fellow}
\centering\footnotesize
\begin{tabular}{lccc}
\toprule
Quantity & Estimate & Standard error & 95\% interval\\
\midrule
$\abs{\alpha}$ & 0{\dpt}249 & 0{\dpt}039 & (0{\dpt}176, 0{\dpt}329)\\
$\abs{\beta}$ & 0{\dpt}351 & 0{\dpt}034 & (0{\dpt}297, 0{\dpt}430)\\
$\abs{\beta}-\abs{\alpha}$ & 0{\dpt}102 & 0{\dpt}051 & (0{\dpt}021, 0{\dpt}212)\\
$\det\mathcal{M}$ & $-0{\dpt}061$ & 0{\dpt}031 & ($-0{\dpt}133$, $-0{\dpt}013$)\\
$\mathcal{M}_{11}$ ($J_0\to J_0$) & 0{\dpt}597 & 0{\dpt}052 & (0{\dpt}500, 0{\dpt}693)\\
$\mathcal{M}_{21}$ ($J_0\to J_{45}$) & $-0{\dpt}062$ & 0{\dpt}024 & ($-0{\dpt}115$, $-0{\dpt}020$)\\
$\mathcal{M}_{22}$ ($J_{45}\to J_{45}$) & $-0{\dpt}102$ & 0{\dpt}054 & ($-0{\dpt}220$, $-0{\dpt}013$)\\
$\tfrac12\arg\beta$ (degrees) & 177{\dpt}34 & 4{\dpt}82 & (167{\dpt}56, 186{\dpt}14)\\
\midrule
Null & $T_n$ & Critical value & Holm $p$\\
\midrule
Direct symmetry, $b=0$, $\alpha=1$, $\beta=0$ & 76{\dpt}06 & 2{\dpt}47 & 0{\dpt}006\\
Mirror symmetry, $b=0$, $\alpha=0$, $\beta=1$ & 54{\dpt}31 & 2{\dpt}47 & 0{\dpt}006\\
No reflection component, $\beta=0$ & 17{\dpt}78 & 1{\dpt}47 & 0{\dpt}006\\
No direct component, $\alpha=0$ & 7{\dpt}22 & 1{\dpt}47 & 0{\dpt}006\\
\bottomrule
\end{tabular}

\end{table}

\begin{figure}
\centering
\includegraphics{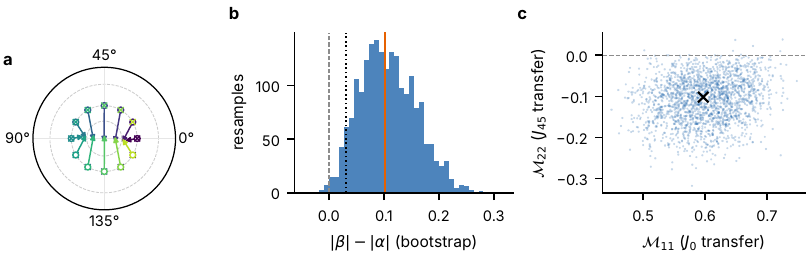}
\caption{Fellow-eye fit. (a) Right-eye states with $K_R=1$\,D at axes $0^\circ,15^\circ,\ldots,165^\circ$ (circles, colour = axis), their fitted left-eye medians (arrow heads) and mirror images $\cj{X}$ (crosses). (b) Bootstrap distribution of $\abs{\beta}-\abs{\alpha}$ ($B=1999$) with the estimate (solid), the one-sided 95\% bound (dotted) and zero (dashed). (c) Bootstrap distribution of $(\mathcal{M}_{11},\mathcal{M}_{22})$ with the estimate (cross); direct symmetry is $(1,1)$ and mirror symmetry $(1,-1)$.}\label{fig:fellow}
\end{figure}

\begin{figure}
\centering
\includegraphics{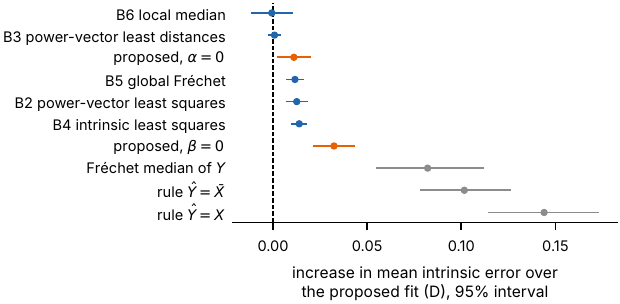}\\[2pt]
\includegraphics{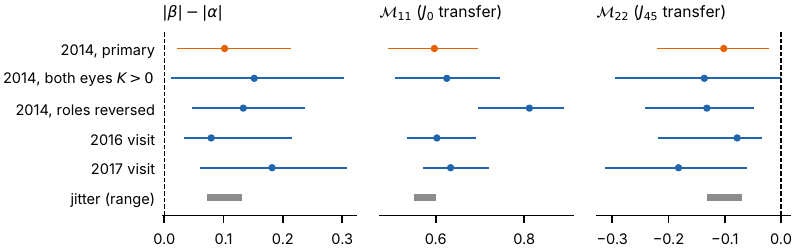}
\caption{Fellow eyes. Top: increase in cross-validated mean intrinsic error over the proposed fit (20 repetitions of ten-fold cross-validation; 95\% intervals from resampling children); orange: submodels; blue: benchmarks of \S~\ref{app:sub:bench-def}; grey: fixed rules and the Fr\'echet median of $Y$. Bottom: sensitivity of $\abs\beta-\abs\alpha$, $\mathcal M_{11}$ and $\mathcal M_{22}$, with 95\% pairs-bootstrap intervals ($B=999$; orange: primary analysis); grey bars: range over 200 rounding-jittered data sets.}\label{fig:fellowcv}\label{fig:fellowsens}
\end{figure}

\begin{figure}
\centering
\includegraphics{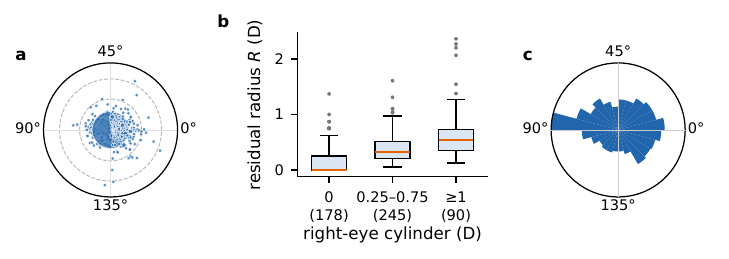}
\caption{Fellow-eye residual diagnostics. (a) Intrinsic residuals $\hat\varepsilon_i=T_{-\hat Y_i}(Y_i)$, marker area proportional to multiplicity. (b) Residual radius $R_i$ by class of right-eye cylinder. (c) Directions of the non-zero residuals, rose diagram with area proportional to frequency; their concentration at axis $90^\circ$ arises because a child with $Y=0$ and $\hat Y\neq0$ has residual $-\hat Y$.}\label{fig:fellowresid}
\end{figure}

The residual bootstrap (ii) is not used, because residual size depends strongly on right-eye power (Spearman correlation $0{\dpt}57$). In 20 repetitions of ten-fold cross-validation the mean intrinsic prediction error is $0{\dpt}347$\,D, against $0{\dpt}379$ without the reflection term, $0{\dpt}449$ for $\hat Y=\cj{X}$ and $0{\dpt}491$ for $\hat Y=X$; least-squares regression of power vectors is worse by $0{\dpt}013$\,D (95\% interval $0{\dpt}007$ to $0{\dpt}019$) and least-distance regression is indistinguishable ($+0{\dpt}001$; $-0{\dpt}003$ to $0{\dpt}004$) (Fig.~\ref{fig:fellowcv}). A quarter of the residuals are zero, and their directions are unrelated to the predictor direction (circular correlation $0{\dpt}06$; Fig.~\ref{fig:fellowresid}).

\begin{figure}
\centering
\includegraphics{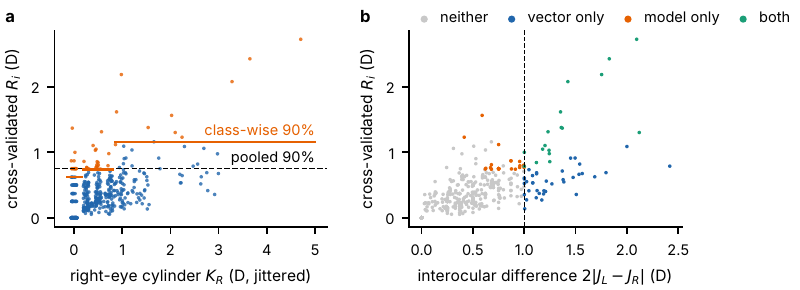}
\caption{Fellow eyes: conformal screening at the 90\% level. (a) Cross-validated residuals against right-eye power (orange: flagged by the class-wise, Mondrian, criterion), with the pooled and class-wise thresholds. (b) Model-based score against the direct interocular dioptric difference, coloured by agreement with the 1\,D criterion: neither (432 children), vector difference only (37), model only (27), both (17).}\label{fig:fellowscreen}
\end{figure}

The conclusion holds at the 2016 and 2017 visits, among the 262 children with cylinder in both eyes, with the roles of the eyes reversed, and in 200 data sets with uniform rounding jitter, which removes every atom and tie, although it also attenuates slopes (\S~\ref{app:sub:stud-round}), and gives $\abs{\hat\beta}-\abs{\hat\alpha}\in[0{\dpt}072,0{\dpt}130]$ (Fig.~\ref{fig:fellowcv}). In cross-conformal screening, radii within classes of right-eye power covered $0{\dpt}910$--$0{\dpt}930$ of held-out children in every class over 500 random splits, whereas the pooled 90\% ball covered $0{\dpt}97$ without right-eye cylinder and $0{\dpt}74$ with at least 1\,D. The flags (Fig.~\ref{fig:fellowscreen}) measure atypicality of the left eye given the right and agree only fairly with conventional anisoastigmatism criteria.

\subsection{Javal's rule}\label{sub:javal}

\begin{figure}
\centering
\includegraphics{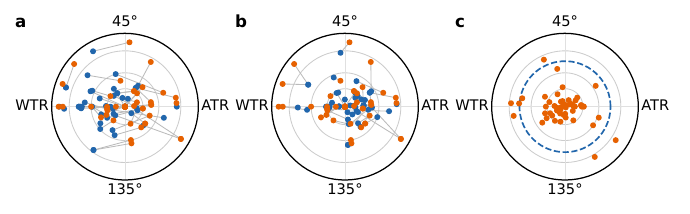}
\caption{Corneal and refractive astigmatism, 53 eyes. (a) Corneal $X$ (blue) and refractive $Y$ (orange) for each eye, joined by a line. (b) Observed $Y$ (orange) and fitted $\hat Y$ (blue). (c) Intrinsic residuals $T_{-\hat Y}(Y)$ and the empirical 90\% ball, radius $1{\dpt}45$\,D. Grey circles: $K=0{\dpt}5$, 1 and 2\,D; WTR, ATR: with and against the rule.}\label{fig:javaldata}
\end{figure}

\begin{figure}
\centering
\includegraphics{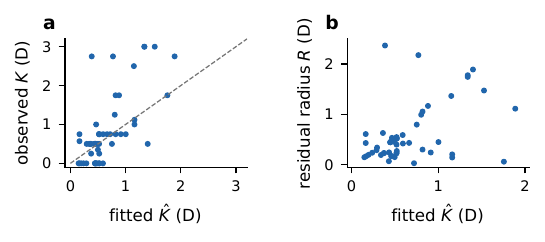}\\[2pt]
\includegraphics{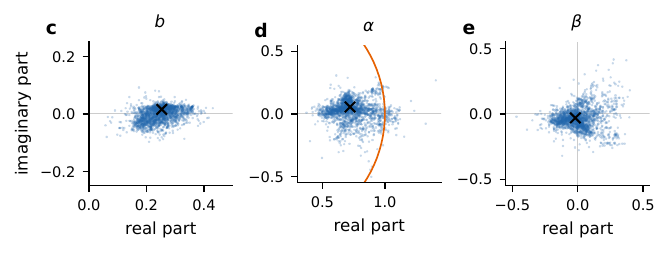}
\caption{Corneal and refractive astigmatism. (a) Observed against fitted refractive cylinder; (b) residual radius $R$ against fitted cylinder. (c)--(e) Estimates from 1999 resamples of complete subjects of $b$, $\alpha$, with the unit circle $\abs\alpha=1$, and $\beta$; crosses: estimates from all data.}\label{fig:javalfit}\label{fig:javalboot}
\end{figure}

In the model the internal astigmatism of Javal's rule (\S~\ref{sub:motivation}) is $b$ and the transfer is $\alpha$, and the simplified rule is the submodel $\alpha=1$, $\beta=0$, $Y=T_b(X)$. We use the 53 distinct eye records of the supporting file of \citet{esteban21}, from 33 subjects of whom 20 contribute both eyes (Fig.~\ref{fig:javaldata}). All inference resamples complete subjects (1999 resamples; centred subject-level bootstrap contrasts for tests), and prediction leaves out one subject at a time; the residual bootstrap is not used, because residual size increases with fitted magnitude (Spearman correlation $0{\dpt}36$). Weighting subjects instead of eyes gives similar values (\S~\ref{app:sub:data-javal}). The fitted internal astigmatism is $0{\dpt}52$\,D (95\% interval $0{\dpt}32$ to $0{\dpt}75$) at plus-cylinder axis $1{\dpt}8^\circ$ ($-7{\dpt}9^\circ$ to $4{\dpt}4^\circ$), against the rule as the rule assumes, and the transfer is attenuated, $\abs{\hat\alpha}=0{\dpt}72$ ($0{\dpt}51$ to $1{\dpt}06$), with no axis rotation (Fig.~\ref{fig:javalfit}). The conjugate term is not needed ($p=0{\dpt}84$) and internal astigmatism is present ($p=0{\dpt}001$), but the distance-preserving map $Y=T_b(e^{i\phi}X)$, which contains the simplified rule, is not rejected ($p=0{\dpt}11$). Leaving out one subject at a time, mean intrinsic errors are $0{\dpt}625$\,D with $\beta=0$, $0{\dpt}656$\,D for the full fit, $0{\dpt}649$ and $0{\dpt}689$\,D for the simplified rule by M\"obius translation and as a dioptric vector, $0{\dpt}715$\,D for least squares on power vectors and $0{\dpt}946$\,D for $\hat Y=X$, so the rule and the fitted model cannot be distinguished. With 33 independent subjects and rounded cylinders the analysis is exploratory.

\subsection{Stability after cataract surgery}\label{sub:cataract}

\begin{figure}
\centering
\includegraphics{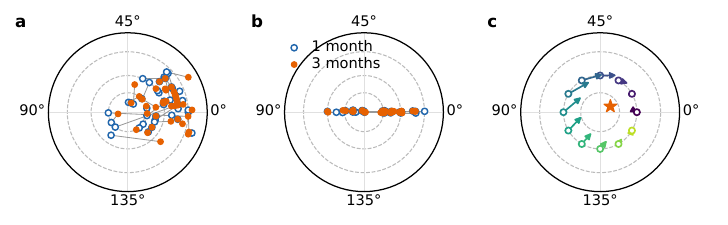}\\[2pt]
\includegraphics{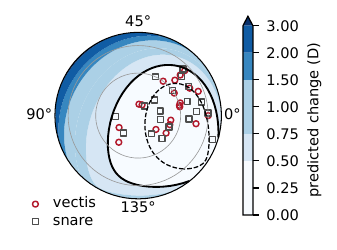}
\caption{Cataract data. Top: (a) small-incision and (b) phacoemulsification eyes at 1 month (open) and 3 months (filled), phacoemulsification points jittered vertically; (c) fitted small-incision map: arrows from 1-month astigmatism of 1\,D at axes $0^\circ,15^\circ,\ldots,165^\circ$ to the fitted medians, the star being $\hat b$. Dashed circles: $K=0{\dpt}5$, 1 and 2\,D. Bottom: predicted change $\dD\{m(X),X\}$ after small-incision surgery, for 1-month cylinder up to 3\,D, below $0{\dpt}25$\,D inside the dashed and below $0{\dpt}5$\,D inside the solid curve; grey circles at 1 and 2\,D; markers: the 40 eyes at 1 month by sub-technique.}\label{fig:cataract}\label{fig:catmap}
\end{figure}

For the stability question of \S~\ref{sub:motivation}, after surgery for brunescent cataract, we use 80 eyes from \citet{bakshi10}: 40 after manual small-incision surgery and 40 after phacoemulsification, fitted separately (Fig.~\ref{fig:cataract}). All phacoemulsification axes are recorded as $90^\circ$ or $180^\circ$, so the predictors lie at finitely many points of the real diameter. Only $b$ and $\gamma=\alpha+\beta$ are then identified (Lemma~\ref{app:lem:gridident}), so for this group stability is the restriction $b=0$, $\gamma=1$ in the chart $(b,\gamma)$. With a residual bootstrap stratified by surgical group, stability after small-incision surgery ($b=0$, $\alpha=1$, $\beta=0$) is rejected ($T_n=2{\dpt}50$, Holm $p=0{\dpt}006$), and the two techniques have different maps (Holm $p=0{\dpt}032$). After small-incision surgery the 1-month astigmatism regresses by about 15\% ($\abs{\hat\alpha}=0{\dpt}85$), a new component of $0{\dpt}30$\,D at axis $15^\circ$ appears, there is no axis-dependent term ($p=0{\dpt}45$), and eyes move towards about 1\,D at axis $0$--$15^\circ$. The equivalence margin of $0{\dpt}5$\,D is illustrative, not a validated threshold, and the bootstrap recomputes the predictor average in every replicate (\S~\ref{app:sub:data-cataract}). After small-incision surgery the mean predicted change is $0{\dpt}24$\,D, and over ten independent runs of 2000 resamples the upper bound averaged $0{\dpt}498$\,D (range $0{\dpt}493$ to $0{\dpt}510$): at $0{\dpt}5$\,D the data neither show nor exclude stability, which is shown in every run only for margins above $0{\dpt}51$\,D. After phacoemulsification the fitted map is the identity, where the bound has no justified level; descriptively, half of the eyes are unchanged and the bound is $0{\dpt}26$\,D. Whether spectacles can be prescribed at one month for small-incision eyes near 1\,D at axis $0$--$15^\circ$ is a hypothesis for prospective study.

\subsection{Comparison with benchmarks on the data}\label{sub:benchdata}

\begin{figure}
\centering
\includegraphics[width=\textwidth]{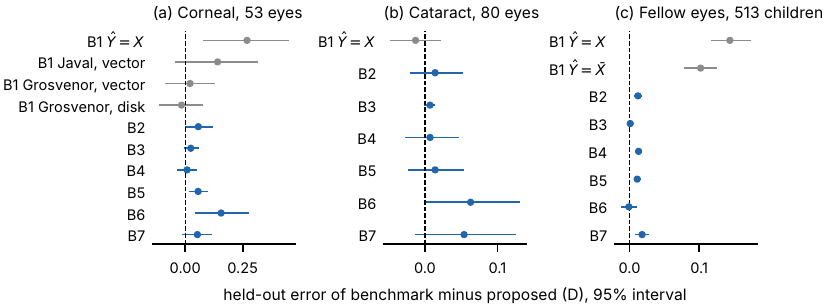}
\caption{Held-out Poincar\'e error of each benchmark minus that of the proposed estimator (D), with 95\% intervals from resampling persons; grey: fixed clinical rules; blue: fitted benchmarks. (a) Corneal data, leave one eye out. (b) Cataract, leave one eye out within technique, pooled. (c) Fellow eyes, 20 repetitions of ten-fold cross-validation. Values of Tables~\ref{app:tab:bench-data} and \ref{app:tab:bench-cat}.}\label{fig:benchdata}
\end{figure}

On held-out data (Fig.~\ref{fig:benchdata}) the proposed fit has the smallest error among fitted methods for Javal's rule and after small-incision surgery, with two competitors within $0{\dpt}024$\,D; after phacoemulsification $\hat Y=X$ is best, and for fellow eyes least-distance methods tie. The hyperbolic geometry shows no predictive advantage over its best Euclidean competitor.

\section{Discussion}\label{sec:discussion}

The model separates an intrinsic intercept, an isotropic transfer and an orientation-dependent or reflecting transfer, and its structural restrictions turn clinical rules into testable hypotheses. We recommend several truth-independent starts, the centred pairs bootstrap unless diagnostics support error homogeneity, no plug-in Wald tests, resampling of persons rather than eyes, and groupwise conformal radii within strata of predictor magnitude.

Theorem~\ref{app:thm:atom} covers an atom at the intercept with continuous responses elsewhere; for rounding at non-zero predictors we have no theory, so the clinical intervals and tests are exploratory. The fellow-eye conclusions concern the conditional median of one eye given the other; direct and mirror exchangeability, $(X,Y)\overset{d}{=}(Y,X)$ and $(X,Y)\overset{d}{=}(\cj{Y},\cj{X})$, are hypotheses about the joint law that we have not tested. When $b=0$ the fitted map is linear in power vectors (Lemma~\ref{lem:powervec}), so the geometry enters only through the loss, which explains the fellow-eye result of Fig.~\ref{fig:benchdata}. Over the curvature family $-\kappa^2$, a curvature selected inside training folds predicted better than the Euclidean fit only for the corneal data, by $0{\dpt}047$\,D, and the fellow-eye reflection holds at every curvature; these comparisons are exploratory (\S~\ref{app:sub:data-curv}). We therefore claim structural and inferential rather than predictive value for the hyperbolic geometry. Unbounded leverage, predictor-dependent dispersion and two eyes per person remain open problems.

\section*{Acknowledgements}
The authors thank the investigators who made the data of \citet{esteban21} and \citet{li19} openly available, and those of \citet{bakshi10} and \citet{biswas16} available on request.

\section*{Declarations}
\emph{Use of artificial intelligence.} The generative assistant Claude (Anthropic) was used for language editing. \emph{Data and code availability.} The fellow-eye data are public on Dryad \citep{li19data}, and the corneal data are in the supporting information of \citet{esteban21}; the cataract data were obtained on request from the authors of \citet{bakshi10} and \citet{biswas16}. 

% Code, seeds, derived results and figures are available at \githubrepo{}; the clinical input files are not redistributed, and \S~\ref{app:sub:data-access} and the repository explain how to obtain them and rerun every analysis.

\clearpage
\appendix
\renewcommand{\thesection}{\Alph{section}}
\setcounter{table}{0}\renewcommand{\thetable}{A\arabic{table}}
\setcounter{figure}{0}\renewcommand{\thefigure}{A\arabic{figure}}
\setcounter{equation}{0}\renewcommand{\theequation}{A\arabic{equation}}
\setcounter{theorem}{0}\renewcommand{\thetheorem}{A\arabic{theorem}}
\setcounter{lemma}{0}\renewcommand{\thelemma}{A\arabic{lemma}}
\setcounter{proposition}{0}\renewcommand{\theproposition}{A\arabic{proposition}}
\setcounter{corollary}{0}\renewcommand{\thecorollary}{A\arabic{corollary}}
\begin{center}{\Large\bfseries Appendix: Supplementary material}\end{center}

\noindent Appendix~\ref{app:sec:geom} gives geometric derivations; Appendix~\ref{app:sec:proofs} the proofs, with the theorem for an atom at the intercept in \S~\ref{app:sub:atom-thm}; Appendices~\ref{app:sec:simdesign}--\ref{app:sec:aligned} the simulation designs, theory for their error laws and results; Appendix~\ref{app:sec:repro} implementation and reproducibility; Appendix~\ref{app:sec:data} details of the three data analyses; Appendix~\ref{app:sec:bench} the comparison with benchmark methods; and Appendix~\ref{app:sec:limits} the scope of the evidence. Tables, figures, equations and results numbered with the prefix A are in this appendix. Numbers with the prefix E refer to the document of extended results, which holds further simulation results, figures of the error laws and a record-level analysis of the corneal data. 

%it is available with the code, replication-level outputs, derived results and figures at \githubrepo{}.

\section{Geometric details}\label{app:sec:geom}

\subsection{Metric, area and radial calibration}\label{app:sub:geom-metric}
Writing $z=re^{i\phi}$ gives $ds^2=4(dr^2+r^2d\phi^2)/(1-r^2)^2$. A radial segment from zero has length $s=\int_0^r2(1-t^2)^{-1}dt=2\artanh r$, and every competing curve has at least this radial variation, so this is the distance. Under $r=\tanh(s/2)$,
\begin{equation}\label{app:eq:area}
ds^2+\sinh^2(s)\,d\phi^2,\qquad dA_\D=\frac{4r}{(1-r^2)^2}\,dr\,d\phi=\sinh(s)\,ds\,d\phi .
\end{equation}
Requiring intrinsic radius $K$ gives $r=\tanh(K/2)$ uniquely, with inverse $K=2\artanh\abs{z}$; the angular inverse is $\arg z\pmod{2\pi}$, or half of it modulo $\pi$ for axial data, undefined at zero. This proves the calibration of \eqref{eq:embed}. Finally $\Log\{\tanh(K/2)e^{iA}\}=Ke^{iA}$, the double-angle vector of clinical vector analysis \citep{naeser90,thibos97}.

\subsection{M\"obius translation and distance}\label{app:sub:geom-mobius}
Direct calculation gives
\begin{equation}\label{app:eq:mobiusderiv}
1-\abs{T_b(w)}^2=\frac{(1-\abs{b}^2)(1-\abs{w}^2)}{\abs{1+\cj{b}w}^2},\qquad T_b'(w)=\frac{1-\abs{b}^2}{(1+\cj{b}w)^2}.
\end{equation}
Thus $T_b$ maps $\D$ onto itself and preserves the line element, and $T_{-b}\{T_b(w)\}=w$. Translating $z$ to zero and applying the radial formula proves \eqref{eq:dist}. With $t=\abs{(w-z)/(1-\cj{z}w)}$ and $\cosh(2\artanh t)=(1+t^2)/(1-t^2)$,
\begin{equation}\label{app:eq:coshdist}
\cosh\dD(z,w)=1+\frac{2\abs{z-w}^2}{(1-\abs{z}^2)(1-\abs{w}^2)} .
\end{equation}
Substituting $z_j=\tanh(K_j/2)e^{iA_j}$ gives $\cosh K_1\cosh K_2-\sinh K_1\sinh K_2\cos(A_1-A_2)$, which is \eqref{eq:cosine}. Rotations and conjugation preserve \eqref{eq:dist} and distribute over M\"obius addition: $e^{i\psi}T_b(w)=T_{e^{i\psi}b}(e^{i\psi}w)$ and $\cj{T_b(w)}=T_{\cj b}(\cj w)$.

\begin{lemma}[Gyroassociativity]\label{app:lem:gyro}
For $a,b,z\in\D$, $T_a\{T_b(z)\}=T_{a\oplus b}(gz)$ with $g=\gyr[a,b]=(1+a\cj b)/(1+\cj ab)$ and $\abs{g}=1$.
\end{lemma}
\begin{proof}
Multiplying numerator and denominator by $1+\cj bz$,
\[
T_a\{T_b(z)\}=\frac{(a+b)+(1+a\cj b)z}{(1+\cj ab)+(\cj a+\cj b)z}.
\]
With $c=a\oplus b=(a+b)/(1+\cj ab)$, the identities $c+gz=\{(a+b)+(1+a\cj b)z\}/(1+\cj ab)$ and $1+\cj cgz=\{(1+\cj ab)+(\cj a+\cj b)z\}/(1+\cj ab)$ give $T_c(gz)=(c+gz)/(1+\cj cgz)$, which equals the previous display. Finally $\abs{1+a\cj b}=\abs{1+\cj ab}$.
\end{proof}

\subsection{Exponential and logarithmic maps at the origin}\label{app:sub:geom-exp}
Radial lines are geodesics and rotations preserve the metric. In the orthonormal tangent coordinate $v$, the unit-speed geodesic from zero in direction $v/\abs{v}$ has disk coordinate $\tanh(t/2)v/\abs{v}$; evaluating at $t=\abs{v}$ gives \eqref{eq:explog}, and inversion gives $\Log$. Write $\Exp(v)=vf(\abs{v})$ with $f(s)=\tanh(s/2)/s$ and $\Log(z)=zk(\abs z)$ with $k(r)=2\artanh(r)/r$. Both $f$ and $k$ have convergent even-power expansions, so both maps are real-analytic, including at zero. In ordinary complex coordinates the metric at zero gives $v$ the norm $2\abs v$; the orthonormal convention accounts for the factor $\tfrac12$ in $\Exp$. At $p\neq0$ the isometry $T_p$ transports the origin frame to $T_p\D$. By \eqref{app:eq:mobiusderiv}, $T_p'(0)=1-\abs p^2>0$, so the transport involves no rotation, and a displacement $dp$ at $p$ has orthonormal coordinates $2\,dp/(1-\abs p^2)$.

\paragraph{Non-contraction} Let $v,w\in\C$ make the angle $\theta$ at the origin. The geodesic triangle $0,\Exp v,\Exp w$ has sides $\abs v$, $\abs w$ and $d=\dD(\Exp v,\Exp w)$ and angle $\theta$ at $0$. In curvature at most zero this angle does not exceed the angle $\bar\theta$ of the Euclidean comparison triangle \citep[Ch.~II{\dpt}1]{bridson99}, so $d^2=\abs v^2+\abs w^2-2\abs v\abs w\cos\bar\theta\geq\abs{v-w}^2$.

\paragraph{Local agreement with vector analysis} In geodesic polar coordinates the metric is $ds^2+\sinh^2(s)d\phi^2$, and in tangent coordinates $v=\Log z$ the Euclidean metric is $ds^2+s^2d\phi^2$. On the geodesically convex ball $\{\dD(0,z)\leq\varepsilon\}$ the two differ by a factor between 1 and $\sinh(\varepsilon)/\varepsilon=1+O(\varepsilon^2)$, so $\abs{v_1-v_2}\leq\dD(z_1,z_2)\leq\abs{v_1-v_2}\{1+O(\varepsilon^2)\}$.

\subsection{Axial representation and widely linear maps}\label{app:sub:geom-axial}
The equality $e^{2i(\Kraw+\pi)}=e^{2i\Kraw}$ gives axial invariance. For $u=u_1+iu_2$ the real matrix of $L_{\alpha,\beta}$ is
\begin{equation}\label{app:eq:Lmatrix}
L=\begin{pmatrix}\alpha_R+\beta_R & -\alpha_I+\beta_I\\ \alpha_I+\beta_I & \alpha_R-\beta_R\end{pmatrix},
\end{equation}
with $\alpha=\alpha_R+i\alpha_I$ and $\beta=\beta_R+i\beta_I$. Conversely every real $2\times2$ matrix $L=(l_{jk})$ arises from $\alpha=\{l_{11}+l_{22}+i(l_{21}-l_{12})\}/2$ and $\beta=\{l_{11}-l_{22}+i(l_{21}+l_{12})\}/2$, so $(\alpha,\beta)\mapsto L$ is a linear bijection, and $\det L=\abs\alpha^2-\abs\beta^2$. For unit $u=e^{iA}$, $\abs{Lu}^2=\abs\alpha^2+\abs\beta^2+2\,\mathrm{Re}(\alpha\cj\beta e^{2iA})$, with maximum and minimum $(\abs\alpha+\abs\beta)^2$ and $(\abs\alpha-\abs\beta)^2$. These give the singular values, the isotropy characterization and \eqref{eq:radial}, since $\dD\{b,m_\vt(x)\}=\dD\{0,\Exp(Lu)\}=\abs{Lu}$. If $m_\vt$ preserves distances, its distance from $m_\vt(0)$ equals $\abs u$ for every $u$, so $L$ is orthogonal; conversely rotations and reflections commute with $\Exp$ and $\Log$ and act on $\D$ as isometries. Orthogonality therefore holds exactly on the two isometry branches of Table~\ref{tab:restrictions}, and the identity requires $b=0$, $\alpha=1$, $\beta=0$.

\subsection{Distance derivatives}\label{app:sub:geom-deriv}
For $p\neq y$ the first variation formula gives $\mathrm{grad}_p\,\dD(p,y)=-U_p(y)$. In curvature $-1$ the Riemannian Hessian is
\begin{equation}\label{app:eq:hess}
\mathrm{Hess}_p\,\dD(p,y)[v,v]=\coth r\,\{\norm v^2-\langle U_p(y),v\rangle^2\},\qquad r=\dD(p,y)>0,
\end{equation}
because polar coordinates about $y$ have metric $dr^2+\sinh^2(r)d\phi^2$, the radial Hessian vanishes and the unit angular Hessian is $(\sinh r)'/\sinh r$. At $p=y$ the one-sided directional derivative is $\norm v$.

\begin{lemma}\label{app:lem:hessorigin}
Let $e\in\D\setminus\{0\}$, $s=\dD(0,e)$ and $u=e/\abs e\in\R^2$. In ordinary coordinates $z=x+iy$ the function $z\mapsto\dD(e,z)$ has gradient $-2u$ and Hessian $4\coth(s)(I_2-uu^\T)$ at $z=0$; in the orthonormal frame these are $-u$ and $\coth(s)(I_2-uu^\T)$, in agreement with \eqref{app:eq:hess}.
\end{lemma}
\begin{proof}
By rotation invariance take $e=r\in(0,1)$, so $\coth s=(1+r^2)/(2r)$. With $\varphi(z)=(z-r)/(1-rz)=-r+(1-r^2)z+r(1-r^2)z^2+O(\abs z^3)$,
\[
\abs{\varphi(z)}=r-(1-r^2)x-r(1-r^2)(x^2-y^2)+\frac{(1-r^2)^2}{2r}y^2+O(\abs z^3).
\]
Expanding $2\artanh\abs{\varphi(z)}$ to second order gives $\dD(r,z)=s-2x+\{(1+r^2)/r\}y^2+O(\abs z^3)$. The orthonormal frame rescales coordinates by 2.
\end{proof}

\subsection{Prediction balls in disk coordinates}\label{app:sub:geom-ball}
For centre $p$ and hyperbolic radius $q<\infty$ put $t=\tanh(q/2)$. By \eqref{eq:dist} the ball is $\abs{y-p}^2\leq t^2\abs{1-\cj py}^2$, and completing the square gives a Euclidean disk with centre and radius
\begin{equation}\label{app:eq:ball}
c=\frac{(1-t^2)p}{1-t^2\abs p^2},\qquad a=\frac{(1-\abs p^2)t}{1-t^2\abs p^2}.
\end{equation}
Its Euclidean centre is generally not $p$. Distances along a diameter add, so the intrinsic magnitudes in the ball range over $[\max(0,K-q),K+q]$ with $K=\dD(0,p)$. When $q<K$, geodesics through the origin are diameters and the half-angle $\omega$ subtended at the origin satisfies $\sin\omega=a/\abs c=t(1-\abs p^2)/\{\abs p(1-t^2)\}=\sinh q/\sinh K$, using $\sinh q=2t/(1-t^2)$ and $\sinh K=2\abs p/(1-\abs p^2)$. For axial data the half-width in axis is $\omega/2$.

\subsection{Analytic differential of the regression map}\label{app:sub:geom-diff}
Write $u=\Log x$, $v=\alpha u+\beta\cj u$, $w=\Exp v$ and $p=T_b(w)$ with $b=\Exp(\tau_b)$. With $f(s)=\tanh(s/2)/s$ for $s>0$ and $f(0)=1/2$, the real differential of $\Exp$ is
\begin{equation}\label{app:eq:dexp}
D\Exp(v)[h]=f(s)h+f'(s)\frac{\mathrm{Re}(\cj vh)}{s}v,\qquad f'(s)=\frac{(s/2)\sech^2(s/2)-\tanh(s/2)}{s^2}\quad(s=\abs v>0),
\end{equation}
and $D\Exp(0)[h]=h/2$. In a real parameter direction $a=(a_1,\ldots,a_6)^\T$ let $db=D\Exp(\tau_b)[a_1+ia_2]$, $dv=(a_3+ia_4)u+(a_5+ia_6)\cj u$ and $dw=D\Exp(v)[dv]$. With $D_0=1+\cj bw$, the complex differential of $p$ is
\begin{equation}\label{app:eq:dp}
dp=\frac{(db+dw)D_0-(b+w)(\cj{db}\,w+\cj b\,dw)}{D_0^2},
\end{equation}
with orthonormal representation $2\,dp/(1-\abs p^2)$ at $p$. Taking $a$ to be each standard basis vector gives the real $2\times6$ matrix $J_\eta(x)$. The residual $e=T_{-p}(y)$ has unit direction $e/\abs e$ for $y\neq p$, and by first variation
\begin{equation}\label{app:eq:scoreexplicit}
a^\T\psi(Z;\eta)=-\mathrm{Re}\left\{\frac{2\,\cj e\,dp}{(1-\abs p^2)\abs e}\right\}.
\end{equation}
At $y=p$ the directional derivative is $2\abs{dp}/(1-\abs p^2)$, and every $J^\T t$ with $\norm t\leq1$ is a subgradient; zero is one selection, but a sum of arbitrary selections need not vanish at a minimizer. These formulas do not smooth the criterion.

\section{Proofs}\label{app:sec:proofs}

Table~\ref{app:tab:proofs} lists every formal result of the paper and of this supplement and where its proof is given.

\begin{table}
\caption{Formal results and the location of their proofs}\label{app:tab:proofs}
\centering\footnotesize
\begin{tabular}{lll@{\qquad}lll}
\toprule
Result & Content & Proof & Result & Content & Proof\\
\midrule
Proposition~\ref{prop:centring} & centring & \S~\ref{app:sub:pf-model} & Corollary~\ref{cor:centredboot} & centred pairs bootstrap & \S~\ref{app:sub:pf-contrast}\\
Corollary~\ref{cor:target} & regression target & \S~\ref{app:sub:pf-model} & Lemma~\ref{lem:powervec} & power vectors & \S~\ref{app:sub:pf-powervec}\\
Proposition~\ref{prop:ident} & identification & \S~\ref{app:sub:pf-model} & Lemma~\ref{app:lem:gyro} & gyroassociativity & \S~\ref{app:sub:geom-mobius}\\
Proposition~\ref{prop:equiv} & equivariance & \S~\ref{app:sub:pf-model} & Lemma~\ref{app:lem:hessorigin} & distance derivatives & \S~\ref{app:sub:geom-deriv}\\
Proposition~\ref{prop:exist} & existence & \S~\ref{app:sub:pf-model} & Lemma~\ref{app:lem:centdesign} & centring of designs & \S~\ref{app:sub:sim-centring}\\
 & & & Lemma~\ref{app:lem:gridident} & finite-grid identification & \S~\ref{app:sub:pf-model}\\
Theorem~\ref{thm:consistency} & consistency & \S~\ref{app:sub:pf-consistency} & Lemma~\ref{app:lem:radial} & radial regularity & \S~\ref{app:sub:sim-regularity}\\
Theorem~\ref{thm:normality} & asymptotic normality & \S~\ref{app:sub:pf-normality} & Lemma~\ref{app:lem:laplace} & Laplace likelihood & \S~\ref{app:sub:sim-regularity}\\
Proposition~\ref{prop:sandwich} & geometric sandwich & \S~\ref{app:sub:pf-sandwich} & Lemma~\ref{app:lem:leverage} & unbounded leverage & \S~\ref{app:sub:sim-leverage}\\
Corollary~\ref{cor:isotropic} & isotropic errors & \S~\ref{app:sub:pf-sandwich} & Lemma~{E1} & residual decomposition & \S~{E9\textperiodcentered 5}\\
Theorem~\ref{thm:bootstrap} & pairs bootstrap & \S~\ref{app:sub:pf-bootstrap} & Lemma~\ref{app:lem:orientation} & orientation & \S~\ref{app:sub:data-fellow}\\
Theorem~\ref{thm:contrast} & loss contrast & \S~\ref{app:sub:pf-contrast} & Lemma~\ref{app:lem:atom} & atom at the origin & \S~\ref{app:sub:data-fellow}\\
Theorem~\ref{app:thm:atom} & atom at the intercept & \S~\ref{app:sub:pf-atom} & Lemma~\ref{app:lem:sharp} & sharp minimum & \S~\ref{app:sub:pf-atom}\\
 & & & Lemma~\ref{app:lem:unifG} & uniform control & \S~\ref{app:sub:pf-atom}\\
\bottomrule
\end{tabular}

\end{table}

Throughout, $\norm\cdot$ is the Euclidean norm, $L$ is the matrix \eqref{app:eq:Lmatrix} with operator norm $\abs\alpha+\abs\beta$, and $K_X=\dD(0,X)=\abs{\Log X}$. The Lipschitz bound of Assumption~\ref{ass:regularity} holds if $\sup_{\eta\in N}\norm{J_\eta(X)}$ has a finite second moment; bounded predictor support and compact $N$ suffice, whereas a first radial moment of $X$ does not, because $\norm{J_\eta(x)}$ grows like $\sinh K_x$.

\subsection{Centring, identification, equivariance and existence}\label{app:sub:pf-model}

\begin{proof}[Proof of Proposition~\ref{prop:centring}]
The result is the classical characterization of a geometric median \citep{kemperman87,yang10}; we include a short proof in the present notation. The disk is a Hadamard manifold, so $e\mapsto\dD(w,e)$ is geodesically convex for each $w$, and $F(e)=E\{\dD(\varepsilon,e)\}$ is convex and finite. (a) By convexity the origin is a global minimizer if and only if the one-sided derivative of $F$ at $0$ is non-negative along every geodesic through $0$, that is, along every unit direction $v\in\C$ of a diameter. For $\varepsilon=0$ the directional derivative is $\norm v=1$; for $\varepsilon\neq0$ it is $-\langle U,v\rangle$ (Lemma~\ref{app:lem:hessorigin}). The difference quotients are bounded by the Lipschitz constant of the distance, so dominated convergence gives $F'(0;v)=p-\langle E\{U\ind(\varepsilon\neq0)\},v\rangle$, which is non-negative for every unit $v$ if and only if $\abs{E\{U\ind(\varepsilon\neq0)\}}\leq p$. (b) In curvature $-1$, $e\mapsto\dD(w,e)$ is strictly convex along every geodesic segment not contained in a complete geodesic through $w$. If $e_1\neq e_2$ were both medians, $F$ would be constant on $[e_1,e_2]$, so $\dD(w,\cdot)$ would be affine there for almost every $w$ in the support of $\varepsilon$, which forces the support onto the geodesic through $e_1,e_2$ \citep{yang10}.
\end{proof}

If $\varepsilon$ and $-\varepsilon$ have the same law, then $E\{U\ind(\varepsilon\neq0)\}=0$ and the origin is a median; it is unique unless $\varepsilon$ lies on one geodesic, and when $\varepsilon$ is symmetric on a diameter and bounded away from zero the median set is a non-degenerate segment.

\begin{proof}[Proof of Corollary~\ref{cor:target}]
Fix $x$ and write $p=m_{\vt_0}(x)$. Since $T_{-p}$ is an isometry and $T_{-p}(Y)=\varepsilon$, $\dD(Y,q)=\dD\{\varepsilon,T_{-p}(q)\}$, so by \eqref{eq:centring} the conditional risk is uniquely minimized at $T_{-p}(q)=0$, that is, at $q=p$.
\end{proof}

\begin{proof}[Proof of Proposition~\ref{prop:ident}]
For fixed $\vt$ the isometry property gives $\dD\{b,m_\vt(x)\}=\abs{Lu}$, and the triangle inequality gives
\begin{equation}\label{app:eq:envelope}
\ell(Z;\vt)\leq\dD(0,Y)+\dD(0,b)+(\abs\alpha+\abs\beta)\dD(0,X),
\end{equation}
so all risks are finite. By Corollary~\ref{cor:target} the conditional risk difference relative to the true median is non-negative and vanishes only if the fitted point equals it, so $Q(\vt)=Q(\vt_0)$ if and only if $m_\vt(X)=m_{\vt_0}(X)$ almost surely. (a) By continuity the equality extends to the support of $X$, which contains an open set. Both maps are real-analytic on the connected disk (\S~\ref{app:sub:geom-exp} and the rational M\"obius formula), so by the identity principle they agree on $\D$. Evaluating at zero gives $b=b_0$. Applying $T_{-b}$ and $\Log$ gives $L_{\alpha,\beta}u=L_{\alpha_0,\beta_0}u$ for all $u$, and $u=1$ and $u=i$ identify both coefficients. (b) For $x=\tanh(t/2)e^{i\omega}$, $t\in\R$, we have $u=te^{i\omega}$ and $\alpha u+\beta\cj u=te^{i\omega}\gamma$ with $\gamma=\alpha+\beta e^{-2i\omega}$, so $m_\vt(x)=T_b\{\Exp(te^{i\omega}\gamma)\}$ depends on $\vt$ only through $(b,\gamma)$. Conversely, equality for $t$ in an interval extends to all $t$ by analyticity; $t=0$ gives $b=b_0$, and then $\gamma=\gamma_0$ because $\Exp$ is injective.
\end{proof}

\begin{proof}[Proof of Proposition~\ref{prop:equiv}]
(a) With $u'=\Log(e^{i\phi}x)=e^{i\phi}u$, $e^{i\psi}(\alpha u+\beta\cj u)=e^{i(\psi-\phi)}\alpha u'+e^{i(\psi+\phi)}\beta\cj{u'}$. Rotations commute with $\Exp$ and distribute over translations (\S~\ref{app:sub:geom-mobius}), so $e^{i\psi}m_\vt(x)=T_{e^{i\psi}b}[\Exp\{e^{i\psi}(\alpha u+\beta\cj u)\}]=m_{\vt'}(e^{i\phi}x)$. (b) By Lemma~\ref{app:lem:gyro}, $T_c[T_b\{\Exp(v)\}]=T_{c\oplus b}\{g\Exp(v)\}=T_{c\oplus b}\{\Exp(gv)\}$, and $gv=(g\alpha)u+(g\beta)\cj u$. (c) Conjugation distributes over translations and commutes with $\Exp$, and $\cj{\alpha u+\beta\cj u}=\cj\beta u+\cj\alpha\cj u$; the second identity follows on replacing $u$ by $\cj u=\Log\cj x$. For the estimator, let $\Gamma$ be an isometry with $\Gamma\circ m_\vt=m_{\pi(\vt)}$ for a bijection $\pi$ of the parameter space. Then the criterion computed from $\{(X_i,\Gamma Y_i)\}$ at $\pi(\vt)$ equals $Q_n(\vt)$, so the minimizers correspond, fitted values are mapped by $\Gamma$, and residual radii and loss contrasts are unchanged. The same argument applies to rotations and reflections of the predictor. For a restricted contrast with null set $\Theta_0$, minimizing over $\Theta_0$ with data $Z$ is the same as minimizing over $\pi(\Theta_0)$ with data $\Gamma Z$, so $T_n(Z;\Theta_0)=T_n\{\Gamma Z;\pi(\Theta_0)\}$, and the same null is tested on the transformed data if and only if $\pi(\Theta_0)=\Theta_0$. These identities concern minimum values and the sets of minimizers. A reported estimate is equivariant only if the selection among minimizers is: our starting values (the tangent least-squares fit and the identity map) are equivariant under rotations and conjugations, but random perturbations of them are not, and a M\"obius translation of the response changes the least-squares start.
\end{proof}

Table~\ref{app:tab:equivnulls} applies $\pi$ to the nulls of Table~\ref{tab:restrictions} for the four isometries used in practice: (i) a common change of axis reference, Proposition~\ref{prop:equiv}(a) with $\phi=\psi$, $\pi(b,\alpha,\beta)=(e^{i\psi}b,\alpha,e^{2i\psi}\beta)$; (ii) mirror-imaging the response alone, $\pi(b,\alpha,\beta)=(\cj b,\cj\beta,\cj\alpha)$; (iii) mirror-imaging both eyes, $\pi(b,\alpha,\beta)=(\cj b,\cj\alpha,\cj\beta)$; (iv) a M\"obius translation of the response by $c$, $\pi(b,\alpha,\beta)=(c\oplus b,g\alpha,g\beta)$ with $g=\gyr[c,b]$, $\abs g=1$.

\begin{table}
\caption{Action of the induced parameter maps on the nulls of Table~\ref{tab:restrictions}. P: the null is preserved, $\pi(\Theta_0)=\Theta_0$; $\leftrightarrow$: exchanged with the null named; $\mapsto$: mapped to a set outside the table; --: not preserved in general. Mirror symmetry, $b=0$, $\alpha=0$, $\beta=1$, is the fixed rule $\cj X$}\label{app:tab:equivnulls}
\centering\footnotesize
\resizebox{\textwidth}{!}{\begin{tabular}{lcccc}
\toprule
Null & (i) axis reference & (ii) mirror response & (iii) mirror both & (iv) translate response\\
\midrule
$\beta=0$ & P & $\leftrightarrow$ $\alpha=0$ & P & P\\
$\alpha=0$ & P & $\leftrightarrow$ $\beta=0$ & P & P\\
Scale without rotation & P & $\mapsto$ $\alpha=0$, $\beta>0$ real & P & --\\
Orientation-preserving isometry & P & $\leftrightarrow$ orientation-reversing & P & P\\
Orientation-reversing isometry & P & $\leftrightarrow$ orientation-preserving & P & P\\
Translation of the predictor & P & $\mapsto$ $\alpha=0$, $\beta=1$ & P & --\\
Zero intercept & P & P & P & --\\
Identity & P & $\leftrightarrow$ mirror symmetry & P & --\\
Mirror symmetry & -- & $\leftrightarrow$ identity & P & --\\
Other fixed rules $\vt=\vt^\dagger$ & -- & -- & -- & --\\
Coordinate of $\alpha$ & P & $\mapsto$ coordinate of $\beta$ & P if real part or $c=0$ & --\\
Coordinate of $b$ or $\beta$ & -- & $\mapsto$ coordinate of $b$ or $\alpha$ & P if real part or $c=0$ & --\\
\bottomrule
\end{tabular}}

\end{table}

\begin{lemma}[Identification on a finite diameter design]\label{app:lem:gridident}
Suppose that \eqref{eq:centring} holds, that $E\{\dD(0,Y)\}+E\{\dD(0,X)\}<\infty$, and that $X$ takes values $x_t=\tanh(t/2)e^{i\omega}$, $t\in\mathcal T$, where $\mathcal T\subset\R$ is finite and contains at least two distinct values of positive probability. Then $Q(\vt)=Q(\vt_0)$ if and only if $b=b_0$ and $\gamma=\gamma_0$, where $\gamma=\alpha+\beta e^{-2i\omega}$.
\end{lemma}
\begin{proof}
By Corollary~\ref{cor:target}, $Q(\vt)=Q(\vt_0)$ if and only if $m_\vt(x_t)=m_{\vt_0}(x_t)$ for every $t\in\mathcal T$ of positive probability; this uses the conditional-median condition at each support point, and nothing about the error law beyond \eqref{eq:centring}. With $u=\Log x_t=te^{i\omega}$, $\alpha u+\beta\cj u=te^{i\omega}(\alpha+\beta e^{-2i\omega})=te^{i\omega}\gamma$, so
\[
p_t=m_\vt(x_t)=T_b\{\Exp(te^{i\omega}\gamma)\}
\]
depends on $\vt$ only through $(b,\gamma)$. The curve $t\mapsto\Exp(te^{i\omega}\gamma)$ is the geodesic through the origin in direction $e^{i\omega}\gamma$ traversed at constant speed $\abs\gamma$, and $T_b$ is an isometry, so $t\mapsto p_t$ is a geodesic through $b=p_0$ traversed at speed $\abs\gamma$, and $\dD(p_{t_1},p_{t_2})=\abs{t_1-t_2}\abs\gamma$. Let $t_1\neq t_2$ be support values. If $p_{t_1}=p_{t_2}$, then $\gamma=0$ and $b=p_{t_1}$. Otherwise the two distinct points determine the oriented geodesic and the speed, hence the constant-speed parametrization that takes the values $p_{t_1}$ and $p_{t_2}$ at $t_1$ and $t_2$, and therefore its position $b$ at $t=0$. Then for any support value $t_j\neq0$, $\Log\{T_{-b}(p_{t_j})\}=t_je^{i\omega}\gamma$, so
\[
\gamma=\frac{e^{-i\omega}\Log\{T_{-b}(p_{t_j})\}}{t_j}.
\]
For the real diameter, $\omega=0$, the factor $e^{-i\omega}$ is one. Hence two parameters with the same conditional medians at $t_1$ and $t_2$ have the same $(b,\gamma)$, and the converse is immediate.
\end{proof}

On such a design, estimation and inference are carried out in the identified reduced chart $(b,\gamma)\in\D\times\C$, of real dimension 4, with the criterion $Q_n$ written as a function of $(b,\gamma)$. A restriction is testable only through its image in this chart, and its rank is counted there: on the real diameter the identity $b=0$, $\alpha=1$, $\beta=0$ becomes $b=0$, $\gamma=1$, of rank 4 rather than 6; $\beta=0$ alone imposes nothing; and equality of the maps of two groups, one observed on the diameter, imposes equality of $(b,\gamma)$, rank 4. The loss contrast itself does not depend on the chart, and the bootstrap calibrations of \S~\ref{sub:tests} do not use the rank; the regular theory of \S~\ref{sub:asymp} applies in the reduced chart when its conditions hold there.

\begin{proof}[Proof of Proposition~\ref{prop:exist}]
$Q_n$ is continuous on $\D\times\C^2$. Let $Q_n(\vt_k)\leq c$ and write $m_{k,i}=m_{\vt_k}(X_i)$ and $w_{k,i}=\Exp(L_ku_i)$. Then $\dD(0,m_{k,i})\leq nc+\max_j\dD(0,Y_j)=:\varrho$ for every $i$. Since $T_{b_k}$ is an isometry and $\Exp$ does not contract (\S~\ref{app:sub:geom-exp}), $\abs{L_k(u_i-u_j)}\leq\dD(w_{k,i},w_{k,j})=\dD(m_{k,i},m_{k,j})\leq2\varrho$. The $u_i$ are not collinear, so the differences $u_i-u_j$ span $\R^2$ and $\{L_k\}$ is bounded. Then $\dD(0,b_k)\leq\varrho+\norm{L_k}\abs{u_1}$ is bounded, so sublevel sets are bounded and closed, hence compact.
\end{proof}

\subsection{Consistency}\label{app:sub:pf-consistency}

\begin{proof}[Proof of Theorem~\ref{thm:consistency}]
On $H$ the bound \eqref{app:eq:envelope} supplies an integrable envelope, and the loss is continuous in $\eta$ for every observation. For each point, dominated convergence makes the expected supremum of the absolute loss difference over a shrinking neighbourhood tend to zero; a finite subcover and the law of large numbers give $\sup_{H}\abs{Q_n-Q}\to0$ in probability, and the same domination gives continuity of $Q$. By Proposition~\ref{prop:ident}(a) and compactness, $\inf\{Q(\eta)-Q(\eta_0):\eta\in H,\norm{\eta-\eta_0}\geq\epsilon\}>0$ for every $\epsilon>0$ for which the set is non-empty. The approximate minimizer satisfies $Q(\heta)-Q(\eta_0)\leq2\sup_H\abs{Q_n-Q}+o_p(1)=o_p(1)$, and separation gives consistency. For an unrestricted estimator the argument holds on the localization event.
\end{proof}

\subsection{Geometric sandwich and isotropic errors}\label{app:sub:pf-sandwich}

\begin{proof}[Proof of Proposition~\ref{prop:sandwich}]
\emph{Lipschitz bound.} With bounded predictor support and compact $N$, the map $(\eta,x)\mapsto m_\eta(x)$ and its derivatives are bounded on a compact set whose image is a compact subset of $\D$, so the Lipschitz condition holds with a constant $\Lambda$.

\emph{Differentiation under the expectation.} Fix $x$ and let $F_x(p)=E\{\dD(Y,p)\mid X=x\}$. The bounded first variation gives the gradient of $F_x$. Along a short geodesic of length $t$ from $p$, split the difference quotient of the gradient into two parts. Responses within distance $2t$ of $p$ have conditional probability $O(t^2)$ by the bounded density, and their gradient difference is at most two after parallel transport, so they contribute $O(t)$. On the complement, the Hessian \eqref{app:eq:hess} along the geodesic is bounded by a constant times $1+1/r$ at the initial point, and by \eqref{app:eq:area} the conditional expectation of $r^{-1}\ind(r<\delta)$ is $O(\delta)$, since $\int_0^\delta r^{-1}\sinh r\,dr=O(\delta)$. This justifies differentiating under the expectation. Uniform integrability near zero and continuity away from zero give continuity of the integrated Hessian, and bounded derivatives and the uniform density bound justify integration over $X$.

\emph{The matrices.} For a parameter direction $a$ and $r_\eta=\dD\{Y,m_\eta(X)\}>0$, the chain rule and \eqref{app:eq:hess} give
\begin{equation}\label{app:eq:secondderiv}
D^2\ell(Z;\eta)[a,a]=\coth r_\eta\{\norm{J_\eta a}^2-\langle U,J_\eta a\rangle^2\}-\langle U,\nabla^2_\eta m[a,a]\rangle,
\end{equation}
where $U=U_{m_\eta(X)}(Y)$ and $\nabla^2_\eta m$ is the covariant second derivative of the regression map. At the truth $U$ is the direction of $\varepsilon$ transported to the fitted point, and $E(U\mid X)=0$ by Proposition~\ref{prop:centring}, so the second term averages to zero and the stated forms of $A$ and $B$ follow; at the origin Lemma~\ref{app:lem:hessorigin} gives the curvature $\coth(R)(I_2-UU^\T)$ directly.

\emph{Positive definiteness.} This step uses the hypotheses inherited from earlier results: centring \eqref{eq:centring}, used above for $E(U\mid X)=0$; an open set in the support of $X$, as in Proposition~\ref{prop:ident}(a); and the non-degeneracy of the conditional direction law. By the last, $E\{\coth R(I_2-UU^\T)\mid X\}$ and $E(UU^\T\mid X)$ are positive definite for almost every $X$, and by the bounded density and \eqref{app:eq:area} their entries are bounded, which with bounded $J_0$ gives integrability of the Hessian. Without the open-set condition the conclusion can fail: if $X=0$ almost surely, $m_\vt(X)=b$, the four slope columns of $J_0$ vanish and $\mathrm{rank}(A)\leq2$. With it, if $J_0(X)a=0$ almost surely, the derivative of the map vanishes on the design support, which contains an open set, hence on $\D$ by analyticity. At $x=0$ invertibility of $D\Exp(\tau_{b0})$ forces $a_1=a_2=0$; with $db=0$, invertibility of $DT_{b_0}$ and $D\Exp(v)$ forces $dv=0$ for all $u$, so the remaining coordinates vanish. Thus $a\neq0$ implies $J_0(X)a\neq0$ with positive probability, and $a^\T Aa>0$; the same reasoning shows that $B$ is positive definite.
\end{proof}

\begin{proof}[Proof of Corollary~\ref{cor:isotropic}]
If the direction is uniform and independent of $R$ and $X$, then $E(UU^\T\mid X)=I_2/2$ and $E\{\coth R(I_2-UU^\T)\mid X\}=(\cE/2)I_2$. Hence $A=(\cE/2)M$, $B=M/2$ and $\Sigma=(2/\cE)^2M^{-1}(M/2)M^{-1}=(2/\cE^2)M^{-1}$. Finally $\coth(2\artanh\varrho)=(1+\varrho^2)/(2\varrho)$ with $\varrho=\abs \varepsilon$.
\end{proof}

\subsection{Asymptotic normality}\label{app:sub:pf-normality}

\begin{proof}[Proof of Theorem~\ref{thm:normality}]
The argument is that of \citet[Theorem~5.23]{vandervaart98}; we give it to make the bracketing step and the role of the non-smooth points explicit. Write $P$ for the joint law and $\mathbb{G}_n=n^{1/2}(P_n-P)$. By the no-atom condition the loss is differentiable at $\eta_0$ almost surely, with derivative \eqref{eq:score}. The triangle inequality and the Lipschitz condition give $\abs{\ell(Z;\eta)-\ell(Z;\eta')}\leq\dD\{m_\eta(X),m_{\eta'}(X)\}\leq \Lambda(X)\norm{\eta-\eta'}$, a bound free of $Y$. Dominated convergence yields $L_2(P)$-differentiability: for $r_h(Z)=\ell(Z;\eta_0+h)-\ell(Z;\eta_0)-h^\T\psi(Z;\eta_0)$, $\sup_{0<\norm h\leq\delta}Pr_h^2/\norm h^2\to0$ as $\delta\downarrow0$. Also $P\psi=0$ by conditional centring.

The Lipschitz class of loss differences on a ball of radius $\delta$ has $L_2(P)$ envelope $\delta\Lambda$, and its bracketing number at radius $\epsilon\delta\norm\Lambda_{P,2}$ is at most $(C/\epsilon)^6$ for $0<\epsilon<1$: cover the parameter ball by a grid of mesh proportional to $\epsilon\delta$ and bracket each grid function by adding and subtracting the mesh times $\Lambda$. The entropy integral is finite, and the bracketing maximal inequality gives $\varepsilon\sup_{\norm h\leq\delta}\abs{\mathbb{G}_n(\ell_{\eta_0+h}-\ell_{\eta_0})}\lesssim\delta$. For the rescaled class $r_{\delta t}/\delta$, $\norm t\leq C$, the same entropy bound holds relative to the envelope $2C\Lambda$; its pointwise supremum tends to zero almost surely by differentiability, so its $L_2$ norm tends to zero, and symmetrization with the entropy integral, split at a small relative radius that is then decreased, gives $\sup_{\norm t\leq C}\abs{\mathbb{G}_n(n^{1/2}r_{t/n^{1/2}})}=o_p(1)$ for each fixed $C$ \citep{vandervaart96,vandervaart98}.

By the quadratic expansion the population excess loss is locally bounded below by $c\norm h^2$ for some $c>0$, and consistency localizes the estimator. Consider dyadic shells with outer radii $\delta_j=2^{j+1}K/n^{1/2}$ and inner radii $\delta_j/2$. An approximate minimum outside $K/n^{1/2}$ requires an empirical fluctuation of order $\delta_j^2$ or an optimization error of that order. The maximal inequality and Markov's inequality bound the sum of the fluctuation probabilities by $\sum_{j\geq0}C/(n^{1/2}\delta_j)=O(1/K)$, and the $o_p(n^{-1})$ optimization error is negligible, so $n^{1/2}(\heta-\eta_0)=O_p(1)$. Combining the population expansion with stochastic equicontinuity, uniformly on bounded sets of $t$,
\begin{equation}\label{app:eq:lqa}
n\{Q_n(\eta_0+t/n^{1/2})-Q_n(\eta_0)\}=t^\T S_n+\tfrac12t^\T At+o_p(1),\qquad S_n=n^{-1/2}\sum_{i=1}^n\psi(Z_i;\eta_0).
\end{equation}
The quadratic has minimizer $-A^{-1}S_n$ and excess $\tfrac12(t+A^{-1}S_n)^\T A(t+A^{-1}S_n)$. Tightness, the uniform remainder and the optimization tolerance imply $n^{1/2}(\heta-\eta_0)+A^{-1}S_n=o_p(1)$, and $S_n\to N(0,B)$ in distribution. No sample Hessian at a zero residual and no exact empirical score equation is required.
\end{proof}

\paragraph{Misspecified models} The proof uses centring only to obtain $P\psi(\cdot;\eta_0)=0$. If the model is misspecified and $\eta^\star$ is the unique minimizer of $Q$ on $H$, interior to $H$, the consistency proof applies with $\eta^\star$ in place of $\eta_0$, because it uses only the envelope, continuity and separation of the minimizer. If Assumption~\ref{ass:regularity} holds at $\eta^\star$, $Q$ is differentiable there, with gradient $P\psi(\cdot;\eta^\star)$ by dominated convergence and the no-atom condition, so $P\psi(\cdot;\eta^\star)=0$ is the first-order condition, and the rest of the proof is unchanged. The curvature is the Hessian of $Q$ at $\eta^\star$, obtained by averaging \eqref{app:eq:secondderiv}. Here $\nabla^2_\eta m[a,a]$ is the covariant acceleration at $t=0$ of the curve $t\mapsto p(t)=m_{\eta^\star+ta}(x)$ for the Levi-Civita connection of $ds^2=4\abs{dz}^2/(1-\abs z^2)^2$; in the complex coordinate it is $\ddot p+2\cj p\,\dot p^2/(1-\abs p^2)$, and in the orthonormal frame at $p$ it is multiplied by $2/(1-\abs p^2)$. Differentiation under the expectation at $\eta^\star$ is justified as in the proof of Proposition~\ref{prop:sandwich} if $X$ has bounded support, $\pr\{Y=m_{\eta^\star}(X)\}=0$, and the conditional law of $Y$ given $X$ has a density bounded on a fixed neighbourhood of $m_{\eta^\star}(X)$ uniformly in $X$; $J$ and $\nabla^2_\eta m$ are then bounded on the compact image. At $\eta^\star$, $E(U\mid X)$ need not vanish, so the term $-E\langle U,\nabla^2_\eta m[a,a]\rangle$ vanishes under conditional median centring but need not vanish under misspecification, and the forms of $A$ in Proposition~\ref{prop:sandwich} and of $\Sigma$ in Corollary~\ref{cor:isotropic} need not hold. The bootstrap and contrast results transfer in the same way. Under the recentred E0 laws the conditional median is $T_{m_{\vt_0}(X)}(e_0)$ with $e_0\neq0$ (Lemma~\ref{app:lem:centdesign}(d)), so those designs are misspecified with target $\vt^\star$; we neither use the sandwich formula for them nor treat their coverage, which is computed about $\vt_0$, as a check of the correctly specified theory (\S~{E9\textperiodcentered 1}).

\subsection{Pairs bootstrap and smooth functionals}\label{app:sub:pf-bootstrap}

\begin{proof}[Proof of Theorem~\ref{thm:bootstrap}]
Write $P_n^*$ for the empirical law of the pairs resample and $\mathbb{G}_n^*=n^{1/2}(P_n^*-P_n)$. The compact uniform law of \S~\ref{app:sub:pf-consistency} also holds conditionally in probability for $P_n^*$, by the finite cover, conditional laws of large numbers at grid points and empirical convergence of the integrable bracket widths; this gives conditional consistency. For the shrinking rescaled remainder classes, the pointwise supremum has empirical squared norm $o_p(1)$: its expectation tends to zero by dominated convergence, and Markov's inequality applies to its empirical average. The conditional entropy bound is the same grid bound with the empirical norm of $\Lambda$, which is $O_p(1)$. Conditional symmetrization and the entropy integral therefore make the bootstrap empirical-process remainder $o_{p^*}(1)$ in probability, and the local maximal inequality holds in conditional expectation. The dyadic-shell argument, applied with $Q_n^*-Q=(P_n^*-P_n)\ell+(P_n-P)\ell$, gives $n^{1/2}(\heta^*-\eta_0)=O_{p^*}(1)$ in probability. The quadratic expansion with empirical process $\mathbb{G}_n+\mathbb{G}_n^*$ yields, uniformly on bounded $t$,
\[
n\{Q_n^*(\eta_0+t/n^{1/2})-Q_n^*(\eta_0)\}=t^\T(S_n+S_n^*)+\tfrac12t^\T At+o_{p^*}(1),\qquad S_n^*=\mathbb{G}_n^*\psi(\cdot;\eta_0).
\]
Completing the square and subtracting the representation of Theorem~\ref{thm:normality} gives $n^{1/2}(\heta^*-\heta)=-A^{-1}S_n^*+o_{p^*}(1)$, and the conditional multivariate bootstrap central limit theorem for the square-integrable score yields $S_n^*\to N(0,B)$ in probability.
\end{proof}

\paragraph{The equivalence functional} Write $h_\eta(x)=\dD\{m_\eta(x),x\}$ and $\hat\Delta=P_nh_{\heta}$. Suppose that $\eta\mapsto h_\eta(X)$ is differentiable at $\eta_0$ almost surely, which holds when the fixed points of $m_{\eta_0}$ form a null set for the law of $X$, and that $\abs{h_\eta(X)-h_{\eta'}(X)}\leq\Lambda(X)\norm{\eta-\eta'}$ near $\eta_0$ with $E\Lambda(X)^2<\infty$; the latter follows from the triangle inequality and Assumption~\ref{ass:regularity}. Then $\hat\Delta-\Delta_0=(P_n-P)h_{\eta_0}+(P_n-P)(h_{\heta}-h_{\eta_0})+P(h_{\heta}-h_{\eta_0})$. The middle term is $o_p(n^{-1/2})$ by the maximal inequality of \S~\ref{app:sub:pf-normality} applied to this Lipschitz class, and dominated convergence gives $P(h_{\heta}-h_{\eta_0})=\dot\Delta^\T(\heta-\eta_0)+o_p(n^{-1/2})$ with $\dot\Delta=E\{\partial_\eta h_{\eta_0}(X)\}$. With Theorem~\ref{thm:normality},
\[
n^{1/2}(\hat\Delta-\Delta_0)=n^{-1/2}\sum_{i=1}^n\{h_{\eta_0}(X_i)-\Delta_0-\dot\Delta^\T A^{-1}\psi(Z_i;\eta_0)\}+o_p(1).
\]
The same decomposition holds conditionally for $\hat\Delta^*=P_n^*h_{\heta^*}$, by the arguments of the proof of Theorem~\ref{thm:bootstrap}, so the pairs bootstrap reproduces both terms when the predictor average is recomputed in each resample, $\hat\Delta^*=n^{-1}\sum_ih_{\heta^*}(X_i^*)$. If instead the replicate averages over the original predictors, $n^{-1}\sum_ih_{\heta^*}(X_i)$, its conditional fluctuation is $\dot\Delta_n^\T(\heta^*-\heta)$ to first order, and the term $(P_n^*-P_n)h_{\heta}$ that mimics $(P_n-P)h_{\eta_0}$ is lost; the bootstrap variance then estimates $\dot\Delta^\T\Sigma\dot\Delta$ instead of $\sigma_\Delta^2=\var\{h_{\eta_0}(X)-\dot\Delta^\T A^{-1}\psi(Z;\eta_0)\}$, which differ in general. Section~\ref{app:sec:aligned} compares the two versions by simulation. If $\sigma_\Delta^2>0$, the conditional law of $n^{1/2}(\hat\Delta^*-\hat\Delta)$ converges to $N(0,\sigma_\Delta^2)$ in probability, the percentile upper bound is asymptotically exact, and at a fixed law with $\Delta_0=\delta>0$ the test has rejection probability tending to $\gamma$; for $\Delta_0>\delta$ it tends to zero and for $\Delta_0<\delta$ to one. These are pointwise statements; uniform validity over the composite null $\{\Delta\geq\delta\}$, which would need the expansion uniformly over laws, is not claimed. At the identity, $h_\eta(x)$ is a norm of a quantity that vanishes for every $x$, so it is not differentiable, the ordinary delta method does not apply, and the expansion fails.

For the original coordinates $h(\eta)=(\mathrm{Re}\,b,\mathrm{Im}\,b,\mathrm{Re}\,\alpha,\mathrm{Im}\,\alpha,\mathrm{Re}\,\beta,\mathrm{Im}\,\beta)^\T$ the Jacobian is block diagonal, with first block the real differential \eqref{app:eq:dexp} at $\tau_b$ and second block $I_4$, and a Taylor expansion gives the covariance $D_h\Sigma D_h^\T/n$. The Riemannian logarithm at $b_0$ maps the intercept error into the tangent frame, where its norm is $n^{1/2}\dD(\hat b,b_0)$; the conditional delta method gives the same law for $n^{1/2}\dD(\hat b^*,\hat b)$, and a continuous quantile yields the confidence ball of \S~\ref{sub:bootstrap}.

\subsection{Restricted contrast, local alternatives and curvature estimation}\label{app:sub:pf-contrast}

\begin{proof}[Proof of Theorem~\ref{thm:contrast}]
Under the null, uniform convergence on the closed restricted set gives consistency of the restricted approximate minimizer, and the dyadic-shell argument applies because $\eta_0$ is feasible. By the implicit function theorem, the rescaled feasible sets near $\eta_0$ converge on bounded neighbourhoods to the tangent space $\{t:Gt=0\}$; bounded feasible sequences have tangent limit points, and each tangent direction has a feasible approximation. The constrained minimizer of the quadratic in \eqref{app:eq:lqa}, with $t_u=-A^{-1}S_n$, is the $A$-orthogonal projection $t_r=t_u-A^{-1}G^\T(GA^{-1}G^\T)^{-1}Gt_u$, the solution of the Lagrange equations for minimizing $(t-t_u)^\T A(t-t_u)/2$ subject to $Gt=0$. The uniform local approximation, tightness and the feasible tangent approximations yield
\begin{equation}\label{app:eq:contrastquad}
2T_n=(Gt_u)^\T C^{-1}(Gt_u)+o_p(1),\qquad C=GA^{-1}G^\T .
\end{equation}
Since $Gt_u\to N(0,V)$ in distribution, diagonalizing $C^{-1/2}VC^{-1/2}$ proves the weighted $\chi^2$ limit. Under Corollary~\ref{cor:isotropic}, $\Sigma=(2/\cE^2)M^{-1}=\cE^{-1}A^{-1}$, so $V=\cE^{-1}C$ and every eigenvalue equals $1/\cE$. For a fixed alternative, the compact uniform law gives convergence of each minimized risk to its population infimum, and subtracting gives the gap.
\end{proof}

For $g(\eta)=\eta_j-c$, $2T_n/\lambda$ has a $\chi^2_1$ limit with $\lambda=\Sigma_{jj}/(A^{-1})_{jj}$. The Wald statistic $n\,g(\heta)^\T(\hat G\hat\Sigma\hat G^\T)^{-1}g(\heta)$ has a $\chi^2_q$ limit when $V=G\Sigma G^\T$ is positive definite and the plug-in matrices are consistent, by a first-order Taylor expansion and Slutsky's theorem. Positive definiteness of $V$ is the condition; full row rank of $G$ with positive definite $\Sigma$ is sufficient but not necessary: $\Sigma=\mathrm{diag}(1,0)$ and $G=(1,0)$ give $V=1$.

\paragraph{Local alternatives} Let the true parameters be $\eta_n=\eta_0+h/n^{1/2}$, and assume that the triangular sequence of laws admits the same uniform quadratic expansion about $\eta_n$, with limiting curvature $A$, centred score limit $N(0,B)$ and root-$n$ localization. By the same projection argument $2T_n\to W^\T C^{-1}W$ in distribution with $W\sim N(Gh,V)$. If $V$ is positive definite, the Wald statistic has a non-central $\chi^2_q$ limit with non-centrality $(Gh)^\T V^{-1}(Gh)$.

\begin{proof}[Proof of Corollary~\ref{cor:centredboot}]
The bootstrap expansion in the proof of Theorem~\ref{thm:bootstrap} holds about $\heta$, with score $S_n^*$ and curvature $A$. The recentred restriction set $\{g(\eta)=g(\heta)\}$ passes through $\heta$, and its Jacobian there converges to $G$. The expansion of Theorem~\ref{thm:bootstrap} is about the population parameter $\eta_0$, which under a fixed alternative does not satisfy $g(\eta_0)=0$; this is why its conditions, and the differentiability and rank of $g$, are required at $\eta_0$ itself rather than on the null set. The bootstrap expansion holds about $\heta$, with score $S_n^*$ and curvature $A$. The recentred restriction set $\{g(\eta)=g(\heta)\}$ passes through $\heta$, and since $g$ is continuously differentiable near $\eta_0$ and $\heta\to\eta_0$, its Jacobian there converges to $G=\nabla g(\eta_0)$, of rank $q$; the implicit function theorem then gives the local tangent approximation used in the proof of Theorem~\ref{thm:contrast}. The projection argument therefore applies conditionally, with $t_u^*=-A^{-1}S_n^*$, and gives $2T_n^*=(Gt_u^*)^\T C^{-1}(Gt_u^*)+o_{p^*}(1)$ with $Gt_u^*\to N(0,V)$, all matrices evaluated at $\eta_0$.
\end{proof}

\paragraph{Curvature and score estimation} A consistent estimate of $B$ is the sample covariance of $\psi(Z_i;\heta)$, with the score set to zero at a coincidence: the scores converge pointwise at almost every $Z$ as $\eta\to\eta_0$, because the truth has no atom at a coincidence, and they are bounded by $\Lambda(X)$, so dominated convergence and the law of large numbers over a shrinking neighbourhood give consistency. Sample Hessians are unstable. Instead take central differences with a deterministic bandwidth $a_n\downarrow0$ such that $n^{1/2}a_n\to\infty$:
\begin{equation}\label{app:eq:centraldiff}
\hat A_{jj}=\frac{Q_n(\heta+a_ne_j)-2Q_n(\heta)+Q_n(\heta-a_ne_j)}{a_n^2},\qquad \hat A_{jk}=\frac{1}{4a_n^2}\sum_{s,t\in\{-1,1\}}st\,Q_n\{\heta+a_n(se_j+te_k)\}.
\end{equation}
We verify consistency at the estimate. Write $h=\heta-\eta_0=O_p(n^{-1/2})$, so $\norm h=o_p(a_n)$, and decompose each second difference in \eqref{app:eq:centraldiff} as $\Delta^2Q+\Delta^2(Q_n-Q)$. For the population part, the expansion $Q(\eta_0+k)=Q(\eta_0)+\tfrac12k^\T Ak+o(\norm k^2)$ of Assumption~\ref{ass:regularity}, applied at $k=h\pm a_ne_j$ and $k=h$, gives
\[
Q(\heta+a_ne_j)-2Q(\heta)+Q(\heta-a_ne_j)=a_n^2A_{jj}+o_p(a_n^2+\norm h^2)=a_n^2A_{jj}+o_p(a_n^2),
\]
because the terms linear in $h$ cancel; the mixed differences give $a_n^2A_{jk}+o_p(a_n^2)$ in the same way. Only the expansion at $\eta_0$ is used, not twice differentiability near it. For the empirical part, all evaluation points lie, with probability tending to one, in the ball of radius $3a_n$ about $\eta_0$, on which the maximal inequality of \S~\ref{app:sub:pf-normality} gives $\sup\abs{(P_n-P)(\ell_\eta-\ell_{\eta_0})}=O_p(a_n n^{-1/2})$. Divided by $a_n^2$ this is $O_p\{(n^{1/2}a_n)^{-1}\}=o_p(1)$. Hence $\hat A\to A$ in probability, and with $\hat B\to B$ and $A$ positive definite, $\hat\Sigma=\hat A^{-1}\hat B\hat A^{-1}\to\Sigma$. The same argument holds at $\eta^\star$ under misspecification. Finite-sample accuracy depends on $a_n$ and is not implied by consistency; the simulations of \S~\ref{app:sec:aligned} use $a_n=n^{-1/3}$.

\subsection{Null-imposed residual bootstrap}\label{app:sub:pf-residboot}
Suppose that $\varepsilon$ is independent of $X$ and $H_0$ holds. The law generated by \eqref{eq:residboot} is a product of the empirical predictor law and the recentred residual law, mapped by the restricted regression. By the isometry property, zero is a Fr\'echet median of the recentred empirical error law, though possibly not its unique median. With restricted consistency, continuity of the model and convergence of the residual law in first-order Wasserstein distance, uniqueness and separation of the true error median imply $\hat c\to0$ in probability: Wasserstein convergence bounds the difference of distance risks uniformly in the candidate centre, and coercivity localizes their minimizers. The recentred law therefore converges weakly to the true error law, but weak convergence alone does not give a bootstrap limit for a non-smooth $n$-scaled contrast. A sufficient high-level condition is that, conditionally on the sample, the restricted and unrestricted bootstrap estimators are root-$n$ tight around $\teta$ with optimization errors $o_{p^*}(n^{-1})$, and that for each fixed $K$
\begin{equation}\label{app:eq:residbootcond}
\sup_{\norm t\leq K}\left\lvert n\{Q_n^*(\teta+t/n^{1/2})-Q_n^*(\teta)\}-t^\T S_n^*-\tfrac12t^\T At\right\rvert=o_{p^*}(1)
\end{equation}
in probability, with $S_n^*\to N(0,B)$ conditionally in probability. The projection argument then applies conditionally about $\teta$, since $g(\teta)=0$ and $\nabla g(\teta)\to G$ in probability, so $2T_n^*$ has the same conditional limit as $2T_n$; if that limit is continuous and strictly increasing at the target quantile, the bootstrap critical values are consistent. This is a conditional justification, not a proof that \eqref{app:eq:residbootcond} follows from homogeneity: recentring a discrete empirical law can create an atom at zero, and verifying that its effect is negligible, with uniform local curvature for the triangular bootstrap law, is a further requirement. Without it the residual bootstrap is a calibration to be assessed empirically, as in \S~\ref{app:sub:sim-tests}.

\subsection{An atom at the conditional median of the intercept: theorem}\label{app:sub:atom-thm}

This subsection states the result summarized in \S~\ref{sub:atom}. Assumption~\ref{ass:regularity} excludes an atom at the conditional median, but when many eyes have no cylinder the fitted intercept can be exactly zero (\S~\ref{sub:fellow}). Write $b=\Exp(\tau)$, $\eta=(\tau,\zeta)$ with slopes $\zeta=(\mathrm{Re}\,\alpha,\mathrm{Im}\,\alpha,\mathrm{Re}\,\beta,\mathrm{Im}\,\beta)^\T$, and let $\pi_0=\pr(X=0)$, $p_0=\pr(Y=0\mid X=0)$ and $\mu=E\{U(Y)\ind(Y\neq0)\mid X=0\}$ with $U(y)=y/\abs y$. By Proposition~\ref{prop:centring}(a) the origin is a conditional median at $X=0$ if $\abs\mu\leq p_0$; the theorem uses the strict inequality and a selection rule that keeps the fit under $b=0$ when its criterion is not larger than that of the unrestricted fit.

\begin{theorem}[Atom at the intercept]\label{app:thm:atom}
Let $\eta_0=(0,\zeta_0)$ be interior to the compact set $H$ of \S~\ref{sub:asymp}, and suppose that the conditions of Proposition~\ref{prop:ident}(a) hold, that $X$ has bounded support, that $\pi_0>0$ and $p_0>\abs\mu$, and that $\pr\{Y=m_{0,\zeta}(X),\,X\neq0\}=0$ for every $\zeta$ in a neighbourhood of $\zeta_0$. Let $\heta\in H$ be an exact minimizer of $Q_n$ over $H$, or the output of the selection rule: from an unrestricted fit $\heta_u\in H$ with $Q_n(\heta_u)\leq\inf_HQ_n+o_p(1)$ and a restricted fit $(0,\tilde\zeta)\in H$ with $Q_n(0,\tilde\zeta)\leq Q_n(0,\hat\zeta_u)$, return $(0,\tilde\zeta)$ if $Q_n(0,\tilde\zeta)\leq Q_n(\heta_u)$ and $\heta_u$ otherwise. (a) $\pr(\hat b=0)\to1$. (b) Suppose also that $Q_n(0,\tilde\zeta)\leq\inf_{(0,\zeta)\in H}Q_n(0,\zeta)+o_p(n^{-1})$. Let $A_c$ and $B_c$ be the curvature at $\zeta_0$ and the score covariance of the restricted criterion $E[\dD\{Y,m_{0,\zeta}(X)\}\mid X\neq0]$, conditional on $X\neq0$, and suppose that this criterion satisfies Assumption~\ref{ass:regularity} at $\zeta_0$ with $A_c$ positive definite. Then, with $N_n=\#\{i:X_i\neq0\}$,
\[
N_n^{1/2}(\hat\zeta-\zeta_0)\to N_4(0,A_c^{-1}B_cA_c^{-1}),\qquad n^{1/2}(\hat\zeta-\zeta_0)\to N_4(0,\Sigma_\zeta),\qquad \Sigma_\zeta=\frac{A_c^{-1}B_cA_c^{-1}}{1-\pi_0},
\]
in distribution; equivalently $\Sigma_\zeta=A_\zeta^{-1}B_\zeta A_\zeta^{-1}$ with the unconditional $A_\zeta=(1-\pi_0)A_c$ and $B_\zeta=(1-\pi_0)B_c$. (c) Under (b), if each bootstrap fit lies in $H$ and uses the same rule with $Q_n^*$ and errors $o_{p^*}(1)$ and $o_{p^*}(n^{-1})$ in probability, $\pr^*(\hat b^*=0)\to1$ in probability and the conditional law of $n^{1/2}(\hat\zeta^*-\hat\zeta)$ converges weakly in probability to $N_4(0,\Sigma_\zeta)$.
\end{theorem}

\noindent The proof is given in \S~\ref{app:sub:pf-atom}.

The mechanism is a sharp minimum (Lemma~\ref{app:lem:sharp}): for every sample, every $\zeta$ and $\abs\tau\leq1$,
\begin{equation}\label{app:eq:sharp}
Q_n(\tau,\zeta)-Q_n(0,\zeta)\geq\bigl\{\hat p_{0}-\abs{\hat\mu+G_n(\zeta)}\bigr\}\abs\tau-\bar C\abs\tau^2,
\end{equation}
where $\hat p_0$ is the proportion of pairs with $X_i=Y_i=0$, $\hat\mu=n^{-1}\sum_{X_i=0,Y_i\neq0}U(Y_i)$, $G_n(\zeta)$ is the intercept gradient at $b=0$ of the terms with $X_i\neq0$, and $\bar C$ depends only on the support of $X$ and on $H$. The kink coefficient tends to $\pi_0(p_0-\abs\mu)>0$, while $G_n$ tends uniformly near $\zeta_0$ to a continuous limit that vanishes at $\zeta_0$ by centring. Once $b=0$, the terms with $X_i=0$ do not depend on $\zeta$, so the slopes are estimated from the $N_n$ pairs with $X_i\neq0$, which is why the conditional sandwich is divided by $1-\pi_0$ for the $n^{1/2}$ normalization; $\Sigma_\zeta$ is in general not the slope block of the unrestricted sandwich. Since $\abs\mu\leq1-p_0$, $p_0>1/2$ suffices. The no-coincidence condition suffices for (a); the positive-definite curvature in (b) needs more, for example the conditions of Proposition~\ref{prop:sandwich} on $\{X\neq0\}$, which also give geometric forms of $A_c$ and $B_c$ (\S~\ref{app:sub:pf-atom}). Our restricted fit is a descent method started at $\hat\zeta_u$ that keeps $\hat\zeta_u$ if it is not improved, so the descent condition and the acceptance of ties hold by construction; the accuracy conditions are assumptions that a local optimizer cannot certify (\S~\ref{app:sub:pf-atom}). With rounded responses at $X\neq0$, \eqref{app:eq:sharp} still holds, but the uniform control of $G_n$ and parts (b) and (c) need conditions that we have not verified.

\subsection{Proof of Theorem~\ref{app:thm:atom}}\label{app:sub:pf-atom}

Write $\eta=(\tau,\zeta)$, $b=\Exp(\tau)$ and $m_{\tau,\zeta}=m_\eta$. For $X_i\neq0$ let $p_i(\zeta)=m_{0,\zeta}(X_i)$, let $J^\tau_i(\zeta)$ be the $2\times2$ block of $J_{(0,\zeta)}(X_i)$ belonging to $\tau$, in the orthonormal frame at $p_i(\zeta)$, and let $U_i(\zeta)$ be the unit tangent vector at $p_i(\zeta)$ pointing to $Y_i$, set to zero if $Y_i=p_i(\zeta)$. Define
\[
\hat p_0=\frac1n\#\{i:X_i=0,Y_i=0\},\quad \hat\mu=\frac1n\sum_{X_i=0,\,Y_i\neq0}\frac{Y_i}{\abs{Y_i}},\quad G_n(\zeta)=\frac1n\sum_{X_i\neq0}J^\tau_i(\zeta)^\T U_i(\zeta),
\]
and their population counterparts $\pi_0p_0$, $\pi_0\mu$ and $G(\zeta)=E\{J^\tau(X;\zeta)^\T U(Z;\zeta)\ind(X\neq0)\}$.

\begin{lemma}[Sharp minimum]\label{app:lem:sharp}
Let the support of $X$ lie in $\{\dD(0,x)\leq\bar K\}$ and let $H$ be compact. There is $\bar C<\infty$, depending only on $\bar K$ and $H$, such that for every sample and every $(\tau,\zeta)\in H$ with $\abs\tau\leq1$,
\[
Q_n(\tau,\zeta)-Q_n(0,\zeta)\geq\bigl\{\hat p_0-\abs{\hat\mu+G_n(\zeta)}\bigr\}\abs\tau-\bar C\abs\tau^2 ,
\]
and the same inequality holds for $Q$ with $\pi_0p_0$, $\pi_0\mu$ and $G(\zeta)$.
\end{lemma}
\begin{proof}
Consider the three kinds of observation. (i) If $X_i=0$ and $Y_i=0$, then $m_{\tau,\zeta}(0)=\Exp(\tau)$ and $\ell=\dD\{0,\Exp(\tau)\}=\abs\tau$, so the difference is $\abs\tau$. (ii) If $X_i=0$ and $Y_i\neq0$, the function $f(s)=\dD\{Y_i,\Exp(sv)\}$, $v=\tau/\abs\tau$, is convex on $[0,\abs\tau]$ because $s\mapsto\Exp(sv)$ is a unit-speed geodesic and the distance from a point is geodesically convex on a Hadamard manifold. Its right derivative at $0$ is $-\langle Y_i/\abs{Y_i},v\rangle$ (\S~\ref{app:sub:geom-deriv}), so $f(\abs\tau)-f(0)\geq-\langle Y_i/\abs{Y_i},\tau\rangle$, with no remainder. (iii) If $X_i\neq0$, write $p=p_i(\zeta)$ and $p(\tau)=m_{\tau,\zeta}(X_i)=T_{\Exp(\tau)}(p)$. The first-order inequality for the geodesically convex function $\dD(Y_i,\cdot)$ at $p$ gives $\dD\{Y_i,p(\tau)\}-\dD(Y_i,p)\geq-\langle U_i,\mathrm{Log}_p\,p(\tau)\rangle$; if $Y_i=p$, the left side is $\dD\{p,p(\tau)\}\geq0$ and the inequality holds with $U_i=0$. In the orthonormal frame at $p$, $F(\tau,p)=\mathrm{Log}_p\{T_{\Exp(\tau)}(p)\}=\Log\{T_{-p}T_{\Exp(\tau)}(p)\}$ is real-analytic in $(\tau,p)$ on $\{\abs\tau\leq1\}\times W$, where $W$ is the closure of $\{m_{0,\zeta}(x)\}$ over the support of $X$ and the slopes in $H$, a compact subset of $\D$; moreover $F(0,p)=0$ and $\partial_\tau F(0,p)=J^\tau$. Taylor's theorem gives $\abs{F(\tau,p)-J^\tau\tau}\leq\bar C\abs\tau^2$ with $\bar C$ half the supremum of the second derivative over this compact set. Hence the difference is at least $-\langle J^{\tau\T}_iU_i,\tau\rangle-\bar C\abs\tau^2$. Averaging (i)--(iii) over $i$, and bounding the linear terms by Cauchy--Schwarz, gives the inequality with $\bar C$ multiplied by the proportion of $X_i\neq0$, which is at most one. Taking expectations of the same pointwise bounds, which are bounded on the support, gives the population version.
\end{proof}

\paragraph{Scores at coincidences} At a coincidence $Y=m_\eta(X)$ the loss $\dD\{Y,m_\eta(X)\}$ is not differentiable in $\eta$: its one-sided directional derivative in a direction $h$ is $\norm{J_\eta(X)h}$, the length of the tangent displacement, which is not linear in $h$. Throughout we use the measurable selection $U=0$ at coincidences, so that $\psi=-J^\T U=0$ there; $0$ belongs to the subdifferential of $\dD(y,\cdot)$ at $y$, and with this convention the first-order inequality $\dD(y,q)-\dD(y,p)\geq-\langle U_p(y),\mathrm{Log}_pq\rangle$ holds for all $p,q,y\in\D$. The maps $(\eta,z)\mapsto U_{m_\eta(x)}(y)$ and $(\eta,z)\mapsto\psi(z;\eta)$ are Borel, being continuous off the closed set $\{y=m_\eta(x)\}$ and constant on it. In samples, coincidences enter Lemma~\ref{app:lem:sharp} only through non-negative terms; in the limits they have probability zero by (T3), so the selection does not affect $G$, $B_c$ or $\Sigma_\zeta$.

\paragraph{Conditions} We use the following conditions, labelled as in Theorem~\ref{app:thm:atom}.
(T0) \emph{Localization.} The parameter set $H\subset\R^2\times\R^4$ is compact with $\eta_0$ in its interior, and every estimator below, original or bootstrap, takes values in $H$. Bounded predictor support makes $Q$ finite and continuous on $H$ but does not by itself confine minimizers over $\R^6$ to a compact set, so localization is assumed, as for Theorems~\ref{thm:consistency}--\ref{thm:bootstrap}; write $H_\zeta=\{\zeta:(0,\zeta)\in H\}$.
(T1) $\eta_0=(0,\zeta_0)$; the conditions of Proposition~\ref{prop:ident}(a); the support of $X$ lies in $\{\dD(0,x)\leq\bar K\}$.
(T2) $\pi_0>0$ and $p_0>\abs\mu$.
(T3) Conditional no-coincidence: $\pr\{Y=m_{0,\zeta}(X),X\neq0\}=0$ for every $\zeta$ in a closed ball $N_0$ about $\zeta_0$ with $\{0\}\times N_0\subset H$; this holds if the conditional law of $Y$ given $X\neq0$ has no atoms.
(T4) The restricted conditional criterion $Q^+_c(\zeta)=E[\dD\{Y,m_{0,\zeta}(X)\}-\dD(Y,0)\mid X\neq0]$ has the expansion $Q^+_c(\zeta_0+h)-Q^+_c(\zeta_0)=\tfrac12h^\T A_ch+o(\norm h^2)$ with $A_c$ positive definite.
(E) The estimator is an exact minimizer of $Q_n$ over $H$, or the output of the selection rule: an unrestricted fit $\heta_u\in H$ with $Q_n(\heta_u)\leq\inf_HQ_n+o_p(1)$; a restricted fit $\tilde\zeta\in H_\zeta$ with $Q_n(0,\tilde\zeta)\leq Q_n(0,\hat\zeta_u)$ (descent condition); output $(0,\tilde\zeta)$ if $Q_n(0,\tilde\zeta)\leq Q_n(\heta_u)$, ties included, and $\heta_u$ otherwise. For part (b) also $Q_n(0,\tilde\zeta)\leq\inf_{H_\zeta}Q_n(0,\cdot)+o_p(n^{-1})$ (accuracy condition).
(E$^*$) For part (c), each pairs-bootstrap fit is computed in $H$ by the same rule with $Q_n^*$ in place of $Q_n$, the descent condition holding exactly and the errors $o_p(1)$ and $o_p(n^{-1})$ replaced by $o_{p^*}(1)$ and $o_{p^*}(n^{-1})$ in probability, that is, $\pr^*\{Q_n^*(\heta_u^*)>\inf_HQ_n^*+\epsilon\}\to0$ in probability for every $\epsilon>0$, and similarly with $n^{-1}\epsilon$ for the restricted fit.

The descent condition and the acceptance of ties are properties of the algorithm and can be guaranteed; the two accuracy conditions are assumptions about the optimizer, discussed at the end of this subsection. (T3) is what parts (a) and (c) need beyond (T0)--(T2). (T4) is stronger: no coincidence does not make the curvature finite, since by \eqref{app:eq:secondderiv} the curvature involves $E(\coth R\mid X)$, which is infinite when $E(1/R\mid X)=\infty$ even for an atomless error. Sufficient for (T4), and for the geometric forms $A_c=E\{J_\zeta^\T\coth R(I_2-UU^\T)J_\zeta\mid X\neq0\}$ and $B_c=E(J_\zeta^\T UU^\T J_\zeta\mid X\neq0)$, are the conditions of Proposition~\ref{prop:sandwich} imposed on $\{X\neq0\}$: given $X\neq0$, the error has a density bounded near the origin uniformly in $X$ and a direction not carried by one line, and the support of $X$ given $X\neq0$ contains an open set.

\begin{lemma}[Uniform control]\label{app:lem:unifG}
Under (T0), (T1) and (T3) there is a closed ball $N\subseteq N_0$ about $\zeta_0$ such that $\sup_{\zeta\in N}\abs{G_n(\zeta)-G(\zeta)}\to0$ outer almost surely, $G$ is continuous on $N$, $G(\zeta_0)=0$, and $\sup_N\abs G\leq\kappa/4$, where $\kappa=\pi_0(p_0-\abs\mu)$. For the pairs bootstrap, $\sup_N\abs{G^*_n-G_n}\to0$ in conditional probability, in probability.
\end{lemma}
\begin{proof}
Let $f_\zeta(Z)=J^\tau(X;\zeta)^\T U(Z;\zeta)\ind(X\neq0)$ for $\zeta\in N_0$, with $U=0$ at coincidences. By (T0)--(T1) the set $W$ of fitted values is a compact subset of $\D$ and $(x,\zeta)\mapsto J^\tau(x;\zeta)$ is continuous on a compact set, so $\abs{f_\zeta}\leq\bar J=\sup\norm{J^\tau}<\infty$; the class has a bounded envelope. Each $f_\zeta$ is Borel, and $(\zeta,z)\mapsto f_\zeta(z)$ is jointly Borel, so suprema over balls are universally measurable and outer integrals are not needed beyond the convention of \citet[\S~1.2]{vandervaart96}. \emph{Brackets.} For $\zeta\in N_0$ and $\delta>0$ let $u_{\zeta,\delta}$ and $l_{\zeta,\delta}$ be the coordinatewise supremum and infimum of $f_{\zeta'}$ over $\zeta'\in N_0$ with $\norm{\zeta'-\zeta}\leq\delta$. The map $\zeta'\mapsto f_{\zeta'}(z)$ is continuous at $\zeta$ unless $x\neq0$ and $y=m_{0,\zeta}(x)$, because off that event $U$ is a continuous function of $(y,m_{0,\zeta'}(x))$ near $\zeta$. By (T3) this event has probability zero for each fixed $\zeta$, so $u_{\zeta,\delta}-l_{\zeta,\delta}\to0$ almost surely as $\delta\downarrow0$, and $E(u_{\zeta,\delta}-l_{\zeta,\delta})\to0$ by dominated convergence with the envelope $2\bar J$. For $\epsilon>0$ choose $\delta_\zeta$ with $E(u_{\zeta,\delta_\zeta}-l_{\zeta,\delta_\zeta})<\epsilon$; the open balls of radius $\delta_\zeta$ cover the compact $N_0$, and a finite subcover gives finitely many $\epsilon$-brackets in $L_1(P)$. This is the argument of \citet[Example~19.8]{vandervaart98}, which needs continuity at each parameter only almost surely. By \citet[Theorem~19.4]{vandervaart98} the class is Glivenko--Cantelli, so $\sup_{N_0}\abs{G_n-G}\to0$ outer almost surely, and $G=Pf_\zeta$ is continuous on $N_0$ by dominated convergence. By (T1) and (T3), the law of $Y$ given $X=x\neq0$ has no atom at $m_{0,\zeta_0}(x)$ for almost every $x$, and the first-order condition of Proposition~\ref{prop:centring}(a) with $p=0$ gives $E\{U(Z;\zeta_0)\mid X\}=0$ on $\{X\neq0\}$; hence $G(\zeta_0)=E\{J^{\tau}(X;\zeta_0)^\T E(U\mid X)\ind(X\neq0)\}=0$, and continuity gives a closed ball $N$ about $\zeta_0$ on which $\abs G\leq\kappa/4$. A Glivenko--Cantelli class with an integrable envelope is bootstrap Glivenko--Cantelli in probability \citep{gine90}, which is the last claim.
\end{proof}

\begin{proof}[Proof of Theorem~\ref{app:thm:atom}]
\emph{Step 1: localization.} Under (T0)--(T2) the origin is the unique conditional median at $X=0$ by Proposition~\ref{prop:centring}(a) with strict inequality, and with (T1) the population criterion is uniquely minimized over $H$ at $\eta_0$. The proof of Theorem~\ref{thm:consistency} uses the envelope \eqref{app:eq:envelope} on $H$, continuity of the loss and this identification, and not the absence of atoms, so $\sup_H\abs{Q_n-Q}\to0$ in probability and every $\eta\in H$ with $Q_n(\eta)\leq\inf_HQ_n+o_p(1)$ converges to $\eta_0$ in probability. This covers an exact minimizer and $\heta_u$. Both outputs of the selection rule lie in $H$ and satisfy $Q_n\leq Q_n(\heta_u)$, because the restricted output is returned only if $Q_n(0,\tilde\zeta)\leq Q_n(\heta_u)$; so the output is consistent too. Fix $r_0=\min\{1,\kappa/(4\bar C)\}$, with $\bar C$ from Lemma~\ref{app:lem:sharp} for this $H$, and let $L_n=\{\abs{\hat\tau_u}<r_0,\ \hat\zeta_u\in N\}$, writing $\heta_u$ for the exact minimizer in the first case of (E). Then $\pr(L_n)\to1$.

\emph{Step 2: uniform sharpness.} By Lemma~\ref{app:lem:unifG} and the laws of large numbers $\hat p_0\to\pi_0p_0$ and $\hat\mu\to\pi_0\mu$, so that $\hat p_0-\abs{\hat\mu}\to\kappa$. Since $\hat p_0-\abs{\hat\mu+G_n(\zeta)}\geq\hat p_0-\abs{\hat\mu}-\sup_N\abs{G}-\sup_N\abs{G_n-G}$, the event $M_n=\{\inf_{\zeta\in N}(\hat p_0-\abs{\hat\mu+G_n(\zeta)})\geq\kappa/2\}$ has probability tending to one.

\emph{Step 3: exact selection, part (a).} On $L_n\cap M_n$, Lemma~\ref{app:lem:sharp} with $\zeta=\hat\zeta_u\in N$ and $\tau=\hat\tau_u$ gives
\[
Q_n(\heta_u)-Q_n(0,\hat\zeta_u)\geq\abs{\hat\tau_u}(\kappa/2-\bar C\abs{\hat\tau_u})\geq\abs{\hat\tau_u}\kappa/4\geq0 .
\]
For an exact minimizer over $H$, $(0,\hat\zeta_u)\in H$ because $\hat\zeta_u$ lies in the ball $N$ about the interior point $\zeta_0$, so minimality forces $\hat\tau=0$. For the selection rule, the descent condition gives $Q_n(0,\tilde\zeta)\leq Q_n(0,\hat\zeta_u)\leq Q_n(\heta_u)$, and the rule, which accepts ties, returns $b=0$. Hence $\pr(\hat b=0)\geq\pr(L_n\cap M_n)\to1$. Only the descent condition and the $o_p(1)$ accuracy of $\heta_u$ are used.

\emph{Step 4: slopes, part (b).} Because $m_{0,\zeta}(0)=0$, $Q_n(0,\zeta)=n^{-1}\sum_{X_i=0}\dD(Y_i,0)+Q^\flat_n(\zeta)$ with $Q^\flat_n(\zeta)=n^{-1}\sum_{i}\dD\{Y_i,m_{0,\zeta}(X_i)\}\ind(X_i\neq0)$, and the first sum does not depend on $\zeta$. On $L_n\cap M_n$ the output is $(0,\hat\zeta)$ with $\hat\zeta\in H_\zeta$ minimizing $Q^\flat_n$ over $H_\zeta$ exactly or up to $o_p(n^{-1})$, by the accuracy condition in (E). This is an M-estimator for the loss $\ell^\flat(Z;\zeta)=[\dD\{Y,m_{0,\zeta}(X)\}-\dD(Y,0)]\ind(X\neq0)$, whose expectation is $(1-\pi_0)Q^+_c(\zeta)$. Its population criterion is uniquely minimized over $H_\zeta$ at $\zeta_0$ by Proposition~\ref{prop:ident}(a) applied on $\{X\neq0\}$; consistency follows from Step~1. The loss is Lipschitz in $\zeta$, $\abs{\ell^\flat(Z;\zeta)-\ell^\flat(Z;\zeta')}\leq\dD\{m_{0,\zeta}(X),m_{0,\zeta'}(X)\}\leq\Lambda\norm{\zeta-\zeta'}$ with a bounded $\Lambda$ on the compact set of (T0)--(T1); by (T3) at $\zeta_0$ it is differentiable at $\zeta_0$ almost surely, with score $\psi^\flat=-J_\zeta^\T U\ind(X\neq0)$ and $E\psi^\flat=0$ by centring; and by (T4) its expectation has Hessian $A_\zeta=(1-\pi_0)A_c$. The proof of Theorem~\ref{thm:normality} applies verbatim and gives
\[
n^{1/2}(\hat\zeta-\zeta_0)=-A_\zeta^{-1}n^{-1/2}\sum_{i=1}^n\psi^\flat(Z_i)+o_p(1)\to N_4(0,A_\zeta^{-1}B_\zeta A_\zeta^{-1}),
\]
with $B_\zeta=E(\psi^\flat\psi^{\flat\T})=(1-\pi_0)B_c$, so that $A_\zeta^{-1}B_\zeta A_\zeta^{-1}=A_c^{-1}B_cA_c^{-1}/(1-\pi_0)=\Sigma_\zeta$. Since $N_n/n\to1-\pi_0$ almost surely, Slutsky's theorem gives $N_n^{1/2}(\hat\zeta-\zeta_0)\to N_4(0,A_c^{-1}B_cA_c^{-1})$. The event $L_n\cap M_n$ has probability tending to one, so the conclusions hold for the output of the rule. The matrix $\Sigma_\zeta$ is not in general the slope block of the unrestricted sandwich, because the intercept is not estimated.

\emph{Step 5: bootstrap, part (c).} Work conditionally on the data. Lemma~\ref{app:lem:sharp} is deterministic and applies to every pairs resample, with the same $\bar C$ because resampled predictors lie in the same support. (i) Localization: the bootstrap criterion satisfies $\sup_H\abs{Q_n^*-Q}\to0$ in conditional probability, in probability, by the bootstrap uniform law used in the proof of Theorem~\ref{thm:bootstrap}; with (E$^*$) and the identification of Step~1, $\pr^*(\norm{\heta_u^*-\eta_0}\geq r)\to0$ in probability for every $r>0$, so the bootstrap event $L_n^*=\{\abs{\hat\tau^*_u}<r_0^*,\ \hat\zeta^*_u\in N\}$, with $r_0^*=\min\{1,\kappa/(8\bar C)\}$, has conditional probability tending to one in probability. (ii) Sharpness: $\hat p_0^*-\hat p_0$ and $\hat\mu^*-\hat\mu$ are bootstrap means of bounded variables, hence $O_{p^*}(n^{-1/2})$, and $\sup_N\abs{G^*_n-G_n}\to0$ in conditional probability by Lemma~\ref{app:lem:unifG}; on $M_n$,
\[
\inf_{\zeta\in N}\bigl\{\hat p^*_0-\abs{\hat\mu^*+G_n^*(\zeta)}\bigr\}\geq\kappa/2-\abs{\hat p^*_0-\hat p_0}-\abs{\hat\mu^*-\hat\mu}-\sup_N\abs{G^*_n-G_n},
\]
so the event $M_n^*$ that the left side is at least $\kappa/4$ has conditional probability tending to one in probability. (iii) On $L_n^*\cap M_n^*$, Step~3 with $\kappa/4$ in place of $\kappa/2$ gives $Q_n^*(\heta_u^*)-Q_n^*(0,\hat\zeta_u^*)\geq\abs{\hat\tau_u^*}\kappa/8\geq0$, and the descent condition in (E$^*$) makes the bootstrap rule return $\hat b^*=0$; hence $\pr^*(\hat b^*=0)\to1$ in probability. (iv) On the same event $\hat\zeta^*$ minimizes $Q^{\flat*}_n$ over $H_\zeta$ up to $o_{p^*}(n^{-1})$, and on $L_n\cap M_n$ the original $\hat\zeta$ is the restricted M-estimator of Step~4. The proof of Theorem~\ref{thm:bootstrap}, applied to the loss $\ell^\flat$, which satisfies the conditions verified in Step~4, gives the conditional convergence of $n^{1/2}(\hat\zeta^*-\hat\zeta)$ to $N_4(0,\Sigma_\zeta)$ in probability. Because the events in (i)--(iii) have conditional probability tending to one in probability, the conclusion holds for the bootstrap output of the rule.
\end{proof}

\paragraph{Remainder in Lemma~\ref{app:lem:sharp}} The constant is $\bar C=\tfrac12\sup\{\norm{\partial^2_\tau F(\tau,p)}:\abs\tau\leq1,\ p\in W\}$, where $W$ is the closure of $\{m_{0,\zeta}(x):\dD(0,x)\leq\bar K,\ \zeta\in H_\zeta\}$. It is finite because $F$ is real-analytic on a neighbourhood of the compact set $\{\abs\tau\leq1\}\times W$; $W\subset\D$ is compact because $\abs{\alpha u+\beta\cj u}\leq(\abs\alpha+\abs\beta)\bar K$ is bounded on $H_\zeta$. The Taylor bound $\abs{F(\tau,p)-J^\tau\tau}\leq\bar C\abs\tau^2$ uses only points $(s\tau,p)$ with $0\leq s\leq1$, which lie in that set, so the quadratic remainder is uniform in the sample, in $\zeta\in H_\zeta$ and in $\abs\tau\leq1$, and the same constant serves for every bootstrap resample. The lemma is stated for $(\tau,\zeta)\in H$ with $\abs\tau\leq1$; it is applied in Steps~3 and 5 only at points with $\abs\tau<r_0\leq1$.

\paragraph{Theoretical and numerical guarantees} The theorem concerns estimators satisfying (E) and (E$^*$). Our implementation (\texttt{select\_fit} in \texttt{code/analyses/studies\_additional.py}) computes $\heta_u$ by BFGS from several starts, computes $\tilde\zeta$ by BFGS on the four slopes started at $\hat\zeta_u$, keeps $\hat\zeta_u$ if the BFGS output has a larger criterion, and returns $(0,\tilde\zeta)$ when $Q_n(0,\tilde\zeta)\leq Q_n(\heta_u)$. The descent condition and the acceptance of ties therefore hold by construction, in floating point, for the original and every bootstrap fit. We take $H=\{\abs\tau\leq2,\ \abs\alpha\leq3,\ \abs\beta\leq3\}$, which contains every parameter value used in the paper in its interior; the optimizer is not constrained, and membership in $H$ is checked after fitting. The accuracy conditions, $o_p(1)$ for $\heta_u$ and $o_p(n^{-1})$ for $\tilde\zeta$, cannot be certified by a local optimizer on a non-convex criterion. They are supported, not proved, by multistart agreement, by $Q_n(\heta)\leq Q_n(\eta_0)$ in every simulated replicate and by the warm-start check of \S~\ref{app:sub:stud-design}. A post hoc audit (\texttt{code/analyses/audit\_selection.py}) regenerated all 2400 data sets of \S~\ref{app:sub:studx-atom} and the first ten replicates at $n=200$ of each margin with 100 bootstrap refits each: the descent gap $Q_n(0,\hat\zeta_u)-Q_n(0,\tilde\zeta)$ was non-negative in every original and bootstrap fit (smallest value 0), the recorded selection was reproduced in all 2400 data sets, $b=0$ was returned exactly when $Q_n(0,\tilde\zeta)\leq Q_n(\heta_u)$, and every fit lay in $H$ (largest $\abs{\hat\tau_u}$ $0{\dpt}081$). These checks concern the conditions that can be checked; the conclusion of the theorem for the implemented estimator still rests on the accuracy conditions.

\paragraph{Numerical check of the normalization} For the design of \S~\ref{app:sub:stud-atom}, $\pi_0=0{\dpt}3$; independent Monte Carlo evaluation ($4\times10^5$ predictors, $2\times10^6$ errors) of the conditional sandwich $A_c^{-1}B_cA_c^{-1}$ and of the $\Sigma_\zeta$ used in Table~\ref{app:tab:stud-atom} gives diagonal ratios $\Sigma_\zeta/(A_c^{-1}B_cA_c^{-1})$ of $1{\dpt}429$--$1{\dpt}432$, against $1/0{\dpt}7=1{\dpt}429$. The simulated ratios $n\widehat\var(\hat\zeta_j)/(\Sigma_\zeta)_{jj}$ are $1{\dpt}03$--$1{\dpt}15$ at $n=200$ and $0{\dpt}96$--$1{\dpt}09$ at $n=800$, and with the conditional normalization $0{\dpt}7n\widehat\var(\hat\zeta_j)/(A_c^{-1}B_cA_c^{-1})_{jj}$ the same values; comparing $n\widehat\var(\hat\zeta_j)$ with the conditional sandwich instead would give $1{\dpt}38$--$1{\dpt}65$. The diagonal of the slope block of the unrestricted sandwich for the same design without an atom, $(0{\dpt}144,0{\dpt}157,0{\dpt}146,0{\dpt}150)$, differs from that of $\Sigma_\zeta$, $(0{\dpt}148,0{\dpt}118,0{\dpt}127,0{\dpt}134)$.

\paragraph{Rounding and the fellow-eye data} Lemma~\ref{app:lem:sharp} holds for any sample, including rounded data, because coincidences enter only through non-negative terms. What fails under rounding at $X\neq0$ is the uniform control of $G_n$, whose terms jump where a fitted value crosses an atom of $Y$, and the regularity of the restricted slope problem, which becomes a median regression with a discrete response. For the 2014 fellow-eye data, $n=513$, $126$ children have $X=Y=0$ and $52$ have $X=0\neq Y$, so $\hat p_0=126/513$ and $\abs{\hat\mu}\leq52/513$, and the kink coefficient is at least $(126-52)/513=0{\dpt}144$. Computed from the data at the selected fit, $\hat p_0=0{\dpt}246$, $\abs{\hat\mu}=0{\dpt}033$ and the full margin is $\hat p_0-\abs{\hat\mu+G_n(\hat\zeta)}=0{\dpt}176$; no fitted value coincides with an observed response at $X\neq0$. The positive margin is consistent with the mechanism, but the responses at $X\neq0$ are rounded, so (T3) and (T4) fail for the population and the uniform control of Lemma~\ref{app:lem:unifG} is not available. Theorem~\ref{app:thm:atom} therefore explains the exact zero intercept but does not validate the slope intervals for these data, which remain exploratory.

\subsection{Prediction and coverage}\label{app:sub:pf-prediction}
For fixed $x$, $\hat y(x)\to m_{\eta_0}(x)=p_x$ in probability, and with the Riemannian logarithm at $p_x$ in an orthonormal frame, $n^{1/2}\mathrm{Log}_{p_x}\{\hat y(x)\}\to N_2\{0,J_0(x)\Sigma J_0(x)^\T\}$ in distribution, by Taylor expansion of the composition of the logarithm and the regression map. Away from zero, the differentials of magnitude and raw axis are
\[
dK=\frac{2\,\mathrm{Re}(\cj{p_x}\,dp)}{\abs{p_x}(1-\abs{p_x}^2)},\qquad d\Kraw=\tfrac12\mathrm{Im}(dp/p_x);
\]
for a circular angle the factor $\tfrac12$ is omitted. The angle is not regular at zero, where the magnitude has a norm-type rather than linear derivative. In clinical units, a ball of radius $q$ about a prediction of magnitude $\hat K>0$ covers magnitudes $\max(0,\hat K-q)$ to $\hat K+q$; if $q<\hat K$ it covers axes within $\pm\tfrac12\arcsin(\sinh q/\sinh\hat K)$ of the predicted axis; if $q>\hat K$ it contains the origin in its interior and covers all axes; if $q=\hat K>0$ it touches the origin and its non-zero states have axes within $\pm45^\circ$ of the predicted axis; and if $q=\hat K=0$ it is the origin alone.

For the pooled radius write $R_i^0=\dD\{Y_i,m_{\eta_0}(X_i)\}$. Each $\abs{R_i-R_i^0}\leq \Lambda(X_i)\norm{\heta-\eta_0}$, so $n^{-1}\sum_i\abs{R_i-R_i^0}=o_p(1)$. For any $\delta>0$ the fitted empirical distribution function at $r$ lies between the empirical distribution functions of the $R_i^0$ at $r\pm\delta$, up to an $o_p(1)$ proportion, so continuity and strict quantile separation give $\hat q_{1-\gamma}\to q_{1-\gamma}$. For a new response at fixed $x$ the distances to the fitted and true centres differ by at most $\dD\{\hat y(x),p_x\}=o_p(1)$, and continuity of $F_x$ at the quantile gives asymptotic conditional coverage. Without radius homogeneity the pooled distribution is a mixture over the predictor law, and the argument gives only marginal coverage. For split conformal prediction, the calibration scores and the future score are exchangeable conditionally on the training sample; after random tie-breaking the rank of the future score among the $m+1$ scores is uniform, and if it is at most $k$ the future score is at most the $k$th calibration order statistic. The ball therefore covers with probability at least $k/(m+1)\geq1-\gamma$, without a correct median model or independence of error and predictor; the same holds for scores scaled by a training-sample estimate $\hat\sigma(X_i)$.

\paragraph{Groupwise split conformal} Let the groups $g$ be fixed before the calibration outcomes are seen, for example classes of predictor magnitude. Condition on the training sample, on the group labels of the calibration predictors and on the event that the future predictor lies in $g$. If the $m_g$ calibration pairs in $g$ and the future pair are exchangeable given these, as when all pairs are independent and identically distributed, then their scores $s_i=\dD\{Y_i,\hat y(X_i)\}$ are exchangeable, and the argument above applied within $g$ gives
\[
\pr[\dD\{Y,\hat y(X)\}\leq\hat q_g\mid X\in g]\geq\frac{k_g}{m_g+1}\geq1-\gamma,\qquad k_g=\lceil(m_g+1)(1-\gamma)\rceil,
\]
with $\hat q_g=+\infty$ when $k_g>m_g$, that is, when $m_g<(1-\gamma)/\gamma$; for $\gamma=0{\dpt}1$ this happens for $m_g\leq8$. With ties among the scores the comparison $\leq$ makes the coverage larger, never smaller. If the scores are almost surely distinct, coverage is also at most $1-\gamma+1/(m_g+1)$. The guarantee is conditional on the group, averaged over $x$ in it, and does not give coverage at each $x$. Cross-conformal or cross-validation-based thresholds, as used for the fellow-eye screening, do not satisfy this argument, because each score is computed from a fit that used the other folds' calibration outcomes; their coverage is reported as empirical.

\subsection{Proof of Lemma~\ref{lem:powervec}}\label{app:sub:pf-powervec}
$\Log z=2\artanh(\abs z)z/\abs z=Ke^{2i\Kraw}=2J$. Writing $\alpha=\alpha_1+i\alpha_2$, $\beta=\beta_1+i\beta_2$ and $v=v_1+iv_2$, $\alpha v+\beta\cj v=\{(\alpha_1+\beta_1)v_1+(\beta_2-\alpha_2)v_2\}+i\{(\alpha_2+\beta_2)v_1+(\alpha_1-\beta_1)v_2\}$, which gives $\mathcal{M}$ and $\det\mathcal M=\alpha_1^2-\beta_1^2+\alpha_2^2-\beta_2^2$. If $b=0$, $m_\vt(X)=\Exp(\alpha\Log X+\beta\cj{\Log X})$ and $\Log\circ\Exp$ is the identity. For minus cylinder $C=-K$, $J_0=-(C/2)\cos2\Kraw$ and $J_{45}=-(C/2)\sin2\Kraw$.

\section{Simulation design and theory for the error laws}\label{app:sec:simdesign}

\subsection{Common framework}\label{app:sub:sim-framework}
Responses are $Y=T_{m_{\vt_0}(X)}(\varepsilon)$ with $\varepsilon$ independent of $X$ and
\begin{equation}\label{app:eq:truth}
\tau_{b0}=-0{\dpt}18+0{\dpt}22i,\qquad \alpha_0=0{\dpt}85+0{\dpt}08i,\qquad \beta_0=0{\dpt}12-0{\dpt}10i,
\end{equation}
so that $b_0=\Exp(\tau_{b0})=-0{\dpt}0894+0{\dpt}1093i$. Results are reported for the components $q=(b_R,b_I,\alpha_R,\alpha_I,\beta_R,\beta_I)$, the intercept as the disk point $b$. By \eqref{eq:radial} a predictor with $\Log X=Ke^{iA}$ is mapped at distance $Kc(A)$ from $b$, where
\begin{equation}\label{app:eq:ctheta}
c(\theta)=\abs{\alpha_0+\beta_0e^{-2i\theta}}\in[\abs{\alpha_0}-\abs{\beta_0},\abs{\alpha_0}+\abs{\beta_0}]=[0{\dpt}6976,1{\dpt}0100];
\end{equation}
the map is mildly contracting in most directions and mildly expanding in a narrow band of predictor angles. Predictors are $X=\Exp(Ke^{iA})$ with $K$ and $A$ independent: design X0 has $K\sim\mathrm{Gamma}(2,\text{rate }2)$ and $A$ von Mises with mean 0 and concentration 2, and design X1, used for E4 only, has the same $K$ and a uniform $A$.

All studies minimize $Q_n$ by BFGS from eight truth-independent starts and evaluate marginal 95\% pairs-bootstrap percentile intervals, the mean Poincar\'e loss $\mathrm{MD}_c$ of $\hat b$, $\Exp(\hat\alpha)$ and $\Exp(\hat\beta)$, and, on an independent test sample, the integrated regression error IMRE, the mean intrinsic distance between fitted and true conditional medians, and the excess of the prediction loss over the oracle loss; \S~{E3} gives the algorithm, the measures and their Monte Carlo standard errors \citep{morris19}, and Table~\ref{app:tab:studies} the settings.

\begin{table}
\caption{The six simulation studies. $N_{\mathrm{rep}}$: replications per scenario; $N_{\mathrm{CI}}$: replications with bootstrap intervals; $B$: bootstrap resamples; $N_{\mathrm{test}}$: test-sample size. The $n$-grid is $\{50,100,250,500\}$, or $\{100,250,500\}$ for E2-HEX. Fits: $12\,000$ per study, $36\,000$ for E2-HEX and $4000$ for E4; bootstrap refits $1{\dpt}8\times10^6$ per study, $1{\dpt}43\times10^6$ for E2-HEX and $6\times10^5$ for E4}\label{app:tab:studies}
\centering\small
\begin{tabular}{lllcccccc}
\toprule
Study & Levels & Centring & $N_{\mathrm{rep}}$ & $N_{\mathrm{CI}}$ & $B$ & $N_{\mathrm{test}}$ & Code\\
\midrule
E0-VM & $\kappa\in\{0{\dpt}5,2,8\}$ & calibrated & 1000 & 300 & 500 & 5000 & R + C\\
E0-WC & $\rho=A_1(\kappa)$ & calibrated & 1000 & 300 & 500 & 5000 & Python\\
E2-HEX & 6 laws, $\kappa\in\{2{\dpt}5,10\}$ & exact & 1000 & 200 & 199 & 2000 & Python\\
E3-U & $q\in\{18,10,5\}$ & exact & 1000 & 300 & 500 & 5000 & Python\\
E4 & $r_0=1/6$ & exact & 1000 & 300 & 500 & 5000 & Python\\
B4-L & three values of $\lambda$ & exact & 1000 & 300 & 500 & 5000 & Python\\
\bottomrule
\end{tabular}

\end{table}

\subsection{Error laws}\label{app:sub:sim-errors}
Every law is written as $\varepsilon=\abs\varepsilon e^{i\Phi}$, with intrinsic radius $R=2\artanh\abs\varepsilon$, and is drawn independently of $X$; the response is $Y=T_{m_{\vt_0}(X)}(\varepsilon)$. Table~\ref{tab:simdesign} summarizes the laws, and \S~{E1\textperiodcentered 1} gives their construction, calibration constants and noise levels, with figures of draws. E0-VM and E0-WC have radius $\mathrm{Beta}(2,3)$ and a von Mises angle with $\kappa\in\{0{\dpt}5,2,8\}$ or a wrapped Cauchy angle with the same first trigonometric moment; they are recentred by a M\"obius translation at the sample intrinsic median of $10^4$ calibration draws, and so are centred only approximately (Lemma~\ref{app:lem:centdesign}(d)). The six E2-HEX laws mix von Mises angles, $\kappa\in\{2{\dpt}5,10\}$, centred at the vertices $0{\dpt}30+j\pi/3$ of a hexagon with weights $w_j$, and have radius $\mathrm{Beta}[12m(\Phi),12\{1-m(\Phi)\}]$ with $\mathrm{logit}\,m(\Phi)=\mathrm{logit}(1/6)+\gamma h(\Phi)$: A0 is antipodal, A1 is A0 with a radius that depends on the angle, H0 is six-fold, H1 three-fold, H2 balanced without symmetry, $\sum_jw_je^{ij\pi/3}=0$, and H3 is H2 with a radius that depends on the angle; all are exactly centred by Lemma~\ref{app:lem:centdesign}(a)--(c). E3-U has radius $\mathrm{Beta}(2,q)$, $q\in\{18,10,5\}$, and a uniform angle, so that $\cE=\{q+1+2/(q+2)\}/2$. E4 has a uniform angle and radius $\mathrm{Beta}[12\mu_R(\Phi),12\{1-\mu_R(\Phi)\}]$ with $\mu_R(\Phi)=\mathrm{expit}\{\mathrm{logit}(1/6)+0{\dpt}8\cos3\Phi\}$; it is exactly centred by three-fold invariance and has $\cE=\infty$. B4-L has density $(\lambda^2-1)e^{-\lambda\dD(0,e)}/(2\pi)$ with respect to $dA_\D$, so that its intrinsic radius is the sum of independent exponential variables with rates $\lambda-1$ and $\lambda+1$ and the estimator is the maximum likelihood estimator (Lemma~\ref{app:lem:laplace}); $\lambda\in\{2{\dpt}6402,3{\dpt}1049,3{\dpt}9436\}$ matches the mean intrinsic noise of E0-VM.

\subsection{Centring of the designs}\label{app:sub:sim-centring}

\begin{lemma}\label{app:lem:centdesign}
(a) If the law of $\varepsilon$ is invariant under $z\mapsto e^{2\pi i/k}z$ for some $k\geq2$, then $E(U)=0$; this covers E3-U and B4-L (all $k$), E4 ($k=3$), A0 and A1 ($k=2$), H0 ($k=6$) and H1 ($k=3$). (b) Under \textup{(}{E1}\textup{)}, $E(U)=A_1(\kappa)e^{i\mu}\sum_{j=0}^5w_j\omega^j$ whatever $\gamma$ and $h$; for $\kappa>0$, $E(U)=0$ if and only if $\sum_jw_j\omega^j=0$. A0, A1 and H0--H3 are balanced. (c) In these cases the origin is the unique intrinsic median of $\varepsilon$. (d) Under recentring $\varepsilon=T_{-\hat c}(\varepsilon^*)$, if $c$ is the intrinsic median of $\varepsilon^*$, the median of $\varepsilon$ is $e_0=T_{-\hat c}(c)$, and $\dD(0,e_0)=\dD(\hat c,c)$.
\end{lemma}
\begin{proof}
(a) Invariance gives $E(U)=e^{2\pi i/k}E(U)$ with $e^{2\pi i/k}\neq1$. (b) By independence of $J$ and $\Psi$, $E(e^{i\Phi})=e^{i\mu}E(\omega^J)E(e^{i\Psi})$ and $E(e^{i\Psi})=A_1(\kappa)>0$; the sum vanishes for H2 and H3 by direct computation. (c) Each law has a density with respect to area, so it has no atom at 0 and is not carried by a geodesic, and Proposition~\ref{prop:centring} applies. (d) $T_{-\hat c}$ is an isometry, so $E\{\dD(\varepsilon,e)\}=E[\dD\{\varepsilon^*,T_{\hat c}(e)\}]$, minimized exactly when $T_{\hat c}(e)=c$; and $\dD\{0,T_{-\hat c}(c)\}=\dD\{T_{-\hat c}(\hat c),T_{-\hat c}(c)\}=\dD(\hat c,c)$.
\end{proof}

Rotation by $\pi$ is the cube of rotation by $\pi/3$, so six-fold symmetry implies antipodal symmetry but not conversely; three-fold symmetry (H1, E4) does not imply antipodal symmetry; and balance (H2, H3) needs no symmetry. All imply $E(U)=0$, which is all that centring requires, and a radius that depends on the angle (A1, H3, E4) does not affect it. By part (d) the conditional median under E0 is $T_{m_{\vt_0}(X)}(e_0)$, which need not belong to the model unless $e_0=0$, so E0 targets a pseudo-true value at distance $O_p(10^{-2})$ from $\vt_0$ (\S~{E9\textperiodcentered 1}). On independent validation samples, the sample median of every centred law lies within $0{\dpt}013$ of the origin and the mean unit direction is of the order of its null scale $\{\pi/(4N_{\mathrm{val}})\}^{1/2}$, $N_{\mathrm{val}}$ the validation sample size.

\subsection{Regularity of the error laws}\label{app:sub:sim-regularity}
Proposition~\ref{prop:sandwich} requires a density with respect to hyperbolic area that is bounded near the origin, and its curvature involves $\coth R$, so a finite $A$ needs $E(1/\abs \varepsilon)<\infty$.

\begin{lemma}\label{app:lem:radial}
Let $\Phi$ have a continuous positive density $f_\Phi$ on the circle and, given $\Phi=\phi$, let $\abs \varepsilon$ have the $\mathrm{Beta}\{p(\phi),q(\phi)\}$ density with $p,q$ continuous and positive. (i) The density of $\varepsilon$ with respect to $dA_\D$ at $re^{i\phi}$ is $f_\Phi(\phi)f_{\abs \varepsilon\mid\Phi}(r\mid\phi)(1-r^2)^2/(4r)$; it is bounded near 0 if and only if $\min_\phi p(\phi)\geq2$. (ii) $E(1/\abs \varepsilon\mid\Phi=\phi)=\{p(\phi)+q(\phi)-1\}/\{p(\phi)-1\}$ if $p(\phi)>1$ and is infinite otherwise; hence $\cE<\infty$ if $\min_\phi p>1$, and $\cE=\infty$ if $p\leq1$ on a set of angles of positive measure.
\end{lemma}
\begin{proof}
(i) In Euclidean polar coordinates $dA_\D=4r(1-r^2)^{-2}dr\,d\phi$, which gives the density. As $r\to0$ it behaves like $C(\phi)r^{p(\phi)-2}$ with $C(\phi)=f_\Phi(\phi)/[4B\{p(\phi),q(\phi)\}]$, bounded above and below by continuity and compactness, so it stays bounded if $p\geq2$ everywhere and is unbounded along $\phi_0$ if $p(\phi_0)<2$. (ii) $E(\abs \varepsilon^{-1}\mid\phi)=B(p-1,q)/B(p,q)=(p+q-1)/(p-1)$ for $p>1$, and $\int_0r^{p-2}dr=\infty$ for $p\leq1$. Since $\coth R=(1+\abs \varepsilon^2)/(2\abs \varepsilon)$ and $\abs \varepsilon<1$, $\cE<\infty$ if and only if $E(1/\abs \varepsilon)<\infty$.
\end{proof}

Isometries preserve $dA_\D$, so the recentred designs inherit the bounded density of the raw law, whose radius has $p=2$. For B4-L, the density is at most $(\lambda^2-1)/(2\pi)$ and
\begin{equation}\label{app:eq:cElaplace}
\cE=\frac{\lambda^2-1}2\int_0^\infty\coth t\{e^{-(\lambda-1)t}-e^{-(\lambda+1)t}\}dt=(\lambda^2-1)\int_0^\infty\cosh t\,e^{-\lambda t}dt=\lambda,
\end{equation}
because $e^{-(\lambda-1)t}-e^{-(\lambda+1)t}=2e^{-\lambda t}\sinh t$. For E3-U, $E(1/\abs \varepsilon)=q+1$ and $\cE=\{q+1+2/(q+2)\}/2$. Table~{E1} collects the results.

\begin{lemma}\label{app:lem:laplace}
Under B4-L the conditional density of $Y$ given $X$ with respect to $dA_\D$ is $g_\lambda[\dD\{Y,m_\vt(X)\}]$, so for fixed $\lambda$ the maximum likelihood estimator of $\vt$ minimizes $Q_n$. If $M=E(J_0^\T J_0)$ is finite, the inverse Fisher information for $\eta$ is $(2/\lambda^2)M^{-1}$, which equals $\Sigma$ of Corollary~\ref{cor:isotropic} with $\cE=\lambda$.
\end{lemma}
\begin{proof}
$T_m$ is an isometry and preserves $dA_\D$, so $Y=T_{m_\vt(X)}(\varepsilon)$ has density $g_\lambda[\dD\{y,m_\vt(X)\}]$ and the log-likelihood is $n\log\{(\lambda^2-1)/(2\pi)\}-\lambda nQ_n(\vt)$. The score of one observation is $\lambda J_0^\T U$ (\S~\ref{app:sub:geom-diff}), so the information is $\lambda^2E(J_0^\T UU^\T J_0)=(\lambda^2/2)M$, using $E(UU^\T\mid X)=I_2/2$; its inverse is $(2/\lambda^2)M^{-1}$, and \eqref{app:eq:cElaplace} gives $\cE=\lambda$.
\end{proof}

For E4, $p(\phi)=12\,\mathrm{expit}\{\mathrm{logit}(1/6)+0{\dpt}8\cos3\phi\}\leq1$ on $5{\dpt}41\%$ of angles, so $E(1/\abs \varepsilon)=\infty$; for A1 and H3, $p_{\min}=12\,\mathrm{expit}\{\mathrm{logit}(1/6)-0{\dpt}5\}=1{\dpt}298\in(1,2)$.

\subsection{Predictor leverage}\label{app:sub:sim-leverage}

\begin{lemma}\label{app:lem:leverage}
(a) Let $K\sim\mathrm{Gamma}(2,\text{rate }2)$ and let $A$ be independent of $K$ with a density that is positive on the circle, and let $\eta_0$ be the simulation parameter \eqref{app:eq:truth}. Let $e_4$ be the coordinate direction of $\mathrm{Im}\,\alpha$ in $\eta$ and $J_0=J_{\eta_0}(X)$. Then $\norm{J_0e_4}\geq0{\dpt}68\sinh\{c(A)K\}$ and $E\norm{J_0e_4}^2=\infty$. Consequently $M=E(J_0^\T J_0)$ has an infinite diagonal entry, the random Lipschitz constant of Assumption~\ref{ass:regularity} is not square integrable, and for any error independent of $X$ with $E(UU^\T)$ non-singular the score covariance $B$ has an infinite diagonal entry.
(b) More generally, let $K\sim\mathrm{Gamma}(2,\text{rate }\lambda)$ with $A$ independent of $K$, let $\eta_0$ be arbitrary and $c(\theta)=\abs{\alpha_0+\beta_0e^{-2i\theta}}$. (i) If $\pr\{c(A)\geq\lambda/2\}>0$, then $E\norm{J_0}_F^2=\infty$. (ii) If $2\max_\theta c(\theta)<\lambda$, then $E\norm{J_0}_F^2<\infty$, and the same holds uniformly on a neighbourhood of $\eta_0$ that is small enough for the strict inequality to persist. (iii) If $\alpha_0=\beta_0=0$, the intercept columns of $J_0$ are constant and the slope columns have norm proportional to $K$, so all moments are finite.
\end{lemma}
\begin{proof}
Write $u=Ke^{iA}$ and $v=\alpha_0u+\beta_0\cj u=u(\alpha_0+\beta_0e^{-2iA})$, so $\abs v=Kc(A)$. Since $m_\eta(X)=T_b\{\Exp(v)\}$ and $T_b$ is an isometry, $\norm{J_0e_4}$ is the Riemannian norm of $(D\Exp)_v(iu)$. In curvature $-1$ the differential of $\Exp$ at $v$ preserves the component of a tangent vector parallel to $v$ and multiplies the orthogonal component by $\sinh\abs v/\abs v$. The component of $iu$ orthogonal to $v$ has length $\abs{\mathrm{Re}(u\cj v)}/\abs v=K\,\mathrm{Re}(\alpha_0+\beta_0e^{-2iA})/c(A)\geq0{\dpt}6938K/1{\dpt}0100$, because $\mathrm{Re}(\alpha_0+\beta_0e^{-2iA})\geq0{\dpt}85-\abs{\beta_0}>0{\dpt}6938$. Hence $\norm{J_0e_4}\geq0{\dpt}687\sinh\{c(A)K\}/c(A)\geq0{\dpt}68\sinh\{c(A)K\}$. For fixed $c\geq1$, $E\sinh^2(cK)=\int_0^\infty4ke^{-2k}\sinh^2(ck)dk=\infty$, since the integrand behaves like $ke^{2(c-1)k}$, and by \eqref{app:eq:ctheta} and positivity of the density of $A$, $\pr\{c(A)\geq1\}>0$; it equals $0{\dpt}176$ under von Mises $(0,2)$ and $0{\dpt}124$ under the uniform law. A Lipschitz constant on a neighbourhood of $\eta_0$ bounds $\norm{J_0}$, so it is not square integrable. Finally $e_4^\T Be_4=E\{e_4^\T J_0^\T E(UU^\T)J_0e_4\}\geq\lambda_{\min}\{E(UU^\T)\}E\norm{J_0e_4}^2=\infty$.

(b) The parameter directions $e_3$ and $e_4$ give $dv=u$ and $dv=iu$, which are orthogonal with $\abs u=K$, so the squared lengths of their components orthogonal to $v$ sum to $K^2$. Since the differential of $\Exp$ multiplies orthogonal components by $\sinh\abs v/\abs v$ and $\abs v=Kc(A)$, $\norm{J_0e_3}^2+\norm{J_0e_4}^2\geq\sinh^2\{c(A)K\}/c(A)^2$ when $c(A)>0$. On $\{c(A)\geq\lambda/2\}$ this is at least $\sinh^2(\lambda K/2)/(\abs{\alpha_0}+\abs{\beta_0})^2$, and $\int_0^\infty\lambda^2ke^{-\lambda k}\sinh^2(\lambda k/2)dk=\infty$, which proves (i). For (ii), the operator norm of the differential of $\Exp$ at $v$ is $\max(1,\sinh\abs v/\abs v)$, so the slope columns are bounded by $K\sinh\{c(A)K\}/\{c(A)K\}$, at most $K\cosh(c_{\max}K)$ with $c_{\max}=\max_\theta c(\theta)$. For the intercept columns, \eqref{app:eq:dp} with $dw=0$ gives $\abs{dp}\leq\abs{db}(\abs{1+\cj bw}+\abs{b+w}\abs w)/\abs{1+\cj bw}^2\leq4\abs{db}/\abs{1+\cj bw}^2$, so in the frame at $p$, by \eqref{app:eq:mobiusderiv}, their norm is at most $8\abs{db}/\{(1-\abs b^2)(1-\abs w^2)\}\leq C_b\cosh^2(\abs v/2)$, using $1-\abs w^2=\sech^2(\abs v/2)$. Hence $\norm{J_0}_F^2\leq C\{\cosh^2(c_{\max}K)+K^2\cosh^2(c_{\max}K)\}$, whose expectation is finite when $2c_{\max}<\lambda$; by continuity the bound holds uniformly near $\eta_0$. For (iii), $v=0$ and $w=0$ for every $X$, so the intercept columns are those of the fixed map $\tau_b\mapsto\Exp(\tau_b)$, and $dv\in\{u,iu,\cj u,i\cj u\}$ has length $K$.
\end{proof}

The failure is caused by a band of predictor angles of probability $0{\dpt}12$--$0{\dpt}18$ in which the map expands, combined with an exponential radial tail; it does not depend on the error law. A Gamma rate above $2\max_\theta c(\theta)=2{\dpt}02$, or bounded predictor support, gives finite moments. A faster-than-$n^{1/2}$ rate is what one expects of M-estimators when regressors have infinite variance, because a few high-leverage observations pin down the fit; we do not derive the limit law, and this explanation is heuristic.

\section{Simulation results}\label{app:sec:simres}

\subsection{Summary by study}\label{app:sub:sim-summary}

Table~{E3} summarizes coverage, bootstrap scale and bias by study, and Table~{E2} summarizes the studies with continuous error laws by level and $n$; E2-HEX is in Table~{E5}, and the 528 component--scenario entries are kept with the study outputs (\texttt{coord.csv}). All $88\,000$ fits terminated validly without retry, and all bootstrap sets were complete. Mean squared error decreases at every step of $n$ for every component at about the $n^{-1}$ rate; \S~{E8} gives the rates, the sensitivity to $B$, the finite-sample biases and the interpolation counts.

\subsection{Loss-contrast tests}\label{app:sub:sim-tests}

For single coordinates $\eta_j=\eta_{0j}$, alternatives are $\eta_0+\delta e_j$ with $\delta=ks_j$, $k=-5,\ldots,5$, where $s_j$ is a pilot standard deviation of $\heta_j$ at $n=100$. Critical values use the warp-speed method of \citet{giacomini13}: each replication draws one null-imposed bootstrap statistic, and the critical value at a cell is the 95\% quantile of the $N_{\mathrm{rep}}$ bootstrap statistics there; sizes use $N_{\mathrm{rep}}=2000$ and powers $N_{\mathrm{rep}}=1000$. Table~\ref{app:tab:single} summarizes these unbounded-design power functions; Fig.~\ref{fig:power} now shows the power functions under the regular bounded design. Under design X0 the plug-in Wald test is affected by the infinite score variance (Lemma~\ref{app:lem:leverage}; \S~{E10}).

\begin{table}
\caption{Single-coordinate tests (E0-VM, $\kappa=2$): size of the loss-contrast test with warp-speed bootstrap calibration ($N_{\mathrm{rep}}=2000$), size of the plug-in Wald test, and the deviation $\abs\delta$ at which the contrast test reaches power $0{\dpt}8$ (linear interpolation; the larger of the values for $\delta<0$ and $\delta>0$)}\label{app:tab:single}
\centering\small
\begin{tabular}{lrrrrrrrrr}
\toprule
& \multicolumn{3}{c}{Size, contrast} & \multicolumn{3}{c}{Size, plug-in Wald} & \multicolumn{3}{c}{$\abs\delta$ for power $0{\dpt}8$}\\
Parameter & 100 & 250 & 500 & 100 & 250 & 500 & 100 & 250 & 500\\
\midrule
$\mathrm{Re}\,\tau_b$ & 0{\dpt}067 & 0{\dpt}042 & 0{\dpt}060 & 0{\dpt}083 & 0{\dpt}079 & 0{\dpt}100 & 0{\dpt}177 & 0{\dpt}112 & 0{\dpt}076\\
$\mathrm{Im}\,\tau_b$ & 0{\dpt}055 & 0{\dpt}060 & 0{\dpt}051 & 0{\dpt}138 & 0{\dpt}174 & 0{\dpt}186 & 0{\dpt}204 & 0{\dpt}124 & 0{\dpt}092\\
$\mathrm{Re}\,\alpha$ & 0{\dpt}060 & 0{\dpt}063 & 0{\dpt}063 & 0{\dpt}065 & 0{\dpt}069 & 0{\dpt}069 & 0{\dpt}147 & 0{\dpt}090 & 0{\dpt}069\\
$\mathrm{Im}\,\alpha$ & 0{\dpt}052 & 0{\dpt}070 & 0{\dpt}058 & 0{\dpt}128 & 0{\dpt}152 & 0{\dpt}163 & 0{\dpt}143 & 0{\dpt}089 & 0{\dpt}053\\
$\mathrm{Re}\,\beta$ & 0{\dpt}059 & 0{\dpt}067 & 0{\dpt}056 & 0{\dpt}093 & 0{\dpt}102 & 0{\dpt}121 & 0{\dpt}133 & 0{\dpt}081 & 0{\dpt}056\\
$\mathrm{Im}\,\beta$ & 0{\dpt}053 & 0{\dpt}066 & 0{\dpt}058 & 0{\dpt}102 & 0{\dpt}135 & 0{\dpt}141 & 0{\dpt}137 & 0{\dpt}081 & 0{\dpt}055\\
\bottomrule
\end{tabular}

\end{table}

\section{Simulation studies aligned with the regular theory}\label{app:sec:aligned}

\subsection{Implementation and common design}\label{app:sub:stud-design}
The studies of this section were run with a second, independent implementation 
%(file \texttt{dfdr\_core.py} of the repository), 
whose analytic gradient agrees with central differences to $4{\dpt}8\times10^{-11}$. The criterion is minimized by BFGS from the tangent least-squares fit and the identity map, keeping the smaller criterion; each replicate has its own random stream, and we record whether $Q_n(\heta)\leq Q_n(\eta_0)$ (\S~{E12}).

The parameter is that of \S~\ref{sub:simdesign}. The predictor design TB is $X=\Exp(Ke^{iA})$ with $K\sim\mathrm{Gamma}(2,\text{rate }2)$ conditioned on $K\leq1{\dpt}5$ and $A$ von Mises with mean 0 and concentration 2; the support is bounded and contains an open set, so with the regular laws below all conditions of Proposition~\ref{prop:sandwich} hold. The exactly centred regular laws are E3-U with $q=10$; H1 and H2 of \textup{(}{E1}\textup{)} with $\kappa=2{\dpt}5$, $\mu=0{\dpt}3$ and $\mathrm{Beta}(2,10)$ radius; and B4-L with $\lambda=3{\dpt}1049$. The theoretical $\Sigma$ of Proposition~\ref{prop:sandwich} was computed by Monte Carlo integration with $4\times10^5$ predictor and $2\times10^6$ error draws; for E3-U it agrees with $(2/\cE^2)M^{-1}$ of Corollary~\ref{cor:isotropic}. Standardized estimates use $(\heta_j-\eta_{0j})/(\Sigma_{jj}/n)^{1/2}$.

\subsection{Regular design: estimation, standard errors and coverage (S1)}\label{app:sub:stud-regular}
\begin{figure}
\centering
\includegraphics[width=\textwidth]{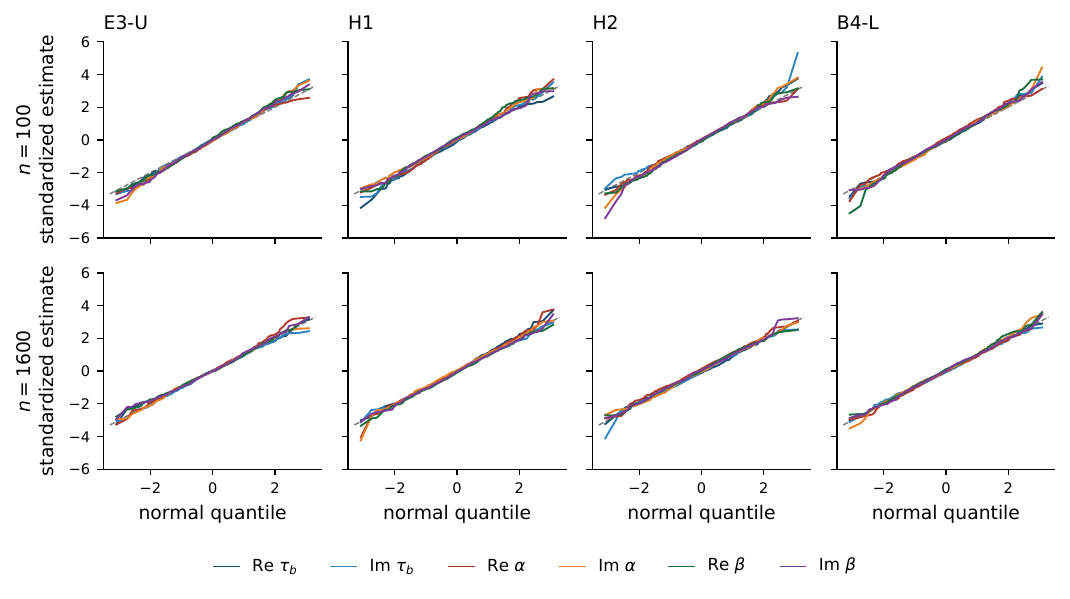}
\caption{S1: normal quantile plots of the standardized estimates $(\heta_j-\eta_{0j})/(\Sigma_{jj}/n)^{1/2}$, one line per coordinate, at $n=100$ (top) and $n=1600$ (bottom); 500 replicates per panel; dashed line: identity.}\label{app:fig:s1qq}
\end{figure}

For each of the four regular laws and $n\in\{100,400,1600\}$, 500 data sets were fitted. For each fit the plug-in sandwich $\hat A^{-1}\hat B\hat A^{-1}$ was computed with the central-difference Hessian \eqref{app:eq:centraldiff}, $a_n=n^{-1/3}$, and the score covariance; for the first 150 data sets with $n\leq400$, pairs-bootstrap percentile intervals and standard errors were computed from $B=200$ refits started at $\heta$. Table~\ref{app:tab:stud-regular} gives the results and Fig.~\ref{app:fig:s1qq} the standardized sampling distributions. Finite Monte Carlo error makes the Frobenius distance positive even for exactly normal estimates with covariance $\Sigma/n$: for 500 such draws it has mean $0{\dpt}098$ and 95\% quantile $0{\dpt}150$, and the Kolmogorov--Smirnov distance of one standardized coordinate from $N(0,1)$ has 95\% quantile about $0{\dpt}061$. At $n=1600$ the Frobenius distances are within this range, except H1 at its 95\% quantile, and the largest Kolmogorov--Smirnov distance over six coordinates is $0{\dpt}075$. The variance ratios exceed one at $n=100$, by up to 38\%, which the pairs bootstrap tracks: its standard errors are 2--14\% larger than the sampling standard deviations. Plug-in standard errors are too small at every $n$, increasingly less so as $n$ grows, so plug-in Wald intervals undercover. Of 72 coordinate--cell biases, one exceeds three Monte Carlo standard errors ($3{\dpt}3$, H2, $n=1600$, $1{\dpt}4\times10^{-3}$). In all 6000 fits $Q_n(\heta)\leq Q_n(\eta_0)$.

\begin{table}
\caption{S1, regular design: largest absolute bias ($\times10^3$) and largest $\abs{\mathrm{bias}}/\mathrm{MCSE}$; range of $n\widehat\var(\heta_j)/\Sigma_{jj}$; relative Frobenius distance (bootstrap Monte Carlo standard error); largest Kolmogorov--Smirnov distance of the standardized coordinates from $N(0,1)$; median over coordinates of plug-in standard error over sampling standard deviation (SW/ESE); mean (smallest) coverage of 95\% plug-in Wald intervals; median bootstrap standard error over sampling standard deviation (BS/ESE); mean (smallest) coverage of 95\% bootstrap percentile intervals}\label{app:tab:stud-regular}
\centering\footnotesize
\resizebox{\textwidth}{!}{\begin{tabular}{lrcccccccccc}
\toprule
Law & $n$ & Bias & $\abs z$ & Variance ratio & Frobenius & KS & SW/ESE & Wald coverage & BS/ESE & Bootstrap coverage\\
\midrule
E3-U & 100 & 1{\dpt}8 & 0{\dpt}9 & 1{\dpt}14--1{\dpt}34 & 0{\dpt}276 (0{\dpt}045) & 0{\dpt}086 & 0{\dpt}72 & 0{\dpt}855 (0{\dpt}790) & 1{\dpt}06 & 0{\dpt}960 (0{\dpt}947)\\
 & 400 & 1{\dpt}6 & 1{\dpt}9 & 0{\dpt}99--1{\dpt}08 & 0{\dpt}094 (0{\dpt}033) & 0{\dpt}047 & 0{\dpt}87 & 0{\dpt}905 (0{\dpt}844) & 1{\dpt}06 & 0{\dpt}959 (0{\dpt}953)\\
 & 1600 & 0{\dpt}7 & 1{\dpt}6 & 0{\dpt}91--1{\dpt}08 & 0{\dpt}082 (0{\dpt}024) & 0{\dpt}038 & 0{\dpt}93 & 0{\dpt}932 (0{\dpt}900) & -- & --\\
H1 & 100 & 4{\dpt}7 & 2{\dpt}7 & 1{\dpt}10--1{\dpt}38 & 0{\dpt}275 (0{\dpt}041) & 0{\dpt}070 & 0{\dpt}75 & 0{\dpt}833 (0{\dpt}738) & 1{\dpt}07 & 0{\dpt}948 (0{\dpt}940)\\
 & 400 & 1{\dpt}4 & 1{\dpt}6 & 0{\dpt}96--1{\dpt}11 & 0{\dpt}092 (0{\dpt}026) & 0{\dpt}056 & 0{\dpt}85 & 0{\dpt}902 (0{\dpt}856) & 1{\dpt}04 & 0{\dpt}951 (0{\dpt}933)\\
 & 1600 & 1{\dpt}0 & 2{\dpt}2 & 1{\dpt}01--1{\dpt}16 & 0{\dpt}154 (0{\dpt}040) & 0{\dpt}062 & 0{\dpt}89 & 0{\dpt}914 (0{\dpt}892) & -- & --\\
H2 & 100 & 2{\dpt}5 & 1{\dpt}3 & 1{\dpt}08--1{\dpt}27 & 0{\dpt}199 (0{\dpt}053) & 0{\dpt}060 & 0{\dpt}74 & 0{\dpt}852 (0{\dpt}780) & 1{\dpt}12 & 0{\dpt}956 (0{\dpt}940)\\
 & 400 & 1{\dpt}3 & 1{\dpt}5 & 1{\dpt}00--1{\dpt}18 & 0{\dpt}120 (0{\dpt}036) & 0{\dpt}041 & 0{\dpt}83 & 0{\dpt}896 (0{\dpt}850) & 1{\dpt}02 & 0{\dpt}940 (0{\dpt}920)\\
 & 1600 & 1{\dpt}4 & 3{\dpt}3 & 0{\dpt}93--1{\dpt}01 & 0{\dpt}087 (0{\dpt}025) & 0{\dpt}075 & 0{\dpt}94 & 0{\dpt}931 (0{\dpt}902) & -- & --\\
B4-L & 100 & 7{\dpt}6 & 2{\dpt}3 & 1{\dpt}18--1{\dpt}26 & 0{\dpt}230 (0{\dpt}046) & 0{\dpt}069 & 0{\dpt}78 & 0{\dpt}857 (0{\dpt}788) & 1{\dpt}14 & 0{\dpt}966 (0{\dpt}940)\\
 & 400 & 2{\dpt}3 & 1{\dpt}4 & 0{\dpt}92--1{\dpt}18 & 0{\dpt}181 (0{\dpt}040) & 0{\dpt}049 & 0{\dpt}87 & 0{\dpt}915 (0{\dpt}906) & 1{\dpt}04 & 0{\dpt}950 (0{\dpt}893)\\
 & 1600 & 1{\dpt}1 & 1{\dpt}5 & 0{\dpt}91--1{\dpt}03 & 0{\dpt}085 (0{\dpt}023) & 0{\dpt}048 & 0{\dpt}95 & 0{\dpt}937 (0{\dpt}930) & -- & --\\
\bottomrule
\end{tabular}}

\end{table}

\subsection{Diagnosis of the plug-in Wald undercoverage}\label{app:sub:stud-wald}
To separate finite-sample bias and non-normality from errors in estimating the curvature, every S1 data set was regenerated from its recorded seed (all 6000 estimates agree with the first run to $10^{-16}$), and four sets of standard errors were compared: the oracle $(\Sigma_{jj}/n)^{1/2}$; the sandwich with the true $A$ and the estimated $B$; the sandwich with the estimated $A$ and the true $B$; and the plug-in sandwich, with $\hat A$ from \eqref{app:eq:centraldiff} at four bandwidths $a_n\in\{0{\dpt}5n^{-1/3},n^{-1/3},2n^{-1/3},n^{-1/4}\}$. Table~\ref{app:tab:stud-wald} gives the coverage of the corresponding 95\% Wald intervals. Three conclusions follow (\S~{E14}). First, at $n=100$ even oracle intervals cover only $0{\dpt}91$--$0{\dpt}93$, because the sampling variance exceeds its limit there; at $n\geq400$ oracle coverage is $0{\dpt}94$--$0{\dpt}96$. Second, $\hat B$ is not the problem: with the true $A$ and the estimated $B$ coverage equals oracle coverage to within $0{\dpt}008$. Third, the remaining loss comes from $\hat A$, whose effect depends on the bandwidth as a bias--variance trade-off predicts, $0{\dpt}5n^{-1/3}$ giving $0{\dpt}934$--$0{\dpt}946$ at $n=1600$; the pairs bootstrap avoids both difficulties.

\begin{table}
\caption{Coverage of 95\% Wald intervals, mean over the six coordinates (500 replicates; Monte Carlo standard error about $0{\dpt}010$): oracle standard errors and the ratio of the oracle to the sampling standard deviation (median over coordinates); true $A$ with estimated $B$; estimated $A$ ($a_n=n^{-1/3}$) with true $B$; and plug-in standard errors at four bandwidths}\label{app:tab:stud-wald}
\centering\footnotesize
\resizebox{\textwidth}{!}{\begin{tabular}{lrcccccccc}
\toprule
& & \multicolumn{2}{c}{Oracle} & True $A$, & Est.\ $A$, & \multicolumn{4}{c}{Plug-in, bandwidth $a_n$}\\
Law & $n$ & Coverage & Ratio & est.\ $B$ & true $B$ & $0{\dpt}5n^{-1/3}$ & $n^{-1/3}$ & $2n^{-1/3}$ & $n^{-1/4}$\\
\midrule
E3-U & 100 & 0{\dpt}918 & 0{\dpt}89 & 0{\dpt}913 & 0{\dpt}865 & 0{\dpt}863 & 0{\dpt}855 & 0{\dpt}890 & 0{\dpt}864\\
 & 400 & 0{\dpt}945 & 0{\dpt}99 & 0{\dpt}941 & 0{\dpt}907 & 0{\dpt}922 & 0{\dpt}905 & 0{\dpt}896 & 0{\dpt}894\\
 & 1600 & 0{\dpt}955 & 1{\dpt}01 & 0{\dpt}953 & 0{\dpt}933 & 0{\dpt}946 & 0{\dpt}932 & 0{\dpt}910 & 0{\dpt}912\\
H1 & 100 & 0{\dpt}914 & 0{\dpt}90 & 0{\dpt}911 & 0{\dpt}851 & 0{\dpt}840 & 0{\dpt}833 & 0{\dpt}876 & 0{\dpt}850\\
 & 400 & 0{\dpt}939 & 0{\dpt}97 & 0{\dpt}939 & 0{\dpt}908 & 0{\dpt}919 & 0{\dpt}902 & 0{\dpt}895 & 0{\dpt}896\\
 & 1600 & 0{\dpt}947 & 0{\dpt}98 & 0{\dpt}946 & 0{\dpt}915 & 0{\dpt}934 & 0{\dpt}914 & 0{\dpt}893 & 0{\dpt}894\\
H2 & 100 & 0{\dpt}921 & 0{\dpt}92 & 0{\dpt}918 & 0{\dpt}864 & 0{\dpt}851 & 0{\dpt}852 & 0{\dpt}890 & 0{\dpt}864\\
 & 400 & 0{\dpt}939 & 0{\dpt}96 & 0{\dpt}931 & 0{\dpt}901 & 0{\dpt}917 & 0{\dpt}896 & 0{\dpt}890 & 0{\dpt}888\\
 & 1600 & 0{\dpt}954 & 1{\dpt}01 & 0{\dpt}955 & 0{\dpt}931 & 0{\dpt}943 & 0{\dpt}931 & 0{\dpt}914 & 0{\dpt}916\\
B4-L & 100 & 0{\dpt}929 & 0{\dpt}91 & 0{\dpt}921 & 0{\dpt}863 & 0{\dpt}863 & 0{\dpt}857 & 0{\dpt}856 & 0{\dpt}853\\
 & 400 & 0{\dpt}940 & 0{\dpt}95 & 0{\dpt}939 & 0{\dpt}915 & 0{\dpt}928 & 0{\dpt}915 & 0{\dpt}903 & 0{\dpt}907\\
 & 1600 & 0{\dpt}948 & 1{\dpt}00 & 0{\dpt}947 & 0{\dpt}935 & 0{\dpt}945 & 0{\dpt}937 & 0{\dpt}918 & 0{\dpt}922\\
\bottomrule
\end{tabular}}

\end{table}

\subsection{Tests under predictor-dependent dispersion (S2)}\label{app:sub:stud-tests}
The error has uniform direction and radius $\mathrm{Beta}\{2,18\exp(-0{\dpt}85K_X)\}$, so it is exactly centred but its spread increases with predictor magnitude, and the residual bootstrap is not justified. We test $\beta=0$ under $\beta_0=\delta(1-i)/2^{1/2}$, $\delta\in\{0,0{\dpt}06,0{\dpt}12\}$, the other parameters as above, with $n\in\{200,400\}$ and 1000 replicates. Both calibrations are evaluated by the warp-speed method of \citet{giacomini13}: each replicate contributes one bootstrap statistic, and the critical value is the 95\% quantile of these over the replicates of a cell. The two calibrations are (i) and (ii) of \S~\ref{sub:tests}. Table~\ref{app:tab:stud-tests} shows that the centred pairs bootstrap has size close to $0{\dpt}05$ whereas the residual bootstrap rejects about $9\%$ of the time, as expected when the error law depends on $X$; the larger power of the residual bootstrap reflects this size distortion.

\begin{table}
\caption{S2: rejection rates of the loss-contrast test of $\beta=0$ at level $0{\dpt}05$ under predictor-dependent dispersion (1000 replicates; Monte Carlo standard errors in parentheses)}\label{app:tab:stud-tests}
\centering\small
\begin{tabular}{rrcc}
\toprule
$n$ & $\delta$ & Centred pairs bootstrap & Null-imposed residual bootstrap\\
\midrule
200 & 0 & 0{\dpt}032 (0{\dpt}006) & 0{\dpt}087 (0{\dpt}009)\\
200 & 0{\dpt}06 & 0{\dpt}321 (0{\dpt}015) & 0{\dpt}424 (0{\dpt}016)\\
200 & 0{\dpt}12 & 0{\dpt}840 (0{\dpt}012) & 0{\dpt}910 (0{\dpt}009)\\
400 & 0 & 0{\dpt}049 (0{\dpt}007) & 0{\dpt}091 (0{\dpt}009)\\
400 & 0{\dpt}06 & 0{\dpt}541 (0{\dpt}016) & 0{\dpt}724 (0{\dpt}014)\\
400 & 0{\dpt}12 & 0{\dpt}991 (0{\dpt}003) & 0{\dpt}994 (0{\dpt}002)\\
\bottomrule
\end{tabular}

\end{table}

\paragraph{Ordinary bootstrap calibration (S2b)} To check the warp-speed calibration, the first 250 null data sets and the first 100 data sets with $\delta=0{\dpt}06$ at $n=200$ were regenerated from their seeds (test statistics identical to those of S2) and each was calibrated by its own 499 centred pairs-bootstrap resamples, $p=\{1+\sum_r\ind(T_n^{*(r)}\geq T_n)\}/500$ (code \texttt{studies\_additional.t\_rep}). Table~\ref{app:tab:studx-ordinary} shows that the per-data-set critical values are centred on the warp-speed critical value and that the two calibrations reach the same decision in $98{\dpt}8\%$ and $97\%$ of the data sets. Under the null the ordinary bootstrap rejected $0{\dpt}024$ (Monte Carlo standard error $0{\dpt}010$), against $0{\dpt}032$ ($0{\dpt}006$) for the warp-speed calibration over 1000 replicates, and its $p$-values had mean $0{\dpt}55$, with $5{\dpt}2\%$ below $0{\dpt}10$: at $n=200$ the test is mildly conservative under both calibrations, whereas at $n=400$ the warp-speed size was $0{\dpt}049$ (Table~\ref{app:tab:stud-tests}).

\begin{table}
\caption{S2b: loss-contrast test of $\beta=0$ at $n=200$ under predictor-dependent dispersion, calibrated per data set by 499 centred pairs-bootstrap resamples, compared with the warp-speed calibration of S2 on the same data sets. Rejection rates at level $0{\dpt}05$ (Monte Carlo standard error); critical values: median and 10\%--90\% range of the per-data-set 95\% bootstrap quantiles, and the warp-speed value; agreement: proportion of data sets with the same decision}\label{app:tab:studx-ordinary}
\centering\small
\resizebox{\textwidth}{!}{\begin{tabular}{rrcccccc}
\toprule
$\delta$ & Data sets & Ordinary & Warp speed, same data & Warp speed, S2 & Critical value, ordinary & Warp speed & Agreement\\
\midrule
0 & 250 & 0{\dpt}024 (0{\dpt}010) & 0{\dpt}012 & 0{\dpt}032 (0{\dpt}006) & 0{\dpt}753 (0{\dpt}636--0{\dpt}859) & 0{\dpt}762 & 0{\dpt}988\\
0{\dpt}06 & 100 & 0{\dpt}250 (0{\dpt}043) & 0{\dpt}280 & 0{\dpt}321 (0{\dpt}015) & 0{\dpt}733 (0{\dpt}649--0{\dpt}849) & 0{\dpt}698 & 0{\dpt}970\\
\bottomrule
\end{tabular}}

\end{table}

\subsection{Atom at the conditional median of the intercept (S3)}\label{app:sub:stud-atom}
With probability $\pi_0=0{\dpt}3$ the predictor is $X=0$, and then $Y=0$ with probability $p_0=0{\dpt}7$ and otherwise $Y=\varepsilon$ with E3-U error; for $X\neq0$, $X$ follows TB and $Y=T_{m_{\eta_0}(X)}(\varepsilon)$ with E3-U error and $\eta_0=(0,0,0{\dpt}85,0{\dpt}08,0{\dpt}12,-0{\dpt}10)$. Thus $\mu=0$, the population kink coefficient is $\pi_0p_0=0{\dpt}21$, and the conditions of Theorem~\ref{app:thm:atom} hold. With 500 replicates at $n=200$ and $n=800$ we record the unrestricted fit, the selection rule, the sample margin $\hat p_0-\abs{\hat\mu+G_n(\hat\zeta)}$ and, for the first 100 replicates, the proportion of 50 pairs-bootstrap refits with $\hat b^*=0$. Table~\ref{app:tab:stud-atom} compares the slopes with $\Sigma_\zeta=(2/\cE^2)M_\zeta^{-1}$, $M_\zeta=E\{J_\zeta^\T J_\zeta\ind(X\neq0)\}$, the form of Corollary~\ref{cor:isotropic} on $\{X\neq0\}$. The unrestricted fit had $\abs{\hat\tau}<3\times10^{-14}$ in every replicate, the selection rule chose $b=0$ in every replicate, and the margin was positive in every replicate. Finite Monte Carlo error makes the Frobenius distance positive even for exactly normal estimates: for 500 independent $N_4(0,\Sigma_\zeta)$ draws it has mean $0{\dpt}093$ and 95\% quantile $0{\dpt}136$, so the observed values are consistent with $\Sigma_\zeta$.

\begin{table}
\caption{S3: atom at the intercept. Proportion of fits with $\hat b=0$ (unrestricted BFGS and selection rule); sample margin; slope variance ratios $n\widehat{\var}(\hat\zeta_j)/(\Sigma_\zeta)_{jj}$; relative Frobenius distance $\norm{n\widehat{\cov}(\hat\zeta)-\Sigma_\zeta}_F/\norm{\Sigma_\zeta}_F$; largest absolute slope bias; mean and minimum over 100 data sets of the proportion of bootstrap refits with $\hat b^*=0$}\label{app:tab:stud-atom}
\centering\small
\resizebox{\textwidth}{!}{\begin{tabular}{rccccccc}
\toprule
$n$ & $\hat b=0$ & Margin, mean (min) & Variance ratios & Frobenius & $\max\abs{\mathrm{bias}}$ & $\hat b^*=0$, mean (min)\\
\midrule
200 & 1{\dpt}000 & 0{\dpt}167 (0{\dpt}057) & 1{\dpt}03--1{\dpt}15 & 0{\dpt}105 & 0{\dpt}0015 & 0{\dpt}995 (0{\dpt}88)\\
800 & 1{\dpt}000 & 0{\dpt}190 (0{\dpt}136) & 0{\dpt}96--1{\dpt}09 & 0{\dpt}107 & 0{\dpt}0008 & 1{\dpt}000 (1{\dpt}00)\\
\bottomrule
\end{tabular}}

\end{table}

\subsection{Atom near the boundary of the strict condition (S3b)}\label{app:sub:studx-atom}
This study moves the atom of \S~\ref{app:sub:stud-atom} towards the boundary of condition (T2) of Theorem~\ref{app:thm:atom}. As in S3, $\pi_0=0{\dpt}3$ with E3-U errors at $X\neq0$, but at $X=0$ the non-zero responses have a von Mises direction with mean resultant length $0{\dpt}6$, so that the margin of (T2) is $p_0-\abs\mu=d$ and the population kink is $\kappa=\pi_0d$, with $d\in\{0{\dpt}15,0{\dpt}05,0{\dpt}02\}$ inside the theorem and $d=0$ at its boundary; \S~{E15} gives the full design and discussion. Selection of $\hat b=0$ approaches one slowly when the margin is small (Table~\ref{app:tab:studx-atom}): $0{\dpt}80$ and $0{\dpt}98$ at $n=200$ and 800 for $d=0{\dpt}15$, $0{\dpt}60$ and $0{\dpt}70$ for $d=0{\dpt}05$, $0{\dpt}53$ for $d=0{\dpt}02$ and $0{\dpt}45$ at $d=0$. By Lemma~\ref{app:lem:sharp} the rule returns $b=0$ when the sample margin $\hat p_0-\abs{\hat\mu+G_n(\hat\zeta)}$ is positive, as it did in $99{\dpt}9\%$ of data sets, and the selection frequencies were close to $\Phi(n^{1/2}\kappa/\sigma_n)$, with $\sigma_n$ equal to $n^{1/2}$ times the Monte Carlo standard deviation of the sample margin; this describes the design and gives no universal threshold, and since the convergence is not uniform as $d\downarrow0$ no uniform guarantee is claimed. When a non-zero intercept was selected the slopes compensated, with biases of up to $0{\dpt}91$ standard deviations against at most $0{\dpt}2$ when $\hat b=0$. Oracle Wald intervals covered $0{\dpt}95$ at $d=0{\dpt}15$ and $n=800$ and $0{\dpt}92$--$0{\dpt}94$ for $d\leq0{\dpt}05$, and bootstrap percentile intervals $0{\dpt}89$--$0{\dpt}96$ on average. In finite samples what matters is $n^{1/2}\kappa$ relative to the fluctuation of the empirical subgradient; for rounded clinical responses the inference remains exploratory (\S~\ref{app:sub:pf-atom}).

\begin{table}
\caption{S3b: atom near the boundary of the strict condition ($\pi_0=0{\dpt}3$, margin $d=p_0-\abs\mu$; 300 replicates). Proportion of selection-rule fits with $\hat b=0$ (Monte Carlo standard error); mean sample margin; slope variance ratios $n\widehat\var(\hat\zeta_j)/(\Sigma_\zeta)_{jj}$; relative Frobenius distance; largest absolute slope bias ($\times10^3$); mean (minimum) coverage of oracle Wald intervals for the four slopes; mean proportion of bootstrap refits with $\hat b^*=0$; mean (minimum) coverage of bootstrap percentile intervals [number of replicates with bootstrap]. $d=0$ lies outside Theorem~\ref{app:thm:atom}}\label{app:tab:studx-atom}
\centering\small
\resizebox{\textwidth}{!}{\begin{tabular}{rrcccccccc}
\toprule
$d$ & $n$ & $\hat b=0$ & Margin & Variance ratios & Frobenius & $\max\abs{\mathrm{bias}}$ & Wald coverage & $\hat b^*=0$ & Bootstrap coverage\\
\midrule
0{\dpt}15 & 200 & 0{\dpt}803 (0{\dpt}023) & 0{\dpt}035 & 0{\dpt}90--1{\dpt}26 & 0{\dpt}24 & 2{\dpt}8 & 0{\dpt}933 (0{\dpt}913) & 0{\dpt}75 & 0{\dpt}960 (0{\dpt}920) [100]\\
 & 800 & 0{\dpt}980 (0{\dpt}008) & 0{\dpt}045 & 0{\dpt}89--1{\dpt}05 & 0{\dpt}14 & 0{\dpt}8 & 0{\dpt}953 (0{\dpt}947) & 0{\dpt}95 & 0{\dpt}925 (0{\dpt}875) [40]\\
0{\dpt}05 & 200 & 0{\dpt}603 (0{\dpt}028) & $-0{\dpt}006$ & 1{\dpt}06--1{\dpt}45 & 0{\dpt}36 & 6{\dpt}7 & 0{\dpt}916 (0{\dpt}893) & 0{\dpt}54 & 0{\dpt}940 (0{\dpt}920) [100]\\
 & 800 & 0{\dpt}697 (0{\dpt}027) & 0{\dpt}008 & 0{\dpt}90--1{\dpt}12 & 0{\dpt}13 & 1{\dpt}2 & 0{\dpt}937 (0{\dpt}927) & 0{\dpt}68 & 0{\dpt}938 (0{\dpt}900) [40]\\
0{\dpt}02 & 200 & 0{\dpt}533 (0{\dpt}029) & $-0{\dpt}013$ & 1{\dpt}13--1{\dpt}35 & 0{\dpt}32 & 5{\dpt}2 & 0{\dpt}926 (0{\dpt}917) & 0{\dpt}43 & 0{\dpt}922 (0{\dpt}890) [100]\\
 & 800 & 0{\dpt}527 (0{\dpt}029) & $-0{\dpt}005$ & 0{\dpt}98--1{\dpt}22 & 0{\dpt}19 & 2{\dpt}4 & 0{\dpt}939 (0{\dpt}917) & 0{\dpt}60 & 0{\dpt}919 (0{\dpt}875) [40]\\
0{\dpt}00 & 200 & 0{\dpt}450 (0{\dpt}029) & $-0{\dpt}023$ & 1{\dpt}07--1{\dpt}27 & 0{\dpt}23 & 8{\dpt}6 & 0{\dpt}913 (0{\dpt}890) & 0{\dpt}43 & 0{\dpt}955 (0{\dpt}930) [100]\\
 & 800 & 0{\dpt}447 (0{\dpt}029) & $-0{\dpt}013$ & 1{\dpt}02--1{\dpt}21 & 0{\dpt}19 & 4{\dpt}6 & 0{\dpt}931 (0{\dpt}910) & 0{\dpt}47 & 0{\dpt}894 (0{\dpt}850) [40]\\
\bottomrule
\end{tabular}}

\end{table}

\subsection{Rounded and continuous designs (S7)}\label{app:sub:stud-round}
Data are generated from TB with E3-U errors, $n=400$, 300 replicates. The continuous data are then rounded as clinical records are: cylinder to $0{\dpt}25$\,D and raw axis to $5^\circ$, for both the predictor and the response, which creates atoms at the origin ($2{\dpt}6\%$ of responses and $3{\dpt}4\%$ of predictors) and ties elsewhere. A third version adds uniform jitter within the rounding cell, as in the fellow-eye sensitivity analysis. Each version is fitted, and 95\% pairs-bootstrap percentile intervals ($B=100$) are computed for the first 150 replicates. Rounding produced a bias of up to $0{\dpt}025$ in $\mathrm{Re}\,\alpha$, more than one standard deviation, mainly through rounding of the predictor, which acts as an error in the predictor and attenuates the slopes: in 200 further replicates the bias in $\mathrm{Re}\,\alpha$ was $-0{\dpt}018$ with only the predictor rounded and $-0{\dpt}004$ with only the response rounded (Monte Carlo standard error $0{\dpt}0015$); jitter adds further predictor noise and increased the bias (Table~\ref{app:tab:stud-round}). Jittering therefore removes atoms and ties but is not a correction for rounding, and its results should be read as a check of sensitivity to ties.

\begin{table}
\caption{S7: continuous, rounded and jittered data ($n=400$; 300 replicates, 150 with intervals). Bias and coverage of 95\% percentile intervals are given about the latent generating parameter $\eta_0$ and about the pseudo-true parameter $\eta^\star$ of each version of the data, the minimizer of the population risk computed from $2\times10^5$ draws; distance $\max_j\abs{\eta^\star_j-\eta_{0j}}$; largest absolute bias; mean (smallest) coordinatewise coverage, Monte Carlo standard error about $0{\dpt}018$}\label{app:tab:stud-round}
\centering\small
\resizebox{\textwidth}{!}{\begin{tabular}{lccccc}
\toprule
& & \multicolumn{2}{c}{About latent $\eta_0$} & \multicolumn{2}{c}{About pseudo-true $\eta^\star$}\\
Data & $\max\abs{\eta^\star-\eta_0}$ & $\max\abs{\mathrm{bias}}$ & Coverage & $\max\abs{\mathrm{bias}}$ & Coverage\\
\midrule
Continuous & 0{\dpt}001 & 0{\dpt}001 & 0{\dpt}944 (0{\dpt}907) & 0{\dpt}002 & 0{\dpt}938 (0{\dpt}887)\\
Rounded & 0{\dpt}026 & 0{\dpt}025 & 0{\dpt}904 (0{\dpt}787) & 0{\dpt}003 & 0{\dpt}932 (0{\dpt}913)\\
Rounded and jittered & 0{\dpt}036 & 0{\dpt}037 & 0{\dpt}868 (0{\dpt}620) & 0{\dpt}003 & 0{\dpt}946 (0{\dpt}907)\\
\bottomrule
\end{tabular}}

\end{table}

Rounding therefore changes the target rather than the behaviour of the estimator about its target: relative to the rounded-data pseudo-true parameter the bias is at most $0{\dpt}003$ (standardized at most $2{\dpt}0$) and the intervals cover $0{\dpt}93$ on average, whereas relative to the latent parameter coverage falls to $0{\dpt}79$ for $\mathrm{Re}\,\alpha$. The same holds for the jittered data, whose pseudo-true parameter is further from the latent one. Clinical estimates from rounded records estimate the rounded-data target. The rows of this table were regenerated from the recorded seeds; the estimates and the coverage indicators about $\eta_0$ agree exactly with the first run.

\subsection{Groupwise split-conformal prediction (S4)}\label{app:sub:stud-conformal}
Training, calibration and test samples of sizes 400, 400 and 4000 are drawn from TB with the heteroscedastic error of S2 at $\beta_0$ of \S~\ref{sub:simdesign}; the groups are $K_X<0{\dpt}5$, $0{\dpt}5\leq K_X<1$ and $K_X\geq1$\,D, fixed in advance, and $\gamma=0{\dpt}1$. Over 1000 replicates (Table~\ref{app:tab:stud-conformal}) the pooled split-conformal ball has marginal coverage $0{\dpt}900$ but covers $0{\dpt}980$ in the low group and $0{\dpt}771$ in the high group, whereas the groupwise balls cover $0{\dpt}902$--$0{\dpt}905$ in every group, with radii increasing from $0{\dpt}50$ to $0{\dpt}97$\,D. No group had fewer than 72 calibration points, so no radius was infinite. The coverage within a group, conditional on the calibration sample, varies around its guaranteed mean: it was below $0{\dpt}9$ in 40--43\% of replicates, as expected, since the guarantee is marginal over the calibration sample.

\begin{table}
\caption{S4: test-set coverage of 90\% prediction balls by group of predictor magnitude, mean over 1000 replicates (Monte Carlo standard error at most $0{\dpt}001$); calibration counts and mean radii (D)}\label{app:tab:stud-conformal}
\centering\small
\resizebox{\textwidth}{!}{\begin{tabular}{lcccccc}
\toprule
Group & $m_g$, mean (min) & Pooled coverage & Groupwise coverage & Pooled radius & Groupwise radius\\
\midrule
$K_X<0{\dpt}5$ & 131{\dpt}9 (98) & 0{\dpt}980 & 0{\dpt}902 & 0{\dpt}712 & 0{\dpt}495\\
$0{\dpt}5\leq K_X<1$ & 164{\dpt}6 (136) & 0{\dpt}917 & 0{\dpt}902 & 0{\dpt}712 & 0{\dpt}681\\
$K_X\geq1$ & 103{\dpt}5 (72) & 0{\dpt}771 & 0{\dpt}905 & 0{\dpt}712 & 0{\dpt}969\\
All & 400 & 0{\dpt}900 & 0{\dpt}902 & & \\
\bottomrule
\end{tabular}}

\end{table}

\subsection{Equivalence test at a positive boundary (S5)}\label{app:sub:stud-equiv}
Data are generated from TB with E3-U errors, $n=400$, 300 replicates, and the margin is set at the population value, $\delta=\Delta(\eta_0)=0{\dpt}369$, computed from $2\times10^6$ predictor draws, so that the null $\Delta\geq\delta$ holds with equality. Each replicate computes the one-sided 95\% percentile upper bound of $\hat\Delta$ from $B=200$ pairs-bootstrap refits in two ways: with the predictor average recomputed on the resampled pairs, as required, and over the original predictors. The rejection rates were $0{\dpt}030$ and $0{\dpt}037$ (Monte Carlo standard errors $0{\dpt}010$ and $0{\dpt}011$). In this design the predictor-average term contributes little to the variance, so the two versions differ little; only the first is justified by the expansion of \S~\ref{app:sub:pf-bootstrap} (\S~{E16}).

\subsection{Misspecification and common external losses (S6)}\label{app:sub:stud-misspec}
Data are generated from TB with E3-U errors around three maps: the model map; a cubic map with tangent part $\alpha_0u+\beta_0\cj u+0{\dpt}12\,u\abs u^2$; and a twisted map with tangent part $\alpha_0e^{0{\dpt}6i\abs u}u+\beta_0\cj u$, each followed by $T_{b_0}$. The last two are outside the model. The proposed estimator (P) is compared with power-vector least squares (B2), power-vector least distances (B3) and intrinsic least squares with the same map (B4) of \S~\ref{app:sub:bench-def}, on a common test sample of 4000 pairs, by two external losses: the Poincar\'e error $\dD(Y,\hat Y)$ and the dioptric vector error $\abs{\Log Y-\Log\hat Y}$, each as excess over the true conditional median, 300 replicates. Under misspecification all methods keep a non-vanishing excess loss (Table~\ref{app:tab:stud-misspec}). The proposed estimator has the smallest excess under the model and cubic maps and ties intrinsic least squares under the twisted map; both intrinsic fits beat the power-vector fits in every setting, by $0{\dpt}001$--$0{\dpt}005$\,D, with Monte Carlo standard errors of the paired differences at most $10^{-4}$.

\begin{table}
\caption{S6: excess held-out loss over the true conditional median ($\times10^3$, D), mean of 300 replicates; Poincar\'e and dioptric vector losses; last column: proportion of replicates in which P has a smaller Poincar\'e loss than B4}\label{app:tab:stud-misspec}
\centering\small
\begin{tabular}{lrccccccccc}
\toprule
& & \multicolumn{4}{c}{Poincar\'e} & \multicolumn{4}{c}{Dioptric vector} & \\
Map & $n$ & P & B2 & B3 & B4 & P & B2 & B3 & B4 & P$<$B4\\
\midrule
Model & 200 & 2{\dpt}81 & 4{\dpt}85 & 4{\dpt}18 & 3{\dpt}24 & 2{\dpt}50 & 3{\dpt}77 & 3{\dpt}28 & 2{\dpt}90 & 0{\dpt}58\\
 & 800 & 0{\dpt}66 & 2{\dpt}21 & 1{\dpt}89 & 0{\dpt}80 & 0{\dpt}60 & 1{\dpt}40 & 1{\dpt}23 & 0{\dpt}72 & 0{\dpt}67\\
Cubic & 200 & 7{\dpt}16 & 9{\dpt}78 & 9{\dpt}39 & 7{\dpt}44 & 6{\dpt}92 & 8{\dpt}28 & 8{\dpt}06 & 7{\dpt}12 & 0{\dpt}61\\
 & 800 & 4{\dpt}88 & 7{\dpt}20 & 6{\dpt}88 & 4{\dpt}97 & 4{\dpt}91 & 5{\dpt}89 & 5{\dpt}78 & 4{\dpt}92 & 0{\dpt}61\\
Twisted & 200 & 25{\dpt}56 & 30{\dpt}05 & 29{\dpt}84 & 25{\dpt}50 & 22{\dpt}76 & 25{\dpt}66 & 25{\dpt}65 & 22{\dpt}83 & 0{\dpt}48\\
 & 800 & 23{\dpt}04 & 27{\dpt}57 & 27{\dpt}27 & 23{\dpt}12 & 20{\dpt}51 & 23{\dpt}36 & 23{\dpt}31 & 20{\dpt}66 & 0{\dpt}57\\
\bottomrule
\end{tabular}

\end{table}

\section{Implementation, verification and reproducibility}\label{app:sec:repro}
Every summary of the unbounded-design studies was recomputed from the replication-level files, and each Python study was checked against an independent base-R implementation (\S~{E5}).

% \paragraph{Repository} Code, seeds, simulation outputs, derived data-analysis results and figures are at \githubrepo{}; its \texttt{README.md} and \texttt{REPRODUCE.md} give the layout, the command for each table and figure, run times and the tolerances observed in our reproduction. Every random number comes from a seeded stream that names the study and the replicate (\S~{E4}), so any replicate can be regenerated alone and results do not depend on the number of workers.

\section{Data analyses}\label{app:sec:data}

% \subsection{Data access and reproduction}\label{app:sub:data-access}

% {
% % \sloppy The repository \githubrepo{} contains code, seeds, derived results and figures but not the clinical input files; its \texttt{data/README.md} names each input file, the script that reads it and where to place it. 

% \emph{Corneal and refractive astigmatism.} Source: S1 File of \citet{esteban21}, the open-access supporting information of the article; \texttt{code/original/p1\_dfdr.py} applies the exclusions of \S~\ref{app:sub:data-javal} and writes \texttt{P1\_primary\_unique\_records.csv} (53 records, 33 subjects). \emph{Fellow eyes.} Source: \texttt{Data3.xlsx}, sheet 2014--2017, of the Dryad deposit \citet{li19data}, publicly downloadable under Dryad's reuse terms; the preprocessing of \S~\ref{app:sub:data-fellow} produces \texttt{astig\_RL\_disk\_data.csv} (1825 rows) from \texttt{Data3.xlsx}. \emph{Cataract surgery.} Source: master chart of \citet{bakshi10}, an unpublished thesis; the data were obtained on request from the authors of \citet{biswas16}. The commands, software versions and the tolerances observed in our reproduction are in the repository file \texttt{REPRODUCE.md}.\par}

\subsection{Conventions and inference}\label{app:sub:data-conv}
Astigmatism of magnitude $K$ and axis $\theta$ is mapped by \eqref{eq:embed} to $z=\tanh(K/2)e^{2i\theta}$, so every intrinsic distance is in dioptres. The corneal analysis uses the steep corneal meridian for corneal and the plus-cylinder axis for refractive astigmatism, so that an axis near $90^\circ$ is with the rule for both; the cataract analysis uses the recorded keratometric axis, whose meridian the source does not state; the fellow-eye analysis uses the minus-cylinder axis. Largest predictor magnitudes are $2{\dpt}9$, $2{\dpt}5$ and $4{\dpt}75$\,D. The analyses were carried out separately and differ in their calibration choices (Table~{E13}). All tests use $T_n$, and all intervals are pairs-bootstrap percentile intervals. The residual bootstraps of the first two analyses assume that the residual law does not depend on $X$, within strata in the cataract analysis; the fellow-eye data contradict that assumption, so that analysis uses the centred pairs bootstrap.

\subsection{Refractive given corneal astigmatism}\label{app:sub:data-javal}
The supporting file of \citet{esteban21} records keratometry and subjective refraction for both eyes of patients with Gaucher's disease type I and of healthy controls, pooled here. Corneal astigmatism $X$ is $\abs{K_2-K_1}$ at the steep meridian, and refractive astigmatism $Y$ the cylinder with plus-cylinder axis. Of 99 records, six are excluded: four with a keratometric axis above $180^\circ$, all from one copied block, one with an implausible reading $(K_2=4{\dpt}57$\,D) and one with missing refraction. Of the remaining 93, many are exact copies of other records in all six keratometric and refractive fields. The primary analysis keeps the 53 distinct records, 15 from patients and 38 from controls, from 33 subjects of whom 20 contribute both eyes; the sensitivity analysis uses all 93 and resamples blocks of identical records. Corneal astigmatism has mean $0{\dpt}99$\,D (maximum $2{\dpt}91$) and refractive astigmatism mean $0{\dpt}84$\,D (maximum $3{\dpt}00$); 4 corneal and 13 refractive values are zero. The fit reduces the mean intrinsic loss from $0{\dpt}836$\,D for the Fr\'echet median of $Y$ to $0{\dpt}591$\,D. The percentile interval for $\abs\beta$ excludes zero only because the bootstrap law of a norm is bounded away from zero when the true value is zero, so inference on $\beta$ uses the test (Tables~{E14}--{E15}).

In a record-level analysis (\S~{E20}) residual size increased with the fitted magnitude (Spearman $0{\dpt}36$, $p=0{\dpt}008$), which violates the homogeneity assumption of the residual bootstrap, and records rather than subjects were resampled; that analysis is therefore replaced by the subject-level analysis below, which the main text reports.

\paragraph{Subject-level re-analysis} The tables above resample records and leave out single eyes, and their tests use a residual bootstrap whose common-error assumption is contradicted by the increase of residual size with fitted magnitude. We therefore re-analysed the 53 records with the subject as the unit (Tables~\ref{app:tab:javal-subject}--\ref{app:tab:javal-loso}). With $N_i\in\{1,2\}$ eyes for subject $i$ and loss $\ell_{ij}(\eta)$ for eye $j$, two regression targets are possible:
\[
Q_{\mathrm{eye}}(\eta)=\frac{E\{\sum_{j=1}^{N_i}\ell_{ij}(\eta)\}}{E(N_i)},\qquad Q_{\mathrm{subject}}(\eta)=E\Bigl\{\frac1{N_i}\sum_{j=1}^{N_i}\ell_{ij}(\eta)\Bigr\}.
\]
Each is estimated by its own weighted criterion: weight $1/n$ per eye for $Q_{\mathrm{eye}}$, and $1/(SN_i)$ per eye for $Q_{\mathrm{subject}}$, with $S=33$ subjects. All intervals come from 1999 resamples of complete subjects, with the weights recomputed in each resample; the tests use the centred subject-level bootstrap contrast, with the restriction recentred at the estimate ($B=999$), which needs neither homogeneity nor independence of the two eyes; and prediction leaves out one subject at a time, each target being fitted with its own weights and scored with its own average. The eye-weighted fit reproduces the published estimate exactly ($Q_n=0{\dpt}591042$). With 33 independent units, rounded cylinders and heteroscedastic errors the results remain exploratory. Compared with the record-level analysis, the intervals for $\abs\alpha$ are wider and include 1, and the distance-preserving map is no longer rejected; internal astigmatism remains clearly present, and the conjugate term remains unnecessary.

\begin{table}
\caption{Corneal $\to$ refractive astigmatism, subject-level analysis: estimates with 95\% percentile intervals from 1999 resamples of subjects, and loss-contrast tests calibrated by the centred subject-level bootstrap ($B=999$; smallest attainable $p=0{\dpt}001$), for the eye-weighted and subject-weighted targets. $T$ is the contrast times the number of eyes (53) or of subjects (33)}\label{app:tab:javal-subject}
\centering\footnotesize
\begin{tabular}{lcccc}
\toprule
& \multicolumn{2}{c}{Eye-weighted, $Q_{\mathrm{eye}}$} & \multicolumn{2}{c}{Subject-weighted, $Q_{\mathrm{subject}}$}\\
Quantity & Estimate & 95\% interval & Estimate & 95\% interval\\
\midrule
$\dD(0,b)$ (D) & 0{\dpt}519 & (0{\dpt}321, 0{\dpt}750) & 0{\dpt}510 & (0{\dpt}276, 0{\dpt}777)\\
Axis of $b$ (degrees) & 1{\dpt}8 & ($-$7{\dpt}9, 4{\dpt}4) & 1{\dpt}7 & ($-$6{\dpt}1, 7{\dpt}0)\\
$\abs\alpha$ & 0{\dpt}723 & (0{\dpt}513, 1{\dpt}056) & 0{\dpt}745 & (0{\dpt}511, 1{\dpt}086)\\
$\tfrac12\arg\alpha$ (degrees) & 2{\dpt}2 & ($-$6{\dpt}6, 6{\dpt}0) & 2{\dpt}7 & ($-$7{\dpt}1, 6{\dpt}7)\\
$\abs\beta$ & 0{\dpt}035 & (0{\dpt}017, 0{\dpt}303) & 0{\dpt}051 & (0{\dpt}019, 0{\dpt}359)\\
\midrule
Null & $T$, critical value & $p$ & $T$, critical value & $p$\\
\midrule
No conjugate term, $\beta=0$ & 0{\dpt}072, 2{\dpt}049 & 0{\dpt}843 & 0{\dpt}071, 1{\dpt}724 & 0{\dpt}843\\
No internal astigmatism, $b=0$ & 7{\dpt}470, 1{\dpt}627 & 0{\dpt}001 & 4{\dpt}544, 1{\dpt}073 & 0{\dpt}001\\
Distance preserving, $\beta=0$, $\abs\alpha=1$ & 2{\dpt}315, 3{\dpt}343 & 0{\dpt}109 & 0{\dpt}982, 2{\dpt}431 & 0{\dpt}266\\
\bottomrule
\end{tabular}

\end{table}

\begin{table}
\caption{Corneal $\to$ refractive astigmatism, leave one subject out: mean intrinsic error and mean dioptric vector error (D), each averaged as its target prescribes, and difference in intrinsic error from the full proposed fit with 95\% intervals from 2000 resamples of subjects}\label{app:tab:javal-loso}
\centering\footnotesize\setlength\tabcolsep{4pt}
\begin{tabular}{lccccc}
\toprule
& \multicolumn{3}{c}{Eye-weighted} & \multicolumn{2}{c}{Subject-weighted}\\
Predictor & $\dD$ & Vector & Difference & $\dD$ & Difference\\
\midrule
Proposed, six parameters & 0{\dpt}656 & 0{\dpt}625 & -- & 0{\dpt}713 & --\\
Proposed, $\beta=0$ & 0{\dpt}625 & 0{\dpt}604 & $-$0{\dpt}030 ($-$0{\dpt}061, $-$0{\dpt}007) & 0{\dpt}685 & $-$0{\dpt}028 ($-$0{\dpt}056, $-$0{\dpt}009)\\
Least squares, power vectors & 0{\dpt}715 & 0{\dpt}665 & 0{\dpt}060 (0{\dpt}006, 0{\dpt}111) & 0{\dpt}782 & 0{\dpt}069 (0{\dpt}021, 0{\dpt}126)\\
Simplified rule, vector form & 0{\dpt}689 & 0{\dpt}634 & 0{\dpt}034 ($-$0{\dpt}105, 0{\dpt}141) & 0{\dpt}725 & 0{\dpt}013 ($-$0{\dpt}082, 0{\dpt}102)\\
Simplified rule, M\"obius form & 0{\dpt}649 & 0{\dpt}611 & $-$0{\dpt}006 ($-$0{\dpt}136, 0{\dpt}100) & 0{\dpt}688 & $-$0{\dpt}025 ($-$0{\dpt}121, 0{\dpt}061)\\
$\hat Y=X$ & 0{\dpt}946 & 0{\dpt}871 & 0{\dpt}291 (0{\dpt}076, 0{\dpt}484) & 0{\dpt}974 & 0{\dpt}261 (0{\dpt}077, 0{\dpt}440)\\
\bottomrule
\end{tabular}

\end{table}

\subsection{Stability after cataract surgery}\label{app:sub:data-cataract}
The data of \citet{bakshi10} comprise 80 eyes with grade VI (brunescent) cataract in four groups of 20: small-incision cataract surgery (SICS; $6{\dpt}5$\,mm sclerocorneal tunnel; nucleus delivery by irrigating vectis or wire snare) and conventional or torsional phacoemulsification (PE; $2{\dpt}8$\,mm clear-corneal incision). $X$ and $Y$ are the keratometric astigmatism at 1 and 3 months; ten eyes with a missing value at one visit were imputed, and the complete-case analysis uses 70 eyes (\S~{E21}). SICS axes are spread over the circle, so all six parameters are identified. PE axes are recorded only as $90^\circ$ or $180^\circ$, so by Lemma~\ref{app:lem:gridident} only $(b,\gamma)$ with $\gamma=\alpha+\beta$ is identified, and PE estimation and inference are in the reduced chart $(b,\gamma)$. Fitted values, minimized criteria and loss contrasts depend only on $(b,\gamma)$, so the reported PE results are unchanged; no interval is reported for an individual coordinate of $\alpha$ or $\beta$ after PE, and the ranks of the PE stability null and of the common-map null are 4.

The primary family, Holm-adjusted, comprises stability after SICS and after PE ($b=0$, $\alpha=1$, $\beta=0$) and a common map for both techniques, with $T_n=nQ_n^{\mathrm{pool}}-(n_SQ_S+n_PQ_P)$. Stability is declared, at margin $\delta$, if the one-sided 95\% upper pairs-bootstrap bound of $\hat\Delta$ in \eqref{eq:delta} lies below $\delta$; the margins $0{\dpt}5$\,D (primary) and $0{\dpt}25$\,D (secondary, the prescription step) were prespecified as illustrative values; we know of no clinical study that validates either as an equivalence threshold for postoperative astigmatism. Because the test rejects at margin $\delta$ exactly when the upper bound is below $\delta$, Table~\ref{app:tab:cat-primary} gives the decision at every margin: after SICS stability is shown for $\delta>0{\dpt}51$\,D with all eyes and for $\delta>0{\dpt}47$\,D in complete cases. Five secondary tests concern SICS only. All tests use a null-imposed residual bootstrap ($B=999$) with residuals recentred at their sample Fr\'echet median within each of the four surgical groups and resampled within the eye's group, since the error spread differs between groups (Kruskal--Wallis $p=0{\dpt}01$). Tables~\ref{app:tab:cat-primary}--\ref{app:tab:cat-est} give the results.

\begin{table}
\caption{Cataract: primary tests (stratified null-imposed residual bootstrap, $B=999$; Holm adjustment over three tests) and equivalence tests (one-sided 95\% pairs-bootstrap upper bound of the mean predicted change, $B=2000$); complete cases $n=70$. The PE bound is computed at the identity map, where the equivalence functional is not differentiable, so it has no justified level and is descriptive}\label{app:tab:cat-primary}
\centering\small
\resizebox{\textwidth}{!}{\begin{tabular}{lccccc}
\toprule
Hypothesis & $T_n$ & Critical value & $p$ & Holm $p$ & $p$, complete cases\\
\midrule
Stable after SICS & 2{\dpt}50 & 1{\dpt}20 & 0{\dpt}002 & 0{\dpt}006 & 0{\dpt}002\\
Stable after PE & 0{\dpt}00 & 0{\dpt}00 & 1{\dpt}000 & 1{\dpt}000 & 1{\dpt}000\\
Same map for both techniques & 1{\dpt}36 & 0{\dpt}86 & 0{\dpt}016 & 0{\dpt}032 & 0{\dpt}012\\
\midrule
Equivalence & $\hat\Delta$ (D) & Upper bound & Stable at $0{\dpt}5$ & Stable at $0{\dpt}25$ & Upper bound, complete\\
\midrule
SICS & 0{\dpt}24 & 0{\dpt}51 & no & no & 0{\dpt}47\\
PE & 0{\dpt}00 & 0{\dpt}26 & yes & no & 0{\dpt}12\\
\bottomrule
\end{tabular}}

\end{table}

\begin{table}
\caption{SICS: secondary tests (stratified residual bootstrap, $B=999$; not adjusted for multiplicity)}\label{app:tab:cat-fit}
\centering\small
\begin{tabular}{llcccc}
\toprule
Hypothesis & Restriction & $T_n$ & Critical value & $p$ & $p$, complete cases\\
\midrule
S1, constant drift & $\alpha=1$, $\beta=0$ & 1{\dpt}82 & 1{\dpt}02 & 0{\dpt}003 & 0{\dpt}006\\
S2, no new astigmatism & $b=0$ & 1{\dpt}50 & 0{\dpt}63 & 0{\dpt}003 & 0{\dpt}002\\
S3, no regression & $\beta=0$, $\abs\alpha=1$ & 1{\dpt}40 & 0{\dpt}85 & 0{\dpt}009 & 0{\dpt}011\\
S4, no axis rotation & $\beta=0$, $\mathrm{Im}\,\alpha=0$ & 0{\dpt}86 & 0{\dpt}89 & 0{\dpt}054 & 0{\dpt}081\\
S5, no axis-dependent change & $\beta=0$ & 0{\dpt}18 & 0{\dpt}71 & 0{\dpt}453 & 0{\dpt}857\\
\bottomrule
\end{tabular}

\end{table}

\begin{table}
\caption{SICS: point estimates, all 40 eyes (complete cases, $n=37$, in parentheses), and fitted 3-month conditional medians for typical 1-month astigmatism}\label{app:tab:cat-est}
\centering\small
\begin{tabular}{lc@{\qquad}lcc}
\toprule
Quantity & Estimate & 1-month state & Predicted median & Change (D)\\
\midrule
$\dD(0,b)$ (D) & 0{\dpt}299 (0{\dpt}239) & 0{\dpt}00\,D & $0{\dpt}30$\,D $\times14{\dpt}9^\circ$ & 0{\dpt}30\\
Axis of $b$ (degrees) & 14{\dpt}9 (14{\dpt}0) & $0{\dpt}50$\,D $\times0^\circ$ & $0{\dpt}65$\,D $\times2{\dpt}6^\circ$ & 0{\dpt}15\\
$\abs\alpha$ & 0{\dpt}847 (0{\dpt}853) & $1{\dpt}00$\,D $\times0^\circ$ & $1{\dpt}03$\,D $\times179{\dpt}6^\circ$ & 0{\dpt}03\\
$\tfrac12\arg\alpha$ (degrees) & $-5{\dpt}9$ ($-5{\dpt}5$) & $1{\dpt}50$\,D $\times0^\circ$ & $1{\dpt}42$\,D $\times178{\dpt}5^\circ$ & 0{\dpt}13\\
$\abs\beta$ & 0{\dpt}074 (0{\dpt}034) & $2{\dpt}00$\,D $\times0^\circ$ & $1{\dpt}82$\,D $\times178{\dpt}1^\circ$ & 0{\dpt}28\\
$\mathrm{Re}\,\alpha$, $\mathrm{Im}\,\alpha$ & 0{\dpt}829, $-0{\dpt}172$ & $1{\dpt}00$\,D $\times90^\circ$ & $0{\dpt}63$\,D $\times70{\dpt}6^\circ$ & 0{\dpt}69\\
 & (0{\dpt}838, $-0{\dpt}164$) & $1{\dpt}00$\,D $\times45^\circ$ & $1{\dpt}12$\,D $\times33{\dpt}0^\circ$ & 0{\dpt}53\\
$\mathrm{Re}\,\beta$, $\mathrm{Im}\,\beta$ & $-0{\dpt}064$, $-0{\dpt}038$ & $1{\dpt}00$\,D $\times135^\circ$ & $0{\dpt}76$\,D $\times141{\dpt}9^\circ$ & 0{\dpt}33\\
 & ($-0{\dpt}031$, $-0{\dpt}014$) & & & \\
\bottomrule
\end{tabular}

\end{table}

After PE the fitted map is exactly the identity, so $T_n=0$: twenty of the 40 PE eyes, all complete cases, have identical values at 1 and 3 months, the unsquared loss is then minimized exactly at the identity, and the bootstrap distribution has an atom at zero, so the test of stability after PE has almost no power. The equivalence test needs a differentiable functional, which requires that $m$ is not the identity; that condition fails at the estimate, so the PE stability conclusion, though supported by the data, does not have a confidence level justified by the theory, and the main text reports it descriptively. After SICS, eyes move towards about 1\,D at axis $0$--$15^\circ$: eyes near that state hardly change and eyes far from it change most; 21 of the 40 SICS eyes have a predicted change above $0{\dpt}25$\,D and none above $0{\dpt}5$\,D. The region of small predicted change in Fig.~\ref{fig:catmap} suggests prescribing at 1 month for SICS eyes inside it and refracting again at 3 months otherwise, a hypothesis for prospective validation, not a validated rule. Single imputation makes intervals too narrow; the complete-case analysis changes only the two equivalence decisions closest to their margins. Keratometry is recorded in $0{\dpt}25$\,D steps and PE axes only at $90^\circ$ or $180^\circ$; eyes are assumed independent, one per patient; and no intervals are reported for the SICS parameters, whose uncertainty is reflected in the tests.

\paragraph{Verification of the equivalence bootstrap} In the original code each replicate refits on the resampled pairs and averages $\dD\{m_{\hat\eta^*}(X^*_i),X^*_i\}$ over the resampled predictors, as \S~\ref{app:sub:pf-bootstrap} requires; we recomputed the bounds with the independent implementation and new seeds (Table~\ref{app:tab:cat-mc}, \S~{E22}). The SICS bound varies across runs of 2000 resamples by a standard deviation of about $0{\dpt}005$\,D, so its position relative to $0{\dpt}5$\,D is not determined by the data.

\begin{table}
\caption{Cataract equivalence: mean predicted change $\hat\Delta$ (D) and one-sided 95\% pairs-bootstrap upper bounds. Ten independent runs of $B=2000$ (mean, standard deviation and range of the bound, number of runs below $0{\dpt}5$\,D); one run ($B=2000$) with the predictor average recomputed and one holding the original predictors fixed}\label{app:tab:cat-mc}
\centering\footnotesize
\resizebox{\textwidth}{!}{\begin{tabular}{llccccc}
\toprule
Technique & Eyes & $\hat\Delta$ & Ten runs: mean (SD) & Range; runs $<0{\dpt}5$ & Recomputed & Original predictors\\
\midrule
SICS & all 40 & 0{\dpt}243 & 0{\dpt}498 (0{\dpt}005) & 0{\dpt}493--0{\dpt}510; 8 of 10 & 0{\dpt}493 & 0{\dpt}472\\
SICS & complete 37 & 0{\dpt}237 & 0{\dpt}470 (0{\dpt}005) & 0{\dpt}461--0{\dpt}478; 10 of 10 & 0{\dpt}470 & 0{\dpt}459\\
PE & all 40 & 0 & -- & -- & 0{\dpt}263 & 0{\dpt}241\\
PE & complete 33 & 0 & -- & -- & 0 & 0\\
\bottomrule
\end{tabular}}

\end{table}

\subsection{Fellow-eye astigmatism in schoolchildren}\label{app:sub:data-fellow}

\paragraph{Data} The source is the Dryad file of \citet{li19data} (sheet 2014--2017 of \texttt{Data3.xlsx}): 2024 visit rows from four annual examinations of primary-school children in Jinshan District, Shanghai, by autorefraction without cycloplegia. The file has no child identifier, and row order is not aligned across years. Codes for missing values were set to missing, six plus-cylinder entries were transposed to minus cylinder, an eye with $K=0$ was placed at the origin, and a row was kept if both eyes were usable: 513 (2014), 314 (2015), 499 (2016) and 499 (2017) rows. The 2015 visit is not used, because about 35\% of its axes are missing while the cylinder is non-zero. Rows of different visits largely come from the same children, so the 2014 visit is the primary set and 2016 and 2017 serve as replications. In the primary set 178 right and 199 left eyes have zero cylinder and 90 right and 67 left eyes have at least 1\,D (further descriptive statistics in \S~{E23}). The embedding and the stored power vectors were checked against each other, and unadjusted summaries point the same way as the model (\S~{E24}).

\begin{lemma}\label{app:lem:orientation}
(a) If $\abs\alpha\neq\abs\beta$, $m_\vt$ is a diffeomorphism of $\D$ onto its image; it preserves orientation if $\abs\alpha>\abs\beta$ and reverses it if $\abs\beta>\abs\alpha$. (b) $b=0$, $\alpha=0$, $\beta=1$ gives $m_\vt(X)=\cj X$, that is, $\theta_L=180^\circ-\theta_R$ and $K_L=K_R$. (c) If $b=0$ and $\alpha=0$, then $\theta_L\equiv\tfrac12\arg\beta-\theta_R\pmod{180^\circ}$ for every $X\neq0$.
\end{lemma}
\begin{proof}
(a) $m_\vt=T_b\circ\Exp\circ L\circ\Log$. $T_b$ is holomorphic with non-vanishing derivative; $\Log$ and $\Exp$ are inverse radial diffeomorphisms with increasing radial profile, hence orientation preserving; and $L$ is real linear with determinant $\abs\alpha^2-\abs\beta^2$, which therefore gives the sign of the Jacobian. (b) $\Exp(\cj v)=\cj{\Exp(v)}$. (c) $m(X)=\Exp(\beta\cj{\Log X})$ has argument $\arg\beta-2\theta_R$, which equals $2\theta_L$.
\end{proof}

\begin{lemma}\label{app:lem:atom}
If $\pr(Y=0\mid X=0)\geq1/2$, then 0 is a conditional intrinsic median of $Y$ at $X=0$, and since $m_\vt(0)=b$, $b=0$ is the value consistent with it.
\end{lemma}
\begin{proof}
With $p=\pr(Y=0\mid X=0)$ and $U=Y/\abs Y$, Proposition~\ref{prop:centring}(a) requires $\abs{E\{U\ind(Y\neq0)\mid X=0\}}\leq p$, and the left side is at most $1-p\leq p$.
\end{proof}

\paragraph{The intercept atom} Lemma~\ref{app:lem:atom} concerns the population. Theorem~\ref{app:thm:atom} gives conditions under which $\pr(\hat b=0)\to1$ and the slopes have the regular limit of the restricted model; \S~\ref{app:sub:pf-atom} explains which of them fail for these rounded data, so the inference remains exploratory.

\paragraph{Computation and further estimates} $Q_n$ was minimized by BFGS with the analytic gradient from twelve starts: the tangent least-squares fit, the identity map, the mirror map, $(\alpha,\beta)=(0{\dpt}3,0{\dpt}3)$ and eight perturbations of the least-squares fit with standard deviation $0{\dpt}3$; all reached $Q_n=0{\dpt}34286$. A noise-free recovery test on 200 simulated pairs reproduced a known parameter to $10^{-4}$. The intercept is $\hat b=0$ to $10^{-10}$ in the fit and in all 1999 bootstrap refits. Further estimates, the predicted left-eye states for typical right eyes and a comparison with isometries are in \S~{E25}. The one-sided test of $\abs\beta\leq\abs\alpha$ rejects if the 95\% percentile lower bound exceeds 0, with $p=\{1+\#(h^*\leq0)\}/(B+1)$ for $h(\eta)=\abs\beta-\abs\alpha$; its bootstrap validity rests on Theorem~\ref{thm:bootstrap} and the delta method, whose conditions fail because of the zero-cylinder atoms and rounding, and the jitter analysis below restores them.

\paragraph{Tests} The point nulls of Table~\ref{tab:fellow} were calibrated by $T_n^*=n\{\min_{g(\eta)=g(\heta)}Q_n^*-\min Q_n^*\}$, with the full refit in each resample also started from the restricted solution so that $T_n^*\geq0$. Direct and mirror symmetry with and without a free intercept give the same $T_n$ because the restricted fits also have $\hat b=0$. The null-imposed residual bootstrap is not reported, because residual size depends strongly on $K_R$; residual diagnostics are in \S~{E26} and Fig.~\ref{fig:fellowresid}.

\paragraph{Prediction} Twenty repetitions of ten-fold cross-validation used fold assignments shared by all methods, and intervals for differences come from 2000 bootstrap resamples of children; \S~{E27} lists every mean error, and Table~\ref{app:tab:bench-data} gives vector, magnitude and axis errors.

\paragraph{Screening} Each child is assigned to one of ten folds, and its score is $s_i=\dD\{Y_i,\hat m_{-f(i)}(X_i)\}$, with the fit excluding its fold. At level $\gamma$ the pooled threshold is the $\lceil(n+1)(1-\gamma)\rceil$th smallest score, and the Mondrian threshold \citep{vovk05} applies the same rule within classes of right-eye power ($K_R=0$, $0{\dpt}25\leq K_R\leq0{\dpt}75$, $K_R\geq1$\,D); ties are compared with tolerance $10^{-6}$. Cross-conformal thresholds have a weaker finite-sample guarantee than split-conformal ones \citep{lei18}, so calibration was checked on 500 random splits into training, calibration and test sets of 50\%, 25\% and 25\% (Table~\ref{app:tab:fe-screen}, Fig.~\ref{fig:fellowscreen}). The model-based flags agree only fairly with conventional anisoastigmatism criteria (Cohen's coefficient $0{\dpt}13$--$0{\dpt}39$), since they measure atypicality given the right eye rather than absolute difference; \S~{E28} compares them with direct and mirrored criteria.

\begin{table}
\caption{Conformal screening at $\gamma=0{\dpt}10$: cross-conformal radii (D), coverage over 500 random training/calibration/test splits, and flag rates of the Mondrian criterion and of the conventional 1\,D criteria $2\abs{J_L-J_R}\geq1$ (direct) and $2\abs{J_L-\cj{J_R}}\geq1$ (mirrored), within classes of right-eye power}\label{app:tab:fe-screen}
\centering\small
\setlength\tabcolsep{4pt}
\begin{tabular}{lrcccccccc}
\toprule
& & \multicolumn{2}{c}{Radius} & \multicolumn{2}{c}{Split coverage} & \multicolumn{3}{c}{Flag rate}\\
Class (D) & $n$ & Pooled & Mondrian & Pooled & Mondrian & Mondrian & Direct & Mirrored\\
\midrule
$K_R=0$ & 178 & 0{\dpt}75 & 0{\dpt}62 & 0{\dpt}967 & 0{\dpt}930 & 0{\dpt}073 & 0{\dpt}011 & 0{\dpt}011\\
$0{\dpt}25\leq K_R\leq0{\dpt}75$ & 245 & 0{\dpt}75 & 0{\dpt}73 & 0{\dpt}930 & 0{\dpt}910 & 0{\dpt}094 & 0{\dpt}049 & 0{\dpt}033\\
$K_R\geq1$ & 90 & 0{\dpt}75 & 1{\dpt}16 & 0{\dpt}737 & 0{\dpt}916 & 0{\dpt}089 & 0{\dpt}444 & 0{\dpt}256\\
All & 513 & & & 0{\dpt}910 & 0{\dpt}918 & & & \\
\bottomrule
\end{tabular}

\end{table}

\paragraph{Sensitivity} Table~\ref{app:tab:fe-sens} reports five refits with pairs-bootstrap intervals ($B=999$) and 200 refits after uniform rounding jitter (\S~{E29}), which removes every atom and tie, so that the continuity conditions of the theory hold; the fitted intercept is then at most $0{\dpt}025$\,D, so $\hat b=0$ is an effect of the atom, and the attenuated slopes make the jitter a check of sensitivity to ties, not a correction for rounding (\S~\ref{app:sub:stud-round}). The 2016 and 2017 visits largely re-measure the same children, so they show stability over time rather than independent replication. The remaining limitations are non-cycloplegic autorefraction, which is not a reference standard; a cohort from one district aged 6--8 years, so that the screening thresholds are population specific; the absence of child identifiers, which precludes a longitudinal analysis; and the unassessed clinical value of the screening flag, for example for amblyopia.

\begin{table}
\caption{Fellow-eye sensitivity analyses: estimates with 95\% pairs-bootstrap intervals ($B=999$) and the bootstrap $p$-value for $\abs\beta\leq\abs\alpha$; for the jitter analysis, the range over 200 jittered data sets}\label{app:tab:fe-sens}
\centering\footnotesize
\setlength\tabcolsep{3.5pt}
\resizebox{\textwidth}{!}{\begin{tabular}{lrccccc}
\toprule
Analysis & $n$ & $\abs\alpha$; $\abs\beta$ & $\abs\beta-\abs\alpha$ (95\% interval) & $\mathcal M_{11}$ (95\% interval) & $\mathcal M_{22}$ (95\% interval) & $p$\\
\midrule
2014, primary & 513 & 0{\dpt}249; 0{\dpt}351 & 0{\dpt}102 (0{\dpt}021, 0{\dpt}214) & 0{\dpt}597 (0{\dpt}492, 0{\dpt}695) & $-0{\dpt}102$ ($-0{\dpt}220$, $-0{\dpt}021$) & 0{\dpt}006\\
2014, both eyes $K>0$ & 262 & 0{\dpt}248; 0{\dpt}400 & 0{\dpt}152 (0{\dpt}012, 0{\dpt}302) & 0{\dpt}625 (0{\dpt}508, 0{\dpt}746) & $-0{\dpt}136$ ($-0{\dpt}296$, 0{\dpt}000) & 0{\dpt}020\\
2014, roles reversed & 513 & 0{\dpt}340; 0{\dpt}473 & 0{\dpt}133 (0{\dpt}047, 0{\dpt}237) & 0{\dpt}812 (0{\dpt}695, 0{\dpt}891) & $-0{\dpt}132$ ($-0{\dpt}242$, $-0{\dpt}049$) & 0{\dpt}003\\
2016 visit & 499 & 0{\dpt}265; 0{\dpt}344 & 0{\dpt}079 (0{\dpt}034, 0{\dpt}215) & 0{\dpt}603 (0{\dpt}535, 0{\dpt}691) & $-0{\dpt}078$ ($-0{\dpt}219$, $-0{\dpt}034$) & 0{\dpt}001\\
2017 visit & 499 & 0{\dpt}226; 0{\dpt}408 & 0{\dpt}182 (0{\dpt}061, 0{\dpt}309) & 0{\dpt}634 (0{\dpt}571, 0{\dpt}719) & $-0{\dpt}182$ ($-0{\dpt}313$, $-0{\dpt}061$) & 0{\dpt}001\\
Jitter, range & 513 & 0{\dpt}218--0{\dpt}260; 0{\dpt}326--0{\dpt}358 & 0{\dpt}072--0{\dpt}130 & 0{\dpt}551--0{\dpt}601 & $-0{\dpt}132$ to $-0{\dpt}069$ & --\\
\bottomrule
\end{tabular}}

\end{table}

\subsection{Curvature sensitivity on the three data sets}\label{app:sub:data-curv}
The protocol of \S~{E17\textperiodcentered 1} was applied to the data. Units are kept together in every fold: subjects in the corneal data (leave one subject out), children in the fellow-eye data (ten folds), and eyes after cataract surgery (leave one eye out within technique). Inside each training set, $\kappa\in\{0,0{\dpt}25,0{\dpt}5,1,2\}$ is selected by five-fold cross-validation over units, and every fit is scored on the held-out units by the dioptric vector error $\abs{\Log\hat Y-\Log Y}$, the same loss at every curvature; intervals for paired differences come from 2000 resamples of units. These intervals are descriptive. Held-out errors from different outer folds share training data and are dependent, and resampling unit-level held-out errors treats the fitted predictors as fixed, so the intervals do not capture the variability of model fitting or of the inner selection of $\kappa$; no post-selection inference for the curvature is attempted, and the comparisons, in particular the corneal result with 33 independent subjects, are exploratory. Table~\ref{app:tab:data-curv} gives the results and Table~{E17} the fitted parameters at each curvature in common clinical units, the intercept being a clinical vector at every $\kappa$. After phacoemulsification all fits with $\kappa>0$ are the identity; the Euclidean fit splits $\alpha+\beta=1$ as $\alpha=\beta=0{\dpt}5$, which illustrates Lemma~\ref{app:lem:gridident}: only $\alpha+\beta$ is identified on the diameter.

\begin{table}
\caption{Curvature sensitivity on the data: mean held-out dioptric vector error (D) at each fixed curvature, with the proportion of outer folds in which inner cross-validation selected it in parentheses; error of the selected curvature; and the difference between the selected and the Euclidean fit ($\times10^3$\,D) with a descriptive 95\% interval from resampling held-out unit errors, which omits fitting and selection variability}\label{app:tab:data-curv}
\centering\footnotesize
\resizebox{\textwidth}{!}{\begin{tabular}{lccccccc}
\toprule
Data & $\kappa=0$ & $0{\dpt}25$ & $0{\dpt}5$ & $1$ & $2$ & Selected & Selected $-$ Euclidean\\
\midrule
Fellow eyes (10 folds of children) & 0{\dpt}337 (0{\dpt}20) & 0{\dpt}337 (0{\dpt}30) & 0{\dpt}337 (0{\dpt}50) & 0{\dpt}338 (0{\dpt}00) & 0{\dpt}346 (0{\dpt}00) & 0{\dpt}337 & 0{\dpt}1 ($-$0{\dpt}3, 0{\dpt}7)\\
Corneal $\to$ refractive (33 subjects) & 0{\dpt}642 (0{\dpt}00) & 0{\dpt}642 (0{\dpt}00) & 0{\dpt}642 (0{\dpt}00) & 0{\dpt}625 (0{\dpt}06) & 0{\dpt}597 (0{\dpt}94) & 0{\dpt}595 & $-$47{\dpt}0 ($-$85{\dpt}4, $-$10{\dpt}0)\\
Cataract, small incision (40 eyes) & 0{\dpt}455 (0{\dpt}20) & 0{\dpt}454 (0{\dpt}03) & 0{\dpt}451 (0{\dpt}10) & 0{\dpt}447 (0{\dpt}65) & 0{\dpt}465 (0{\dpt}03) & 0{\dpt}453 & $-$1{\dpt}6 ($-$11{\dpt}8, 8{\dpt}4)\\
Cataract, phacoemulsification (40 eyes) & 0{\dpt}330 (0{\dpt}25) & 0{\dpt}327 (0{\dpt}28) & 0{\dpt}327 (0{\dpt}17) & 0{\dpt}326 (0{\dpt}12) & 0{\dpt}327 (0{\dpt}17) & 0{\dpt}329 & $-$0{\dpt}6 ($-$3{\dpt}8, 1{\dpt}5)\\
\bottomrule
\end{tabular}}

\end{table}

For the corneal data the selected curvature, $\kappa=2$ in 31 of 33 folds, reduces the held-out error by $0{\dpt}047$\,D relative to the Euclidean fit; at $\kappa=2$ the internal astigmatism falls to $0{\dpt}38$\,D and the transfer to $0{\dpt}63$, so the substantive conclusions (internal astigmatism against the rule, attenuated transfer, no conjugate term) are unchanged in direction but not in size. With 33 subjects we regard the predictive difference as exploratory. For fellow eyes and after cataract surgery the curvature does not change prediction; the fellow-eye conclusion $\abs\beta>\abs\alpha$ holds at every curvature, with a size that decreases as the curvature increases.

\section{Comparison with benchmark methods}\label{app:sec:bench}

\subsection{Benchmarks}\label{app:sub:bench-def}
Write $V=\Log X$ and $W=\Log Y$, so that $V=2J_X$ and $W=2J_Y$ by Lemma~\ref{lem:powervec}. Each benchmark differs from the proposed estimator in one ingredient. \emph{B1}, fixed clinical rules: for Javal's rule, $\hat Y=\Exp(1{\dpt}25V+0{\dpt}5)$, its simplification $\hat Y=\Exp(V+0{\dpt}5)$, and the disk form $\hat Y=T_{\Exp(0{\dpt}5)}(X)$, which applies the $0{\dpt}5$\,D term as a M\"obius translation; for cataract, persistence $\hat Y=X$; for fellow eyes, $\hat Y=X$ and $\hat Y=\cj X$; in simulation, $\hat Y=X$. \emph{B2}, power-vector least squares: $\hat Y=\Exp(\hat c+\hat AV)$ with $(\hat c,\hat A)\in\R^2\times\R^{2\times2}$ minimizing $\sum_i\norm{W_i-c-AV_i}^2$ \citep{thibos97}, six parameters. \emph{B3}, power-vector least distances: the same model fitted by minimizing $\sum_i\norm{W_i-c-AV_i}$ \citep{bai90,mielke03}, with the same loss type and number of parameters but Euclidean residuals in $W$ and a vector intercept; when $b=0$ the linear part of the proposed map is the matrix $\mathcal M$ acting on $V$, so this is the closest competitor. \emph{B4}, intrinsic least squares with the same map, the least-squares principle of geodesic regression \citep{fletcher13}, targeting a conditional Fr\'echet mean. \emph{B5}, global Fr\'echet regression \citep{petersen19}: $\hat m(v)=\arg\min_m\sum_is_i(v)\dD(Y_i,m)^2$ with $s_i(v)=1+(V_i-\bar V)^\T\hat\Sigma_V^{-1}(v-\bar V)$, $\hat\Sigma_V$ the sample covariance (divisor $n$); it treats the predictor as Euclidean and is not M\"obius equivariant. \emph{B6}, local intrinsic median $\arg\min_m\sum_{i\in N_k(x)}\dD(Y_i,m)$, the neighbourhood containing all ties at the $k$th smallest predictor distance; the minimizer is the Riemannian geometric median \citep{fletcher09}. \emph{B7}, a Fr\'echet random forest with medoid splits \citep{bulte24}: each tree is grown on a bootstrap sample and splits on one random coordinate of $V$ by minimizing $\sum_C\min_{j\in C}\sum_{i\in C}c_i\dD(Y_i,Y_j)^2$, and the prediction is the forest-weighted Fr\'echet mean.

Tuning used training data only, B6 and B7 are our implementations of the cited definitions, and losses are averaged within person before persons are resampled (2000 resamples); \S~{E32} gives the algorithms, tuning grids and secondary scores.

\subsection{Data}\label{app:sub:bench-data}
Tables~\ref{app:tab:bench-data} and \ref{app:tab:bench-cat} give the held-out errors behind Fig.~\ref{fig:benchdata}, computed with the original implementation. An independent re-implementation of B1--B6 (\texttt{code/analyses/bench\_verify.py}, \texttt{bench3.py}) reproduces every mean error of the proposed estimator and of B1--B5 in both tables to $0{\dpt}001$\,D, except the proposed estimator after phacoemulsification ($0{\dpt}321$ against $0{\dpt}327$), where only $b$ and $\alpha+\beta$ are identified and the criterion has several minimizers, so that predictions depend on which minimizer the optimizer returns; B6 differs by up to $0{\dpt}009$\,D because the inner cross-validation for $k$ uses random folds. B7 was not re-implemented. For fellow eyes the cross-validation of \S~\ref{app:sub:data-fellow}, recomputed with new folds, gives the same means to within $0{\dpt}001$\,D. Further remarks on individual benchmarks, including the coincidence of B2, B4 and B5 on the diameter, are in \S~{E33}.

\begin{table}
\caption{Held-out mean Poincar\'e error (D) and difference from the proposed estimator P (95\% interval from resampling persons) for the Javal data (53 eyes, leave one out) and the fellow-eye data (513 children, 20 repetitions of ten-fold cross-validation); mean vector and magnitude errors; mean axis error in degrees with the number of eligible eyes; and the number of predictions of zero magnitude (fellow eyes: per repetition)}\label{app:tab:bench-data}
\centering\footnotesize
\setlength\tabcolsep{3.5pt}
\begin{tabular}{llrlrrrr}
\toprule
Data & Method & $\dD$ & Difference (95\% interval) & Vector & Magnitude & Axis ($n$) & Zero\\
\midrule
Javal & P & 0{\dpt}645 & -- & 0{\dpt}615 & 0{\dpt}481 & 14{\dpt}2 (37) & 0\\
 & B1, $\hat Y=X$ & 0{\dpt}946 & $+0{\dpt}269$ ($+0{\dpt}079$, $+0{\dpt}451$) & 0{\dpt}871 & 0{\dpt}626 & 21{\dpt}2 (33) & 4\\
 & B1, Javal, vector & 0{\dpt}823 & $+0{\dpt}141$ ($-0{\dpt}043$, $+0{\dpt}318$) & 0{\dpt}737 & 0{\dpt}547 & 14{\dpt}9 (37) & 1\\
 & B1, Grosvenor, vector & 0{\dpt}689 & $+0{\dpt}021$ ($-0{\dpt}090$, $+0{\dpt}129$) & 0{\dpt}634 & 0{\dpt}474 & 14{\dpt}2 (37) & 0\\
 & B1, Grosvenor, disk & 0{\dpt}649 & $-0{\dpt}016$ ($-0{\dpt}113$, $+0{\dpt}077$) & 0{\dpt}611 & 0{\dpt}476 & 13{\dpt}5 (37) & 0\\
 & B2 & 0{\dpt}710 & $+0{\dpt}057$ ($-0{\dpt}001$, $+0{\dpt}120$) & 0{\dpt}658 & 0{\dpt}492 & 15{\dpt}3 (37) & 0\\
 & B3 & 0{\dpt}671 & $+0{\dpt}024$ ($-0{\dpt}007$, $+0{\dpt}062$) & 0{\dpt}634 & 0{\dpt}482 & 14{\dpt}9 (37) & 0\\
 & B4 & 0{\dpt}656 & $+0{\dpt}008$ ($-0{\dpt}036$, $+0{\dpt}053$) & 0{\dpt}621 & 0{\dpt}481 & 13{\dpt}9 (37) & 0\\
 & B5 & 0{\dpt}699 & $+0{\dpt}056$ ($+0{\dpt}016$, $+0{\dpt}101$) & 0{\dpt}661 & 0{\dpt}495 & 16{\dpt}0 (37) & 0\\
 & B6 & 0{\dpt}790 & $+0{\dpt}156$ ($+0{\dpt}041$, $+0{\dpt}279$) & 0{\dpt}782 & 0{\dpt}684 & 19{\dpt}5 (33) & 11\\
 & B7 & 0{\dpt}695 & $+0{\dpt}053$ ($-0{\dpt}012$, $+0{\dpt}118$) & 0{\dpt}676 & 0{\dpt}565 & 14{\dpt}7 (37) & 0\\
\addlinespace
Fellow eyes & P & 0{\dpt}347 & -- & 0{\dpt}340 & 0{\dpt}276 & 19{\dpt}1 (165) & 178\\
 & B1, direct & 0{\dpt}491 & $+0{\dpt}144$ ($+0{\dpt}117$, $+0{\dpt}174$) & 0{\dpt}451 & 0{\dpt}284 & 23{\dpt}1 (165) & 178\\
 & B1, mirror & 0{\dpt}449 & $+0{\dpt}102$ ($+0{\dpt}078$, $+0{\dpt}126$) & 0{\dpt}411 & 0{\dpt}284 & 19{\dpt}2 (165) & 178\\
 & B2 & 0{\dpt}359 & $+0{\dpt}012$ ($+0{\dpt}006$, $+0{\dpt}018$) & 0{\dpt}348 & 0{\dpt}271 & 20{\dpt}5 (190) & 0\\
 & B3 & 0{\dpt}348 & $+0{\dpt}001$ ($-0{\dpt}003$, $+0{\dpt}004$) & 0{\dpt}338 & 0{\dpt}268 & 18{\dpt}8 (165) & 178\\
 & B4 & 0{\dpt}361 & $+0{\dpt}013$ ($+0{\dpt}009$, $+0{\dpt}018$) & 0{\dpt}351 & 0{\dpt}276 & 20{\dpt}6 (190) & 0\\
 & B5 & 0{\dpt}358 & $+0{\dpt}011$ ($+0{\dpt}006$, $+0{\dpt}016$) & 0{\dpt}349 & 0{\dpt}273 & 20{\dpt}5 (190) & 0\\
 & B6 & 0{\dpt}346 & $-0{\dpt}001$ ($-0{\dpt}012$, $+0{\dpt}010$) & 0{\dpt}342 & 0{\dpt}304 & 13{\dpt}7 (136) & 255\\
 & B7 & 0{\dpt}365 & $+0{\dpt}018$ ($+0{\dpt}008$, $+0{\dpt}028$) & 0{\dpt}359 & 0{\dpt}293 & 19{\dpt}9 (190) & 0\\
\bottomrule
\end{tabular}

\end{table}

\begin{table}
\caption{Cataract data, leave one eye out within technique: mean Poincar\'e error (D) and difference from the proposed estimator P (95\% interval from resampling eyes). On the PE diameter B2, B4 and B5 coincide}\label{app:tab:bench-cat}
\centering\footnotesize
\setlength\tabcolsep{3pt}
\begin{tabular}{lrlrlrl}
\toprule
& \multicolumn{2}{c}{SICS ($n=40$)} & \multicolumn{2}{c}{PE ($n=40$)} & \multicolumn{2}{c}{Pooled ($n=80$)}\\
Method & $\dD$ & Difference & $\dD$ & Difference & $\dD$ & Difference\\
\midrule
P & 0{\dpt}490 & -- & 0{\dpt}327 & -- & 0{\dpt}408 & --\\
B1, $\hat Y=X$ & 0{\dpt}520 & $+0{\dpt}030$ ($-0{\dpt}027$, $+0{\dpt}088$) & 0{\dpt}271 & $-0{\dpt}056$ ($-0{\dpt}088$, $-0{\dpt}027$) & 0{\dpt}395 & $-0{\dpt}013$ ($-0{\dpt}048$, $+0{\dpt}022$)\\
B2 & 0{\dpt}538 & $+0{\dpt}049$ ($-0{\dpt}010$, $+0{\dpt}112$) & 0{\dpt}307 & $-0{\dpt}020$ ($-0{\dpt}062$, $+0{\dpt}020$) & 0{\dpt}423 & $+0{\dpt}014$ ($-0{\dpt}021$, $+0{\dpt}053$)\\
B3 & 0{\dpt}498 & $+0{\dpt}008$ ($-0{\dpt}005$, $+0{\dpt}022$) & 0{\dpt}332 & $+0{\dpt}005$ ($-0{\dpt}000$, $+0{\dpt}009$) & 0{\dpt}415 & $+0{\dpt}007$ ($-0{\dpt}001$, $+0{\dpt}014$)\\
B4 & 0{\dpt}525 & $+0{\dpt}035$ ($-0{\dpt}025$, $+0{\dpt}099$) & 0{\dpt}307 & $-0{\dpt}020$ ($-0{\dpt}062$, $+0{\dpt}020$) & 0{\dpt}416 & $+0{\dpt}007$ ($-0{\dpt}027$, $+0{\dpt}047$)\\
B5 & 0{\dpt}538 & $+0{\dpt}048$ ($-0{\dpt}017$, $+0{\dpt}114$) & 0{\dpt}307 & $-0{\dpt}020$ ($-0{\dpt}062$, $+0{\dpt}020$) & 0{\dpt}422 & $+0{\dpt}014$ ($-0{\dpt}024$, $+0{\dpt}054$)\\
B6 & 0{\dpt}644 & $+0{\dpt}154$ ($+0{\dpt}059$, $+0{\dpt}256$) & 0{\dpt}299 & $-0{\dpt}028$ ($-0{\dpt}101$, $+0{\dpt}039$) & 0{\dpt}471 & $+0{\dpt}063$ ($-0{\dpt}000$, $+0{\dpt}131$)\\
B7 & 0{\dpt}548 & $+0{\dpt}059$ ($-0{\dpt}039$, $+0{\dpt}157$) & 0{\dpt}376 & $+0{\dpt}049$ ($-0{\dpt}054$, $+0{\dpt}150$) & 0{\dpt}462 & $+0{\dpt}054$ ($-0{\dpt}014$, $+0{\dpt}126$)\\
\bottomrule
\end{tabular}

\end{table}

\subsection{Simulation}\label{app:sub:bench-sim}
The design is that of \S~\ref{app:sub:sim-framework}, with one law from each family: E0-VM $(\kappa=2)$ and E0-WC $(\rho=0{\dpt}698)$, recentred at calibrated medians from $10^4$ draws; E2-A0 and E2-H2 with $\kappa=2{\dpt}5$; E3-U with $q=10$; E4; and B4-L with $\lambda=3{\dpt}1049$. A control law is affine in power vectors, $W=\tau_0+\alpha_0V+\beta_0\cj V+\Log \varepsilon$ with E3-U errors, so that B2 and B3 are correctly specified and the proposed estimator is not. For each law and $n\in\{100,250\}$ there are 100 training samples, each method scored on one fixed test sample of 1000 observations, so the oracle loss is common to all methods; the seeds are 20261204 and \texttt{[20261204, law, n, replicate]}. All 12\,800 method--replicate runs gave finite predictions in $\D$. Table~\ref{tab:benchsim} gives the excess loss at $n=250$; Table~\ref{app:tab:bench-sim} gives $n=100$, IMRE at $n=250$ and pairwise win rates. The IMRE of B3 and B5 decreases only slowly with $n$, which indicates misspecification bias rather than variance (\S~{E35}).

\begin{table}
\caption{Benchmark simulation: excess held-out loss over the oracle at $n=100$ ($\times10^2$), IMRE at $n=250$ ($\times10^2$), and percentage of the 100 replicates in which the proposed estimator (P) has smaller held-out loss than B3 and B4. The largest Monte Carlo standard error of an excess loss is $0{\dpt}20\times10^{-2}$ at $n=100$ and $0{\dpt}13\times10^{-2}$ at $n=250$}\label{app:tab:bench-sim}
\centering\footnotesize
\setlength\tabcolsep{2.6pt}
\begin{tabular}{lrrrrrrrr|rrrrrrr|rrrr}
\toprule
& \multicolumn{8}{c|}{Excess, $n=100$} & \multicolumn{7}{c|}{IMRE, $n=250$} & \multicolumn{2}{c}{vs B3} & \multicolumn{2}{c}{vs B4}\\
Law & P & B2 & B3 & B4 & B5 & B6 & B7 & B1 & P & B2 & B3 & B4 & B5 & B6 & B7 & 100 & 250 & 100 & 250\\
\midrule
E0-VM & 1{\dpt}82 & 5{\dpt}47 & 4{\dpt}14 & 2{\dpt}28 & 6{\dpt}07 & 12{\dpt}50 & 11{\dpt}08 & 18{\dpt}70 & 6{\dpt}0 & 17{\dpt}1 & 12{\dpt}5 & 8{\dpt}1 & 18{\dpt}4 & 29{\dpt}6 & 28{\dpt}9 & 99 & 100 & 71 & 79\\
E0-WC & 1{\dpt}37 & 3{\dpt}29 & 2{\dpt}48 & 1{\dpt}63 & 5{\dpt}39 & 13{\dpt}76 & 12{\dpt}37 & 19{\dpt}85 & 5{\dpt}2 & 13{\dpt}0 & 9{\dpt}8 & 6{\dpt}5 & 16{\dpt}6 & 27{\dpt}9 & 27{\dpt}4 & 89 & 98 & 66 & 74\\
E2-A0 & 0{\dpt}97 & 2{\dpt}72 & 2{\dpt}71 & 0{\dpt}94 & 7{\dpt}83 & 14{\dpt}39 & 14{\dpt}70 & 29{\dpt}29 & 3{\dpt}5 & 7{\dpt}5 & 7{\dpt}6 & 3{\dpt}3 & 16{\dpt}6 & 25{\dpt}2 & 22{\dpt}7 & 99 & 100 & 46 & 45\\
E2-H2 & 0{\dpt}91 & 2{\dpt}62 & 2{\dpt}43 & 0{\dpt}91 & 7{\dpt}52 & 13{\dpt}92 & 14{\dpt}15 & 28{\dpt}52 & 3{\dpt}0 & 7{\dpt}2 & 6{\dpt}7 & 3{\dpt}2 & 16{\dpt}0 & 24{\dpt}0 & 21{\dpt}8 & 100 & 100 & 55 & 58\\
E3-U & 1{\dpt}11 & 3{\dpt}59 & 3{\dpt}40 & 1{\dpt}17 & 9{\dpt}18 & 16{\dpt}10 & 16{\dpt}37 & 29{\dpt}48 & 3{\dpt}3 & 8{\dpt}6 & 8{\dpt}0 & 3{\dpt}5 & 17{\dpt}9 & 25{\dpt}3 & 23{\dpt}6 & 100 & 100 & 54 & 58\\
E4 & 0{\dpt}74 & 4{\dpt}41 & 3{\dpt}97 & 1{\dpt}27 & 7{\dpt}17 & 17{\dpt}48 & 18{\dpt}39 & 29{\dpt}52 & 2{\dpt}4 & 10{\dpt}8 & 9{\dpt}8 & 3{\dpt}7 & 16{\dpt}6 & 26{\dpt}7 & 25{\dpt}8 & 100 & 100 & 85 & 91\\
B4-L & 1{\dpt}58 & 3{\dpt}97 & 2{\dpt}88 & 1{\dpt}99 & 6{\dpt}14 & 13{\dpt}77 & 12{\dpt}23 & 20{\dpt}60 & 5{\dpt}6 & 12{\dpt}9 & 10{\dpt}1 & 6{\dpt}6 & 17{\dpt}6 & 29{\dpt}4 & 28{\dpt}2 & 84 & 98 & 64 & 71\\
Control & 1{\dpt}11 & 0{\dpt}69 & 0{\dpt}64 & 1{\dpt}31 & 3{\dpt}96 & 10{\dpt}56 & 9{\dpt}78 & 15{\dpt}45 & 7{\dpt}5 & 4{\dpt}2 & 3{\dpt}8 & 9{\dpt}2 & 14{\dpt}1 & 23{\dpt}3 & 20{\dpt}2 & 19 & 12 & 55 & 80\\
\bottomrule
\end{tabular}

\end{table}

% \section{Scope and limitations}\label{app:sec:limits}
% The unbounded-design studies of \S\S~\ref{app:sec:simdesign}--\ref{app:sec:simres} are stress tests outside the regular theory (Lemma~\ref{app:lem:leverage}), which is checked by the bounded-design studies of \S~\ref{app:sec:aligned}; E4 and the recentred E0 laws were studied only under the unbounded design. Coverage refers to marginal intervals for the six coordinates; simultaneous regions and intervals for smooth functionals were not studied, and tests under predictor-dependent dispersion were studied for $\beta=0$ only. Theorem~\ref{app:thm:atom} covers an atom at the intercept with continuous responses at $X\neq0$; rounding at $X\neq0$ is studied only by simulation, and no theory is offered. The equivalence test and groupwise split-conformal prediction were each studied in one design. The curvature-selection protocol was studied by simulation and applied to the three data sets, where the comparisons are exploratory. Valid termination of the optimizer does not certify a global minimum. \S~{E36} gives the full list.

\end{document}